\documentclass[aps,prc,onecolumn,showpacs,showkeys,nofootinbib,preprintnumbers]{revtex4-2}

\usepackage[paperwidth=21cm,paperheight=29.7cm,textwidth=17cm,textheight=24cm]{geometry}

\usepackage[paperwidth=21cm, 
	paperheight=29.7cm, 
	textwidth=17cm, 
	textheight=24cm]{geometry}
	
\usepackage{graphicx}
\usepackage{amsmath}
\usepackage{amssymb}
\usepackage{bm}
\usepackage{multirow}
\usepackage{mathrsfs}
\usepackage{braket}
\usepackage{makecell}
\usepackage{xcolor}
\usepackage{dcolumn}
\usepackage[T1]{fontenc}
\usepackage{lmodern}
\usepackage[colorlinks=true,linkcolor=blue,citecolor=blue,urlcolor=blue]{hyperref}

\usepackage[T1]{fontenc} 
\usepackage{lmodern} 
\usepackage[colorlinks=true]{hyperref}

\newcommand{\Tr}{\mathbf{Tr}}

\newcommand{\muh}{\hat\mu}
\newcommand{\sq}{\tilde q}
\newcommand{\gl}{\tilde g}
\newcommand{\Tcep}{T_{\rm CEP}}
\newcommand{\mucep}{\mu_{\rm CEP}}

\begin{document}

\title{Conserved-charge fluctuations and the critical endpoint in the SU(3) Polyakov linear-sigma model with supersymmetric degrees of freedom}

\email{Corresponding author: atawfik@iu.edu.sa; atawfik@acu.edu.eg}
	
\author{Abdel~Nasser~Tawfik$^{1}$, Saleh~O.~Allehabi$^{1}$, Fatima~M.~Rfeek$^{2}$, Nourhan~M.~Rfeek$^{3}$, Azzah~A.~Alshehri$^{4}$, Ashraf~F.~El-Sherif$^{5}$, Mahmoud Nasar$^{6}$}

\vspace*{10mm}
	
\affiliation{$^{1}$Department of Physics, Faculty of Science, Islamic University of Madinah (IU), Madinah 42351, Saudi Arabia}  
\affiliation{$^{2}$ Physics of the Earth and Universe, Zewail City of Science and Technology, 12578 October Gardens, Egypt}  
\affiliation{$^{3}$Physics Department, Faculty of Science, Assiut University, 71515 Assiut, Egypt} 
\affiliation{$^{4}$Department of Science and Technology, University College at Nairiyah, University of Hafr Al Batin (UHB), Nairiyah 31981, Saudi Arabia} 
\affiliation{$^{5}$Basic Science Department, Faculty of Engineering, Ahram Canadian University (ACU), 12556 Giza, Egypt} 
\affiliation{$^{6}$Physics Department, Faculty of Science, Benha University,  13511 Benha, Egypt} 


\sloppy

\date{\today}

\begin{abstract}
We study fluctuations of the conserved charges and the critical endpoint (CEP) in the SU(3) Polyakov linear-sigma model (PLSM) with $2+1$ quark flavors, extended by squarks, gluinos and sgluons. Both exact and softly broken supersymmetry are considered. All susceptibilities of baryon number, electric charge, and strangeness, including the mixed ones, are calculated up to eighth order. By means of Taylor-mode recursion, the dependence of the order parameters on temperature and chemical potentials is included exactly. Without superpartners, the model reproduces the lattice pseudocritical temperature, 156~MeV, the lattice pressure within 9\% and the second-order baryon and strangeness susceptibilities within a few lattice errors. However, its higher-order cumulant ratios are far too large at the crossover. Superpartners of 1~GeV or lighter raise the pressure and the diagonal susceptibilities far above lattice QCD, while superpartners of 2~GeV or heavier decouple. At vanishing chemical potential, exact supersymmetry turns the transition into a first-order one. At the STAR freeze-out points, no model variant describes the net-proton kurtosis ratio or the sign of the sixth-order ratio. The PLSM endpoint lies at $(T,\mu_B)=(152.0,173.8)$~MeV and moves to $(144.3,206.4)$~MeV with superpartners of 0.6~GeV. Four methods based on fluctuations recover it within 0.2~MeV and confirm the mean-field scaling. A change of 2.8\% in the quark-meson coupling reproduces the endpoint of an earlier SUSY-PLSM study, so the absolute position of the CEP is not a reliable model prediction. We conclude that at vanishing chemical potential, the fluctuations probe additional colored degrees of freedom better than the CEP does.
\end{abstract}


\maketitle

\section{Introduction}
\label{sec:intro}

Quantum chromodynamics (QCD) predicts that strongly interacting matter changes from a gas of hadrons to a quark--gluon plasma at high temperature $T$ or high baryon chemical potential $\mu_B$~\cite{Brambilla:2014epjc,Tawfik:2004vv,Tawfik:2008cd}. At $\mu_B=0$, lattice QCD has shown that this change is a smooth crossover~\cite{Aoki:2006}. The pseudocritical temperature $T_{pc}$ is known to about one percent~\cite{Bazavov:2019tc,Borsanyi:2020tc}. The equation of state (EoS) is known in the continuum limit~\cite{Borsanyi:2014eos,Bazavov:2014eos}, together with its Taylor expansion in $\mu_B$ up to sixth order~\cite{Bazavov:2017eos}. Lattice QCD also gives the cumulants of baryon number $B$, electric charge $Q$ and strangeness $S$ at $\mu_B=0$~\cite{Borsanyi:2012chi,Bazavov:2012fl,Borsanyi:2018,Bazavov:2020,Bollweg:2021}. These results constrain every effective model for $\mu_B/T\lesssim2$--3.

At larger $\mu_B$, the sign problem in lattice QCD simulations prevents direct lattice simulations. A critical endpoint (CEP), where a line of first-order transitions ends in a second-order point of the three-dimensional (3D) Ising universality class, is therefore still a conjecture~\cite{Stephanov:1998,Stephanov:1999,Stephanov:2004,FukushimaHatsuda:2011}. Early reweighting calculations placed it at $\mu_B\sim360$~MeV~\cite{FodorKatz:2004}. Later work did not confirm this value. The functional renormalization group (FRG) gives $(T,\mu_B)\approx(107,635)$~MeV~\cite{Fu:2020,Braun:2009epjc}. Dyson--Schwinger studies~\cite{Isserstedt:2019,Gunkel:2021} and holographic Bayesian analyses~\cite{Hippert:2024} give similar values. Pad\'e analyses of lattice Lee--Yang edge singularities point to $T\approx100$--105~MeV and $\mu_B\approx420$--430~MeV~\cite{Clarke:2025}. It apparent that all these estimates strongly depend on the method utilized.

Experiments search for the CEP through fluctuations of conserved charges~\cite{Hatta:2003,Stephanov:2009,Asakawa:2009,Athanasiou:2010,Stephanov:2011,Bzdak:2020}. Near the CEP, the correlation length $\xi$ grows and higher cumulants grow with higher powers of $\xi$ (Sec.~\ref{sec:scaling}). Net-baryon cumulants are measured as net-proton cumulants~\cite{Kitazawa:2012}. Their ratios do not depend on the volume and can be compared with ratios of susceptibilities~\cite{Ejiri:2006,Karsch:2011,Friman:2011}. The STAR experiment at RHIC measured net-proton cumulants up to fourth order in the first beam energy scan~\cite{STAR:2010,STAR:2014,STAR:2021prl,STAR:2021prc}, up to sixth order at higher energies~\cite{STAR:2023prl}, and proton cumulants up to sixth order at $\sqrt{s_{NN}}=3$~GeV~\cite{STAR:2023}. Here $\sqrt{s_{NN}}$ is the center-of-mass energy per nucleon pair. ALICE at the LHC measured cumulants up to third order~\cite{ALICE:2020,ALICE:2023}. STAR reported a non-monotonic energy dependence of the kurtosis ratio $C_4/C_2$~\cite{STAR:2021prl,STAR:2025bes2}, where $C_n$ is the $n$-th cumulant of the net-proton number. This behavior has been studied with effective models~\cite{Sarkar:2024,Shao:2018epjc,Li:2019epjc}, event generators~\cite{Jahan:2024} and critical hydrodynamics~\cite{Shen:2025,Parotto:2020}. Volume fluctuations~\cite{Skokov:2013}, baryon-number conservation~\cite{ALICE:2020}, resonance decays~\cite{Bluhm:2017epjc}, proton clusters~\cite{Bzdak:2017epjc} and the difference between protons and baryons~\cite{Kitazawa:2012,Asakawa:2016} make the interpretation of these data difficult.

Effective QCD-like chiral models cover the whole $T$--$\mu_B$ plane \cite{Tawfik:2014hwa,Tawfik:2014uka,Tawfik:2019tkp}. Examples are the linear-sigma model (LSM)~\cite{GellMann:1960,Lenaghan:2000,Schaefer:2009}, the Nambu--Jona-Lasinio (NJL) model~\cite{Nambu:1961} and their Polyakov-loop extensions~\cite{Fukushima:2004,Ratti:2006,Roessner:2007,Schaefer:2007pqm,Schaefer:2010}. They combine the chiral symmetry of QCD with $2+1$ flavors and the center symmetry of the pure gauge theory~\cite{Polyakov:1978,Pisarski:2000,Mocsy:2004}. In the mean-field approximation, they have a CEP, and also they allow high-order susceptibilities to be computed~\cite{Skokov:2011,Schaefer:2012,Friman:2011,Shao:2018epjc}. The SU(3) Polyakov linear-sigma model (PLSM) has been applied to the phase structure, meson masses, transport properties and higher moments~\cite{Tawfik:2014,Tawfik:2015}.

Reference~\cite{Tawfik:2026susy} extended the SU(3) PLSM by squarks of the three light flavors and by the color-octet sgluon. It studied the thermodynamics and the chiral and deconfinement signatures. It located the CEP from the cusp conditions, i.e., the conditions under which the order parameters stop being analytic, and found the PLSM endpoint at $(146.3,304.1)$~MeV. There are two reasons to add supersymmetric degrees of freedom (dof) to the LSM and the PLSM. First, in supersymmetric extensions of the Standard Model~\cite{WessZumino:1974,HaberKane:1985,Martin:1997} every colored fermion has a colored scalar partner. This scalar partner is thermally excited at temperatures near its mass. LHC searches constrain such states~\cite{ATLAS:2021,CMS:2020,PDG:2024}. Second, supersymmetric QCD is a laboratory for strongly coupled gauge dynamics~\cite{Witten:1981,Affleck:1984,Seiberg:1994}. Colored bosons differ from quarks in their statistics, their coupling to the Polyakov loop and their charges. They change the excitation spectrum. Therefore, they can change the fluctuations and the critical behavior.

In this work, we keep the parameters of Ref.~\cite{Tawfik:2026susy}, compute the fluctuations of the conserved charges and locate the CEP. The setting is SU(3) throughout. It has three colors ($N_c=3$), three light flavors $u$, $d$, $s$ ($N_f=2+1$) with the nonstrange and strange condensates $\sigma_x$ and $\sigma_y$, the U(3)$_L\times$U(3)$_R$ meson nonet and the SU(3) Polyakov loop (Secs.~\ref{sec:susylsm} and \ref{sec:susyplsm}). We ask the question whether supersymmetric dof bring the model closer to lattice QCD and to heavy-ion data. The main elements of the work are:
\begin{enumerate}
\item A common mean-field framework for the SU(3) SUSY-LSM and SUSY-PLSM, with gluinos added, a Polyakov-loop weight for the adjoint fields that vanishes in the confined phase, and both exact and softly broken supersymmetry~\cite{Girardello:1982} (Secs.~\ref{sec:susylsm} and \ref{sec:susyplsm}).
\item All susceptibilities $\chi^{BQS}_{ijk}$ up to eighth order, including the mixed ones \cite{Tawfik:2014uka,Tawfik:2014bna,Tawfik:2015tga}. The dependence through the mean fields is solved order by order with the exact Hessian (Sec.~\ref{sec:susc} and Appendix~\ref{sec:numerics}).
\item Cumulant ratios $R_{nm}=\chi_n/\chi_m$ and the charge correlators $C_{BS}$, $C_{QS}$ and $C_{BQ}$ over the whole $T$--$\mu_B$ plane (Secs.~\ref{sec:cumulants}, \ref{sec:phase} and \ref{sec:corr}).
\item The CEP from the cusp conditions and from four methods based on fluctuations, together with its shift with the superpartner masses (Sec.~\ref{sec:phase}).
\item A comparison with lattice QCD simulations and with STAR and ALICE experimental results, using the freeze-out points determined by STAR experiment and a hadron resonance gas (HRG) baseline \cite{Tawfik:2012si,Tawfik:2014uka,Tawfik:2014bna,Tawfik:2015tga} (Sec.~\ref{sec:compare}).
\item The origin of the differences from Ref.~\cite{Tawfik:2026susy} (Sec.~\ref{sec:preprint}).
\end{enumerate}

We know that no superpartners have been observed so far. LHC searches exclude squarks and gluinos much lighter than about 2~TeV in simplified scenarios~\cite{ATLAS:2021,CMS:2020,PDG:2024}. Therefore, our benchmark masses of 0.3--3~GeV are a theoretical laboratory for the effect of colored bosons and adjoint fermions on QCD thermodynamics, not a realistic spectrum. The heavy benchmark (HB), with masses of 2.0 and 2.3~GeV, shows the decoupling. It moves the CEP by at most 0.05~MeV. For a mass of 2~TeV the Boltzmann factor $e^{-m/T}$ is below $e^{-2800}$ for $T\le700$~MeV, and the supersymmetric extensions cannot be distinguished from the original models.

Section~\ref{sec:preprint} relates our framework to Ref.~\cite{Tawfik:2026susy}. Sections~\ref{sec:susylsm}--\ref{sec:cumulants} formulate the models and the fluctuation observables. Sections~\ref{sec:phase}--\ref{sec:compare} present the results and compare them with lattice QCD simulations and high-energy experiments. Sections~\ref{sec:discussion} and \ref{sec:concl} give the discussion and the conclusions. The numerical method and further details are collected in the appendices.

\section{Relation to the earlier SUSY-PLSM study}
\label{sec:preprint}

We adopt the chiral parameters of Ref.~\cite{Tawfik:2026susy} (its Table~A2, with the quark-meson coupling $g=6.5$), the same Polyakov-loop potential with $T_0=195.64$~MeV and the same meson-octet contribution weighted by $1-\phi\bar\phi$. Here, $\phi$ and $\bar\phi$ are the Polyakov-loop expectation values defined in Sec.~\ref{sec:susyplsm}. As in Ref.~\cite{Tawfik:2026susy}, the fermionic vacuum term is omitted. The main extensions are the inclusion of gluinos, the susceptibilities up to eighth order and a systematic comparison with heavy-ion data. The adjoint superpartners are also treated slightly differently. We weight them by $8\phi\bar\phi$, whereas Ref.~\cite{Tawfik:2026susy} used $9\phi\bar\phi-1$, Eq.~(\ref{eq:wA}). The two weights coincide only in the deconfined limit $\phi=\bar\phi\to1$.

With the same nominal coupling, $g=6.5$, our results differ from those of Ref.~\cite{Tawfik:2026susy} (Table~\ref{tab:preprint}). Our CEP chemical potential $\mucep$ is lower by about 130~MeV, our $T_{pc}$ is lower by 3.4~MeV, and the peak of the ratio $\chi_4^B/\chi_2^B$ of the fourth- to second-order baryon susceptibility is about four times larger. To find the origin, we changed the ingredients of the calculation one at a time.
\begin{enumerate}
\item \emph{Meson chemical potentials.} Removing $\mu_Q$ and $\mu_S$ from the meson-octet sector has no effect at $\mu_Q=\mu_S=0$, as expected.
\item \emph{Meson octet.} Removing the meson octet moves the CEP to $(149.0,187.6)$~MeV and lowers $T_{pc}$ to 153.4~MeV. The change of $\mucep$ goes in the right direction but is about ten times too small.
\item \emph{Definition of $T_{pc}$.} Reference~\cite{Tawfik:2026susy} defines $T_{pc}$ by the maximum of $|d\sigma_x/dT|$ on a coarser temperature grid. This accounts for at most 1.5~MeV in $T_{pc}$ and has no visible effect on the CEP.
\item \emph{Quark--meson coupling.} Lowering the coupling by 2.8\%, from $g=6.5$ to $g=6.32$, changes the light constituent-quark mass $m_l$ from 299.3 to 291.0~MeV and moves the CEP to $(144.2,306.2)$~MeV. This agrees with the CEP of Ref.~\cite{Tawfik:2026susy}, $(146.3,304.1)$~MeV, within about 2~MeV. The peak of $\chi_4^B/\chi_2^B$ drops to 3.65, within 5\% of the published value 3.82. The CEP of Ref.~\cite{Tawfik:2026susy} lies on our trajectory in $g$ (Fig.~\ref{fig:cepg}), between $g=6.3$ and $6.4$.
\end{enumerate}
Thus, the CEP is very sensitive to the effective coupling. Section~\ref{sec:gdep} gives $d\mucep/dg\approx-900$~MeV. The differences between the two calculations are therefore consistent with a mismatch of 2.8\% in the effective coupling. Such a mismatch may come from a different normalization of $g$, different vacuum condensates or a different numerical treatment of the quark loop. It exists without superpartners and has nothing to do with supersymmetry.

\begin{table}[tbp]
\caption{Comparison with Ref.~\cite{Tawfik:2026susy}, which uses the same chiral parameters and Polyakov-loop potential. Columns 3 and 4 give our results for $g=6.5$ and for $g=6.32$. Temperatures and chemical potentials are in MeV. In Ref.~\cite{Tawfik:2026susy}, $T_{pc}$ is the maximum of $|d\sigma_x/dT|$. The curvature $\kappa_2$,  Eq.~(\ref{eq:kappa}), is fitted to $T_{pc}(\mu_B)$ up to $\mu_B=110$~MeV ($g=6.5$) and 120~MeV ($g=6.32$). In the squark rows, all squark flavors have the common soft mass $m_{\sq}$, and $m_O$ is the sgluon mass}
\label{tab:preprint}
\centering
\begin{tabular}{llll}
\hline\noalign{\smallskip}
Quantity & Ref.~\cite{Tawfik:2026susy} & This work, $g=6.5$ & This work, $g=6.32$\\
\noalign{\smallskip}\hline\noalign{\smallskip}
$T_{pc}$ at $\bm\mu=0$ & 159.4 (158.0 on a 5 MeV grid) & 156.0 & 156.75\\
CEP $(\Tcep,\mucep)$ & $(146.25,\,304.14)$ & $(152.03,\,173.84)$ & $(144.21,\,306.24)$\\
$\mucep/\Tcep$ & 2.08 & 1.14 & 2.12\\
max $\chi^B_4/\chi^B_2$ at $\bm\mu=0$ & 3.82 & 14.5 & 3.65\\
$\kappa_2$ & -- & 0.0205 & 0.0207\\
\noalign{\smallskip}\hline\noalign{\smallskip}
\multicolumn{4}{l}{CEP shift $(\Delta\Tcep,\Delta\mucep)$ caused by superpartners}\\
squarks, $m_{\sq}=0.8$ GeV & $(-1.9,\,-0.5)$ & -- & $(-2.3,\,+7.1)$\\
squarks, $m_{\sq}=0.6$ GeV & $(-4.5,\,-9.6)$ & $(-6.4,\,+26.7)$ & $(-5.3,\,+8.2)$\\
squarks, $m_{\sq}=0.4$ GeV & $(-7.9,\,-60.4)$ & -- & $(-9.3,\,-24.5)$\\
sgluons, $m_O=0.3$ GeV & $(-5.1,\,-0.6)$ & -- & $(-5.5,\,+19.2)$\\
\noalign{\smallskip}\hline
\end{tabular}
\end{table}

The lower part of Table~\ref{tab:preprint} lists the CEP shifts caused by superpartners at $g=6.32$. The shifts of $\Tcep$ agree between the two studies within 1.4~MeV in all four cases. Both studies find that light squarks move the CEP to lower $\mu_B$, most strongly for $m_{\sq}=0.4$~GeV. For heavier squarks ($m_{\sq}\geq0.6$~GeV) and for sgluons, the shifts of $\mucep$ stay below 20~MeV in both studies but have opposite signs. For sgluons, the likely cause is the Polyakov-loop weight. At the CEP ($\phi\simeq0.38$, $\bar\phi\simeq0.42$), the factor $9\phi\bar\phi-1$ is about 0.45, while $8\phi\bar\phi\approx1.29$. Therefore, the sgluon contribution is almost three times larger here. Both works use the same weight for squarks, so this explanation does not hold for them. In both cases the effect is ten times smaller than the difference of 130~MeV discussed above.

Whether choosing $g=6.32$ improves agreement with lattice QCD results can only be partially assessed. As summarized in Tab.~\ref{tab:latt}, the deviation measures show only modest reductions, from 8.2 to 7.7 for $\chi_2^B$, from 11.2 to 10.8 for $\chi_2^S$, and from 169 to 161 for $C_{BS}$. In contrast, the peak value of $\chi_4^B/\chi_2^B$ decreases substantially, from 14.5 to 3.65. The curvature $\kappa_2=0.0207$ stays large, and the CEP lies near the boundary of the region where lattice QCD finds no sign of criticality. A CEP close to the FRG and lattice-based estimates needs $g\simeq5.8$-$6.1$, Tab.~\ref{tab:cepcomp}. We therefore keep $g=6.5$ as the main parameter set and use $g=6.32$ for the comparison with Ref.~\cite{Tawfik:2026susy}. The qualitative effect of the superpartners is the same for both couplings, although the size of the $\mucep$ shift is not.

The two works are complementary. Reference~\cite{Tawfik:2026susy} formulates the supersymmetric extension and studies the EoS. The present work adds gluinos and computes the quantities that heavy-ion experiments measure, namely the susceptibilities and correlators up to eighth order. It locates the CEP with four independent methods and compares the results with continuum lattice QCD and with STAR data from both beam energy scans (Sec.~\ref{sec:compare}).

\section{Supersymmetric extension of the linear-sigma model}
\label{sec:susylsm}

\subsection{The SU(3) linear-sigma model with quarks}

We use SU(3) color ($N_c=3$) and the chiral group SU(3)$_L\times$SU(3)$_R$ with $N_f=2+1$ quark flavors~\cite{GellMann:1960,Lenaghan:2000,Schaefer:2009}. The Lagrangian reads
\begin{equation}
\mathcal{L}=\mathcal{L}_\chi+\bar q\left[i\gamma^\mu\partial_\mu-g\,T_a(\sigma_a+i\gamma_5\pi_a)\right]q,
\label{eq:Lq}
\end{equation}
where $q=(u,d,s)^T$ is the quark field with $N_c=3$ colors, $\gamma^\mu$ and $\gamma_5$ are Dirac matrices and $g$ is the flavor-blind Yukawa (quark-meson) coupling. The mesonic part of Eq.~\eqref{eq:Lq} is
\begin{eqnarray}
\mathcal{L}_\chi &=& \Tr\!\left(\partial_\mu\Phi^\dagger\partial^\mu\Phi\right)-m^2\Tr\!\left(\Phi^\dagger\Phi\right) 
-\lambda_1\left[\Tr\!\left(\Phi^\dagger\Phi\right)\right]^2-\lambda_2\Tr\!\left(\Phi^\dagger\Phi\right)^2 
+ c\left[\det\Phi+\det\Phi^\dagger\right]+\Tr\!\left[H\left(\Phi+\Phi^\dagger\right)\right].
\label{eq:Lchi}
\end{eqnarray}
The complex $3\times3$ matrix $\Phi=T_a(\sigma_a+i\pi_a)$ contains the scalar ($\sigma_a$) and pseudoscalar ($\pi_a$) nonets. The generators are $T_a=\lambda_a/2$, $a=0,\dots,8$, with the Gell-Mann matrices $\lambda_a$ and $\lambda_0=\sqrt{2/3}\,\mathbf{1}$. The parameter $m^2$ is the tree-level mass parameter and $\lambda_1$, $\lambda_2$ are the quartic couplings. The determinant term with coefficient $c$ represents the U(1)$_A$ anomaly through the 't~Hooft interaction~\cite{tHooft:1976}. The term $H=T_ah_a$ breaks chiral symmetry explicitly.

In the mean-field approximation, only the scalar fields $\sigma_0$ and $\sigma_8$ acquire expectation values, $\bar\sigma_0$ and $\bar\sigma_8$. We rotate them to the nonstrange-strange basis,
\begin{equation}
\begin{pmatrix}\sigma_x \\ \sigma_y\end{pmatrix}=\frac{1}{\sqrt3}\begin{pmatrix}\sqrt2 & 1 \\ 1 & -\sqrt2\end{pmatrix}\begin{pmatrix}\bar\sigma_0 \\ \bar\sigma_8\end{pmatrix}.
\label{eq:rot}
\end{equation}
Inserting $\Phi\to{\rm diag}(\sigma_x/2,\sigma_x/2,\sigma_y/\sqrt2)$ into Eq.~(\ref{eq:Lchi}) gives the tree-level mesonic potential
\begin{eqnarray}
U_\chi(\sigma_x,\sigma_y) &=& \frac{m^2}{2}\left(\sigma_x^2 +\sigma_y^2\right)-h_x\sigma_x -h_y\sigma_y - \frac{c}{2\sqrt2}\,\sigma_x^2\sigma_y +\frac{2\lambda_1+\lambda_2}{8}\,\sigma_x^4 + \frac{\lambda_1}{2}\,\sigma_x^2\sigma_y^2 +\frac{\lambda_1+\lambda_2}{4}\,\sigma_y^4.
\label{eq:Uchi}
\end{eqnarray}
The quark masses follow from Eq.~(\ref{eq:Lq}):
\begin{equation}
m_l=\frac{g}{2}\,\sigma_x,\qquad m_s=\frac{g}{\sqrt2}\,\sigma_y ,
\label{eq:qmass}
\end{equation}
where $l=u,d$ denotes the degenerate light flavors. The explicit symmetry-breaking parameters follow from the partially conserved axial current. With the pion and kaon masses $m_\pi$, $m_K$ and decay constants $f_\pi$, $f_K$, they are $h_x=m_\pi^2f_\pi$ and $h_y=\sqrt2m_K^2f_K-m_\pi^2f_\pi/\sqrt2$. In vacuum, $\sigma_{x0}=f_\pi$ and $\sigma_{y0}=(2f_K-f_\pi)/\sqrt2$ at tree level. We use the parameter set of Ref.~\cite{Tawfik:2026susy}, listed in Appendix~\ref{app:params}. With it, the vacuum minimum of Eq.~(\ref{eq:Uchi}) lies at $\sigma_{x0}=92.09$~MeV and $\sigma_{y0}=94.33$~MeV, and the constituent masses are $m_l=299.3$~MeV and $m_s=433.6$~MeV.

\subsection{Superfield content and the supersymmetric Lagrangian}

In the supersymmetric extension, each quark flavor becomes a pair of chiral superfields, $Q_f$ in the fundamental and $\bar Q_f$ in the antifundamental representation of color SU(3). Their scalar components are the left- and right-handed squarks $\tilde q_{fL}$ and $\tilde q^{\,*}_{fR}$. The gluon becomes part of a vector superfield whose fermionic component is the gluino $\gl^a$, which is a Majorana color octet. Here, $a=1,\dots,8$ is the adjoint color index. The color-octet complex scalar $O^a$ (the sgluon) appears in $\mathcal N=2$ (Dirac-gaugino) extensions~\cite{Fox:2002,Kribs:2008,Plehn:2009,Choi:2008}. 

Following Ref.~\cite{Tawfik:2026susy}, we treat the meson matrix $\Phi$ as the scalar component of a composite chiral superfield $\hat\Phi$. Then, the quark-meson coupling of Eq.~(\ref{eq:Lq}) follows from the holomorphic superpotential
\begin{equation}
W=g\,\bar Q\,\hat\Phi\,Q.
\label{eq:W}
\end{equation}
The $F$-term contributions, $|\partial W/\partial Q|^2+|\partial W/\partial\bar Q|^2$, give the squarks the same background-dependent mass matrix as their quark partners when $\hat\Phi\to\langle\Phi\rangle$,
\begin{eqnarray}
V_F\supset\sum_f m_f^2\left(|\tilde q_{fL}|^2+|\tilde q_{fR}|^2\right),\qquad
m_f\in\{m_l,m_l,m_s\}. 
\label{eq:VF}
\end{eqnarray}
Here, $f=u,d,s$ labels the flavor. This is the supersymmetric relation between the masses of fermionic and bosonic partners. Supersymmetry is broken softly by~\cite{Girardello:1982,Martin:1997}
\begin{eqnarray}
-\mathcal{L}_{\rm soft} &=& m_{\sq}^2\sum_f\left(|\tilde q_{fL}|^2+|\tilde q_{fR}|^2\right) + \left(A\,g\,\tilde q^{\,*}_{R}\langle\Phi\rangle\tilde q_L+{\rm h.c.}\right) + \frac{m_{\gl}}{2}\,\gl^a\gl^a+m_O^2\,|O^a|^2.
\label{eq:soft}
\end{eqnarray}
Here, $m_{\sq}$, $m_{\gl}$ and $m_O$ are the soft masses of squarks, gluinos and sgluons. $A$ is the trilinear coupling. For $A\neq0$, the left-right mixing splits each squark flavor into two mass eigenstates, $M_{f\pm}^2=m_f^2+m_{\sq}^2\pm A\,m_f$. Following Ref.~\cite{Tawfik:2026susy}, we set $A=0$ throughout this work. For $A=0$, each flavor and color has two degenerate scalar states with masses
\begin{equation} 
M_f^2 = m_f^2 + m_{\sq}^2, 
\label{eq:Msq} 
\end{equation} 
where the soft mass $m_{\sq}$ lifts the squarks above their quark partners. Through Eq.~(\ref{eq:qmass}), $M_f$ is flavor dependent and depends on temperature and chemical potential through the chiral condensates. Therefore, the squarks stay coupled to the chiral order parameters and can act back on the chiral dynamics.

We omit three classes of interactions of supersymmetric QCD (SQCD). In the mean-field approximation each omission can be justified.
\begin{itemize}
\item The $D$-term quartic squark interactions, $g_s^2(\tilde q^\dagger T^a\tilde q)^2/2$ with the strong coupling $g_s$, vanish in a background without squark condensate, $\langle\tilde q\rangle=0$. Their thermal (Hartree) contributions are of the same order as the omitted mesonic fluctuations.
\item The quark-squark-gluino Yukawa interaction, $\sqrt{2}\,g_s(\tilde q^{*}T^{a}\tilde g\,q)$, enters the grand potential only at two loops, beyond the mean-field approximation used here.
\item As in Ref.~\cite{Tawfik:2026susy}, we do not include the fermionic superpartners of the mesonic fields (``mesinos''). As color singlets, they are expected to affect $\chi_Q$ and $\chi_S$ only weakly. For mesino masses at the soft-breaking scale their thermal contributions are Boltzmann suppressed, $\propto e^{-M_{\tilde\Phi}/T}$, at the temperatures considered here.
\end{itemize}
These choices define the effective model. They are not derived from SQCD, and the results of Secs.~\ref{sec:phase}--\ref{sec:compare} depend on them.

\subsection{Quantum numbers and chemical potentials}

Squarks carry the same baryon number ($B=1/3$), electric charge, and strangeness as their quark partners. Gluinos and sgluons are neutral under $B$, $Q$ and $S$. Each flavor couples to the chemical potentials through
\begin{equation}
\mu_f=B_f\mu_B+Q_f\mu_Q+S_f\mu_S,
\label{eq:muf}
\end{equation}
that is,
\begin{gather}
\mu_u=\frac{\mu_B}{3}+\frac{2\mu_Q}{3},\qquad \mu_d=\frac{\mu_B}{3}-\frac{\mu_Q}{3},\qquad \mu_s=\frac{\mu_B}{3}-\frac{\mu_Q}{3}-\mu_S. 
\label{eq:muf2}
\end{gather}
Here the strange quark carries $S=-1$.

\subsection{Mean-field grand potential of the SUSY-LSM}

At one loop, integrating out quarks, squarks, gluinos, and sgluons gives the grand potential per unit volume,
\begin{equation}
\Omega_{\rm SLSM}=U_\chi(\sigma_x,\sigma_y)+\Omega_q+\Omega_{\sq}+\Omega_{\gl}+\Omega_O .
\label{eq:OmSLSM}
\end{equation}
As in Ref.~\cite{Tawfik:2026susy}, we use the no-sea approximation. The divergent vacuum terms are dropped and only the thermal, medium-dependent terms are kept. The thermal parts read
\begin{eqnarray}
\Omega_q &=& -2N_cT\sum_f\int\!\frac{d^3k}{(2\pi)^3}\Big[\ln\!\big(1+e^{-(E_f-\mu_f)/T}\big)
 +\ln\!\big(1+e^{-(E_f+\mu_f)/T}\big)\Big],\label{eq:Omq0}\\
\Omega_{\sq}&=& +2N_cT\sum_f\int\!\frac{d^3k}{(2\pi)^3}\Big[\ln\!\big(1-e^{-(\tilde E_f-\mu_f)/T}\big) +\ln\!\big(1-e^{-(\tilde E_f+\mu_f)/T}\big)\Big],\label{eq:Omsq0}\\
\Omega_{\gl} &=& -d_{\gl}(N_c^2-1)\,T\int\!\frac{d^3k}{(2\pi)^3}\ln\!\big(1+e^{-E_{\gl}/T}\big),\label{eq:Omgl0} \\
\Omega_{O} &=& +d_O(N_c^2-1)\,T\int\!\frac{d^3k}{(2\pi)^3}\ln\!\big(1-e^{-E_O/T}\big),\label{eq:OmO0}
\end{eqnarray}
with the dispersion relations $E_f=\sqrt{k^2+m_f^2}$, $\tilde E_f=\sqrt{k^2+M_f^2}$, $E_{\gl}=\sqrt{k^2+m_{\gl}^2}$ and $E_O=\sqrt{k^2+m_O^2}$.
Note that the factor 2 in Eq.~(\ref{eq:Omq0}) counts the spin states. In Eq.~(\ref{eq:Omsq0}), it counts the two scalar states $\tilde q_L$ and $\tilde q_R$. For the Majorana gluino $d_{\gl}=2$, and for the complex sgluon $d_O=2$. In the LSM the gluino and sgluon terms do not depend on the order parameters, so they add to the pressure but not to the susceptibilities. In the PLSM, they couple to the Polyakov loop (Sec.~\ref{sec:susyplsm}).

\subsection{Exact versus softly broken supersymmetry}
\label{sec:exactsoft}

Two limits of Eq.~(\ref{eq:soft}) clarify its role. The first is exact supersymmetry ($m_{\sq}=m_{\gl}=m_O=0$, $A=0$). The squarks are degenerate with the quarks, $M_f=m_f$. The thermal ensemble still breaks supersymmetry, because fermions and bosons obey different boundary conditions in imaginary time, so equal masses do not give equal thermal contributions. At $\mu_f=0$, the squark terms enhance every even susceptibility, since Bose functions with small mass have large derivatives. For $M_f\to0$, the fourth and higher $\mu$-derivatives of Eq.~(\ref{eq:Omsq0}) diverge in the infrared. At $\mu_f\neq0$, the Bose distribution becomes singular when $|\mu_f|\to M_f(T,\mu)$, which signals Bose-Einstein condensation of squarks. In the restored phase, $m_l$ drops to a few MeV. Then, a ground state without squark condensate needs $|\mu_B|<3m_l(T,\mu_B)$, which in practice means $\mu_B\simeq0$. Going beyond this regime requires a squark condensate as an additional order parameter, which is outside the scope of this work. Therefore, we study the exact supersymmetric limit only at $\mu_B=\mu_Q=\mu_S=0$ (Secs.~\ref{sec:thermo} and \ref{sec:corr}). Thus, for $M_f>0$, all susceptibilities are derivatives at a regular point of the potential.

The second limit is soft breaking. For $m_{\sq},m_{\gl},m_O\gg T$, every superpartner contribution is Boltzmann suppressed. The leading term of Eq.~(\ref{eq:Omsq0}) is expressed as
\begin{equation}
\Omega_{\sq}\simeq-\frac{2N_c}{\pi^2}\sum_fM_f^2T^2K_2\!\left(\frac{M_f}{T}\right)\cosh\frac{\mu_f}{T},
\label{eq:boltz}
\end{equation}
where $K_2$ is the modified Bessel function. Together with Eq.~(\ref{eq:Msq}), this term sets how quickly the squarks decouple. Squarks shift the chiral condensates only through $\partial\Omega_{\sq}/\partial m_f=(m_f/M_f)\,\partial\Omega_{\sq}/\partial M_f$, which carries the factor $m_f/M_f$ in addition to the Boltzmann factor. For masses consistent with current LHC constraints, $m_{\sq},m_{\tilde g}\gtrsim 2~\mathrm{TeV}$~\cite{ATLAS:2021,CMS:2020}, the thermal contribution of the supersymmetric states is negligible, with Boltzmann weights of order $e^{-1.3\times10^{4}}$ at $T=150~\mathrm{MeV}$. Therefore, the 0.6 and $1.0~\mathrm{GeV}$ benchmarks adopted here should be regarded as theoretical probes of the role of colored supersymmetric dof in QCD thermodynamics (Sec.~\ref{sec:intro}), rather than as realistic mass spectra.

\section{Supersymmetric extension of the Polyakov linear-sigma model}
\label{sec:susyplsm}

\subsection{Polyakov loop and gluonic potential}

The Polyakov loop is the thermal Wilson line along the compact Euclidean time direction,
\begin{equation}
L(\vec x)=\mathcal{P}\exp\!\left[i\int_0^{1/T}\!d\tau\,A_4(\tau,\vec x)\right],
\label{eq:L}
\end{equation}
where $\mathcal{P}$ denotes path ordering, $\tau$ is the Euclidean time and $A_4$ represents the temporal component of the gluon field. Its normalized traces
\begin{eqnarray}
\phi=\frac{1}{N_c}\left\langle\Tr_cL\right\rangle,\qquad
\bar\phi=\frac{1}{N_c}\left\langle\Tr_cL^\dagger\right\rangle \label{eq:phi}
\end{eqnarray}
are order parameters of the $Z_3$ center symmetry of pure $SU(3)$ gauge theory~\cite{Polyakov:1978,Pisarski:2000}. In the mean-field approximation and in the Polyakov gauge, the temporal gauge field $A_4$ is constant and diagonal. The Polyakov-loop potential is~\cite{Roessner:2007}
\begin{eqnarray}
\frac{U_P(\phi,\bar\phi;T)}{T^4}&=&-\frac{a(T)}{2}\,\phi\bar\phi + b(T)\ln\!\Big[1-6\phi\bar\phi+4\left(\phi^3+\bar\phi^3\right) - 3\left(\phi\bar\phi\right)^2\Big],
\label{eq:UP}
\end{eqnarray}
with
\begin{eqnarray}
a(T)=a_0+a_1\frac{T_0}{T}+a_2\left(\frac{T_0}{T}\right)^2,\qquad
b(T)=b_3\left(\frac{T_0}{T}\right)^3 . \label{eq:abT}
\end{eqnarray}
The argument of the logarithm is the SU(3) Haar measure written in terms of $\phi$ and $\bar\phi$. It keeps the loops inside the physical domain. The temperature $T_0$ sets the deconfinement scale. We use the calibrated coefficients of Ref.~\cite{Tawfik:2026susy}, $a_0=3.51$, $a_1=-5.703$, $a_2=3.160$, $b_3=-0.369$ and $T_0=195.64$~MeV (Appendix~\ref{app:params}). For $T\to\infty$, $\phi\to1$ and $U_P/T^4\to-a_0/2$, so the gluon pressure approaches $a_0/2=1.755$. This agrees with the Stefan--Boltzmann (SB) value $16\pi^2/90=1.7546$ to 0.03\%.

\subsection{Polyakov-loop dressing of quarks and squarks}

In the Polyakov-loop background of Eq.~(\ref{eq:L}), a color-triplet fermion with energy $E$ contributes $-T\,\mathrm{Tr}_c\ln\!\big(1+L\,e^{-(E-\mu)/T}\big)$ to the grand potential for each momentum mode. For an SU(3) matrix with $\det L=1$ the characteristic polynomial gives
\begin{equation}
\det\nolimits_c\left(1+zL\right)=1+z\,\Tr_cL+z^2\,\Tr_cL^\dagger+z^3 ,
\label{eq:charpoly}
\end{equation}
where we used $\frac12[(\Tr_cL)^2-\Tr_cL^2]=\Tr_cL^\dagger$ for unitary $L$ with unit determinant. The mean-field replacement $\Tr_cL\to3\phi$, $\Tr_cL^\dagger\to3\bar\phi$ yields the Polyakov-dressed quark potential
\begin{equation}
\Omega_q=-2T\sum_f\int\!\frac{d^3k}{(2\pi)^3}\left[\ln\mathcal{D}^+_f+\ln\mathcal{D}^-_f\right],
\label{eq:Omq}
\end{equation}
with
\begin{eqnarray}
\mathcal{D}^+_f = 1+3\phi\,z_f^++3\bar\phi\,(z_f^+)^2+(z_f^+)^3,\qquad
\mathcal{D}^-_f = 1+3\bar\phi\,z_f^-+3\phi\,(z_f^-)^2+(z_f^-)^3 ,
\label{eq:Dpm}
\end{eqnarray}
where $z_f^\pm=e^{-(E_f\mp\mu_f)/T}$. For $\phi=\bar\phi=1$, $\mathcal{D}^\pm=(1+z^\pm)^3$ and Eq.~(\ref{eq:Omq}) reduces to Eq.~(\ref{eq:Omq0}). For $\phi=\bar\phi=0$ only the $z^3$ term survives, and quarks contribute in triplets of total baryon number one, which is the statistical-confinement mechanism of Polyakov-loop models~\cite{Fukushima:2004,Ratti:2006}.

For color-triplet scalars, the same steps, with the bosonic sign, give
\begin{equation}
\det\nolimits_c\left(1-wL\right)=1-3\phi\,w+3\bar\phi\,w^2-w^3\equiv\mathcal{B}(w;\phi,\bar\phi),
\label{eq:Bdet}
\end{equation}
where $w$ stands for the Boltzmann factor of a scalar mode. The Polyakov-dressed squark potential reads
\begin{equation}
\Omega_{\sq}=2T\sum_f\int\!\frac{d^3k}{(2\pi)^3}\left[\ln\mathcal{B}\big(w_f^+;\phi,\bar\phi\big)+\ln\mathcal{B}\big(w_f^-;\bar\phi,\phi\big)\right],
\label{eq:Omsq}
\end{equation}
with $w_f^\pm=e^{-(\tilde E_f\mp\mu_f)/T}$. Equation~(\ref{eq:Omsq}) is the form used in Ref.~\cite{Tawfik:2026susy}. The potential is well defined only if $\mathcal{B}>0$ for every momentum $k$, which holds for $|\mu_f|<M_f$ and $\phi,\bar{\phi}\in[0,1]$.

\subsection{Adjoint superpartners: gluinos and sgluons}
\label{sec:adjoint}

Gluinos and sgluons belong to the adjoint (octet) representation of $\mathrm{SU}(3)$, so their one-winding contribution is set by the adjoint Polyakov-loop trace, $\mathrm{Tr}\,L_A = |\mathrm{Tr}_c L|^2 - 1$. The naive mean-field replacement turns this into the weight $9\phi\bar{\phi}-1$. For $\phi\bar{\phi}<1/9$, the weight is negative, which gives an unphysical negative adjoint pressure in the confined regime. The weight used in Ref.~\cite{Tawfik:2026susy} has the same problem at $\phi=0$. In the confined phase, the correct Haar-average behavior is $\langle \mathrm{Tr}\,L_A\rangle = 0$, rather than $-1$. The mismatch arises because the mean-field substitution $\langle |\mathrm{Tr}\,L|^2\rangle \rightarrow |\langle \mathrm{Tr}\,L\rangle|^2$ neglects fluctuations of the Polyakov loop, specifically its variance, which remains finite even when $\langle \mathrm{Tr}\,L\rangle=0$. We use instead the \emph{Haar-improved} weight
\begin{equation}
w_A(\phi,\bar\phi)=(N_c^2-1)\,\phi\bar\phi=8\,\phi\bar\phi .
\label{eq:wA}
\end{equation}
Among center-invariant polynomials of this degree, it is the only weight that meets all four conditions:
\begin{enumerate}
\item it vanishes in the confined phase, $w_A(0,0)=0$, as the Haar average does,
\item it reproduces the free adjoint multiplicity, $w_A(1,1)=N_c^2-1$, in the deconfined limit,
\item it is invariant under center transformations, as the adjoint representation is, and
\item it is of the same polynomial degree in $(\phi,\bar\phi)$ as $|\Tr_cL|^2$.
\end{enumerate}
Then, the adjoint contribution is 
\begin{equation}
\Omega_{A}=-8\,\phi\bar\phi\,\big[P_{\gl}(T)+P_O(T)\big],
\label{eq:OmA}
\end{equation}
where $P_{\gl}$ and $P_O$ are the free pressures per color state of Eqs.~(\ref{eq:Omgl0}) and (\ref{eq:OmO0}):
\begin{eqnarray}
P_{\gl}(T)&=& d_{\gl}T\int\!\frac{d^3k}{(2\pi)^3}\ln\!\big(1+e^{-E_{\gl}/T}\big), \qquad 
P_O(T) = -d_OT\int\!\frac{d^3k}{(2\pi)^3}\ln\!\big(1-e^{-E_O/T}\big).
\label{eq:PglPO}
\end{eqnarray}
Equation~(\ref{eq:wA}) is our choice. Section~\ref{sec:cepshift} shows that gluinos alone shift the CEP very little, which bounds the effect of this choice. Since $\Omega_A$ depends on $\phi\bar\phi$, adjoint fields favor larger Polyakov loops. They carry no conserved charge, but they change the susceptibilities indirectly through the dressing of the quarks in Eq.~(\ref{eq:Dpm}).

\subsection{Meson gas}

The mean-field approximation misses the thermal pseudoscalar mesons, which dominate the pressure below $T_{pc}$. Following Ref.~\cite{Tawfik:2026susy}, we add an $\mathrm{SU}(3)$ pseudoscalar-octet meson gas with vacuum masses. Its contribution is weighted by $(1-\phi\bar{\phi})$, which switches it off gradually toward the deconfined phase,
\begin{equation}
\Omega_M=(1-\phi\bar\phi)\,T\sum_{i}\int\!\frac{d^3k}{(2\pi)^3}\ln\!\big(1-e^{-(E_i-\mu_i)/T}\big).
\label{eq:OmM}
\end{equation}
The sum runs over the eight states $\pi^0,\eta,\pi^\pm,K^\pm,K^0,\bar K^0$, with vacuum masses $m_i$, energies $E_i=\sqrt{k^2+m_i^2}$ and chemical potentials $\mu_i$. As an extension of Ref.~\cite{Tawfik:2026susy}, the charged mesons carry the chemical potentials of their valence content:
\begin{eqnarray}
\begin{array}{rcccl}
\mu_{\pi^\pm}&=&\pm(\mu_u-\mu_d)&=&\pm\mu_Q,\\
\mu_{K^\pm}&=&\pm(\mu_u-\mu_s)&=&\pm(\mu_Q+\mu_S),\\
\mu_{K^0}&=&-\mu_{\bar K^0}=\mu_d-\mu_s&=&\mu_S.
\end{array}
\label{eq:mumes}
\end{eqnarray}
Mesons carry no baryon number. They contribute directly to $\chi_Q$, $\chi_S$ and $\chi_{11}^{QS}$, and affect $\chi_B$ only indirectly, through the order parameters. Following Ref.~\cite{Tawfik:2026susy}, the mesonic contribution is omitted in the LSM, where no Polyakov-loop dynamics are present.

\subsection{Complete grand potential and gap equations}

The grand potential of the SUSY-PLSM is
\begin{equation}
\Omega=U_\chi(\sigma_x,\sigma_y)+T^4\,U_P(\phi,\bar\phi;T)+\Omega_q+\Omega_{\sq}+\Omega_A+\Omega_M.
\label{eq:Omega}
\end{equation}
It contains as special cases
\begin{itemize}
\item the PLSM, without the $\Omega_{\sq}$ and $\Omega_A$ terms,
\item the SUSY-LSM of Eq.~(\ref{eq:OmSLSM}), with $\phi=\bar\phi=1$ and no $U_P$ and $\Omega_M$, and 
\item the LSM, with only $U_\chi+\Omega_q$ at $\phi=\bar\phi=1$.
\end{itemize}
The physical state at given $T,\mu_B,\mu_Q,\mu_S$ is the global minimum of $\Omega$ with respect to the order parameters $\bm x=(\sigma_x,\sigma_y,\phi,\bar\phi)$,
\begin{equation}
\frac{\partial\Omega}{\partial\sigma_x}=\frac{\partial\Omega}{\partial\sigma_y}=\frac{\partial\Omega}{\partial\phi}=\frac{\partial\Omega}{\partial\bar\phi}=0 .
\label{eq:gap}
\end{equation}
The explicit form of Eqs.~(\ref{eq:gap}) is derived in Appendix~\ref{app:gap}. At $\mu_B\neq0$ the potential is real but not symmetric under $\phi\leftrightarrow\bar\phi$, and $\bar\phi>\phi$. Therefore, we treat $\phi$ and $\bar\phi$ as independent real variables~\cite{Roessner:2007}. The stationary point then need not be a minimum in the Polyakov-loop directions. We require only that the $(\sigma_x,\sigma_y)$ sector be stable, that is, that its Schur complement, Eq.~(\ref{eq:schur}), be positive definite. Among the solutions that meet this condition, we take the one with the lowest $\Omega$.

\section{Thermodynamics}
\label{sec:thermo}

\subsection{Pressure and first derivatives}

For each temperature $T$ and set of chemical potentials $\boldsymbol{\mu}=(\mu_B,\mu_Q,\mu_S)$, let $\bar{\mathbf{x}}(T,\boldsymbol{\mu})$ be the solution of the gap equations~(\ref{eq:gap}). We normalize the pressure to vanish in the vacuum,
\begin{eqnarray}
P(T,\bm\mu)=-\big[\Omega(\bar{\bm x};T,\bm\mu)-\Omega_0\big],\qquad
\Omega_0=U_\chi(\sigma_{x0},\sigma_{y0}). \label{eq:P}
\end{eqnarray}
Since $\partial\Omega/\partial\bm x=0$ at $\bar{\bm x}$, the first derivatives of $P$ are the explicit ones,
\begin{eqnarray}
\frac{dP}{dy} &=& -\frac{\partial\Omega}{\partial y}\bigg|_{\bar{\bm x}}-\underbrace{\frac{\partial\Omega}{\partial\bm x}}_{=0}\cdot\frac{d\bar{\bm x}}{dy}=-\frac{\partial\Omega}{\partial y}\bigg|_{\bar{\bm x}},\qquad 
y\in\{T,\mu_B,\mu_Q,\mu_S\}. \label{eq:envelope}
\end{eqnarray}
Therefore, the entropy and charge densities,
\begin{eqnarray}
s=\frac{\partial P}{\partial T}\bigg|_{\bm\mu},\qquad
n_X=\frac{\partial P}{\partial\mu_X}\bigg|_{T,\mu_{Y\neq X}},\qquad
X\in\{B,Q,S\} \label{eq:sn}
\end{eqnarray}
are integrals over distribution functions, at fixed order parameters. For the quarks, Eq.~(\ref{eq:Omq}) gives
\begin{eqnarray}
n_B^{(q)} &=& \frac{2}{3}\sum_f\int\!\frac{d^3k}{(2\pi)^3}\left[\frac{3\phi z^+_f+6\bar\phi(z^+_f)^2+3(z^+_f)^3}{\mathcal{D}^+_f} 
- \frac{3\bar\phi z^-_f+6\phi(z^-_f)^2+3(z^-_f)^3}{\mathcal{D}^-_f}\right].
\label{eq:nB}
\end{eqnarray}
The bracket is the Polyakov-dressed Fermi distribution summed over the three colors. For $\phi=\bar\phi=1$, the bracket reduces to $3/(e^{(E-\mu)/T}+1)$. The squark density has the same form with $\mathcal B$ of Eq.~(\ref{eq:Bdet}) and opposite signs of the linear and cubic terms.

\subsection{Energy density, trace anomaly, and heat capacity}

The energy density and the trace anomaly are given as
\begin{eqnarray}
\epsilon &=& -P+Ts+\sum_X\mu_Xn_X,
\label{eq:eps} \\
\frac{I}{T^4} &=& \frac{\epsilon-3P}{T^4}=T\frac{\partial}{\partial T}\left(\frac{P}{T^4}\right)\bigg|_{\bm\mu/T}.
\label{eq:I}
\end{eqnarray}
The second equality in Eq.~(\ref{eq:I}) follows from $T\,dP/dT=Ts+\sum_X\mu_Xn_X$, at fixed $\bm\mu/T$. The heat capacity, $c_V = T\,\partial s/\partial T=T(\partial^2 P/\partial T^2)_{\mu}$, depends on the explicit temperature dependence of the entropy and on the thermal response of the order parameters. A second temperature derivative of Eq.~(\ref{eq:envelope}), with $d\bar{\bm x}/dT=-\mathsf{H}^{-1}\bm g_T$, gives
\begin{eqnarray}
\frac{c_V}{T} &=& \frac{\partial^2P}{\partial T^2}=-\frac{\partial^2\Omega}{\partial T^2}+\bm g_T^{\,T}\,\mathsf{H}^{-1}\,\bm g_T, \\
\bm g_T &=& \frac{\partial^2\Omega}{\partial T\,\partial\bm x}, \\
\mathsf H &=& \frac{\partial^2\Omega}{\partial\bm x\,\partial\bm x}.
\label{eq:d2PdT2}
\end{eqnarray}
The first term is the explicit temperature dependence of $\Omega$. The second term is the thermal response of the equilibrium order parameters. Where $\mathsf H$ should be positive definite, the response term is non-negative and enhances $c_V$. Near a critical point the smallest eigenvalue of $\mathsf H$ goes to zero and the response term makes $c_V$ grow and finally diverge. The same Hessian structure controls the derivatives with respect to the chemical potentials (Sec.~\ref{sec:implicit}).

\subsection{Speed of sound}

At fixed entropy per baryon, the speed of sound is obtained from the thermodynamic relation $c_s^2=(\partial P/\partial\epsilon)_{s/n_B}$. Restricting attention to $\mu\equiv\mu_B$ with $\mu_Q=\mu_S=0$, and introducing the susceptibilities $\chi_{TT}=\partial^2P/\partial T^2$, $\chi_{T\mu}=\partial^2P/\partial T\,\partial\mu$, and $\chi_{\mu\mu}=\partial^2P/\partial\mu^2$, one finds
\begin{equation}
c_s^2=\frac{n^2\chi_{TT}-2sn\,\chi_{T\mu}+s^2\chi_{\mu\mu}}{(\epsilon+P)\left(\chi_{TT}\chi_{\mu\mu}-\chi_{T\mu}^2\right)} .
\label{eq:cs2}
\end{equation}
Here, $n\equiv n_B$, while Eq.~(\ref{eq:cs2}) follows from $dP=s\,dT+n\,d\mu$, $d\epsilon=T\,ds+\mu\,dn$ and $\epsilon+P=Ts+\mu n$ along an adiabat, $n\,ds=s\,dn$, especially after eliminating $dT$. At $\mu=0$, it reduces to $c_s^2=s/c_V$. Thus, sound propagation is governed by the same response functions as the fluctuations. Near CEP the singular susceptibilities leave nonanalytic structures in $c_s^2$. All second derivatives in Eq.~(\ref{eq:cs2}) contain response terms like the one in Eq.~(\ref{eq:d2PdT2}). We evaluate them exactly with the method of Appendix~\ref{sec:numerics}.

\subsection{Stefan--Boltzmann limits}
\label{sec:SB}

\begin{table}[tbp]
\caption{Degrees of freedom and Stefan--Boltzmann limits of $P/T^4$ and $\chi^B_2$ for massless fields, $N_c=3$, $N_f=3$, $\mu=0$. The squark entry for $\chi_2^B$ is a formal $M_f\to0$ limit (Sec.~\ref{sec:exactsoft}).}
\label{tab:SB}
\begin{tabular}{lccc}
\hline\noalign{\smallskip}
Field & $n_b$ or $\frac78n_f$ & $P_{\rm SB}/T^4$ & $\chi^B_{2,\rm SB}$\\
\hline
gluons ($2\times8$) & 16 & 1.755 & 0\\
quarks ($2\times2\times3\times3$) & 31.5 & 3.454 & 1/3\\
squarks ($2\times2\times3\times3$) & 36 & 3.948 & 2/3\\
gluinos ($2\times8$, Majorana) & 14 & 1.535 & 0\\
sgluons ($2\times8$) & 16 & 1.755 & 0\\
\hline
QCD ($g$+$q$) & 47.5 & 5.209 & 1/3\\
SQCD, $\mathcal N=1$ ($g$+$q$+$\sq$+$\gl$) & 97.5 & 10.69 & 1\\
\noalign{\smallskip}\hline
\end{tabular}
\end{table}

In the high-temperature limit, where all particle masses become negligible and the Polyakov-loop variables approach $\phi=\bar\phi=1$, the pressure approaches its SB limit value,
\begin{equation}
\frac{P}{T^4}=\frac{\pi^2}{90}\left(n_b+\frac{7}{8}n_f\right). \nonumber
\end{equation}
Here, $n_b$ and $n_f$ are the numbers of bosonic and fermionic dof. Table~\ref{tab:SB} lists them for SU(3) color and three flavors. The same limit is a benchmark for the susceptibilities. For
\begin{eqnarray}
\chi_2=\left.\frac{\partial^2(P/T^4)}{\partial\hat{\mu}^{\,2}}\right|_{\hat{\mu}=0},\qquad
\hat{\mu}=\frac{\mu}{T}, \nonumber
\end{eqnarray}
each massless fermionic dof (one spin, color and flavor state) with charge $q$ contributes, together with its antiparticle, $q^2/6$. A complex bosonic dof presumably contributes $q^2/3$. The $18$ quark dof with baryon number $B=1/3$ yield $\chi_2^B=1/3$, and the $18$ squark dof contribute twice as much, giving $\chi_2^B=2/3$.

The gluonic sector has the right limit too so that $a_0/2$ reproduces the gluon SB value (Sec.~\ref{sec:susyplsm}). The quarks approach their SB limit more slowly, because the explicit symmetry-breaking field $h_x$ keeps $\sigma_x$ finite even at high temperature (Sec.~\ref{sec:compare}).

\section{Susceptibilities of conserved charges}
\label{sec:susc}

The susceptibilities of baryon number $B$, electric charge $Q$, and strangeness $S$ are derivatives of $P/T^4$ with respect to $\muh_X=\mu_X/T$ at fixed $T$~\cite{Karsch:2003a,Ejiri:2006,Borsanyi:2012chi,Bazavov:2012fl}
\begin{equation}
\chi^{BQS}_{ijk}(T,\bm\mu)=\frac{\partial^{\,i+j+k}\,(P/T^4)}{\partial\muh_B^{\,i}\,\partial\muh_Q^{\,j}\,\partial\muh_S^{\,k}}\bigg|_T .
\label{eq:chidef}
\end{equation}
We denote diagonal susceptibilities by $\chi_n^X$ (for example, $\chi_4^B \equiv \chi_{400}^{BQS}$) and mixed susceptibilities by $\chi_{mn}^{XY}$ (for example, $\chi_{11}^{BQ} \equiv \chi_{110}^{BQS}$). We work in the grand-canonical ensemble with $\mu_B$, $\mu_Q$ and $\mu_S$ as independent variables. Unlike studies that impose strangeness neutrality~\cite{Bazavov:2012fo,Borsanyi:2014fo}, we impose no such constraint. Unless stated otherwise, all results are at $\mu_Q=\mu_S=0$.

\subsection{Flavor and charge bases}

Quarks and squarks feel the chemical potentials only through the flavor potentials of Eq.~(\ref{eq:muf2}),
\begin{eqnarray}
\mu_f=\sum_{X}q^f_X\,\mu_X,\qquad
q^u=\Big(\tfrac13,\tfrac23,0\Big),\qquad q^d=\Big(\tfrac13,-\tfrac13,0\Big),\qquad q^s=\Big(\tfrac13,-\tfrac13,-1\Big) \label{eq:qf}
\end{eqnarray}
where each vector lists the baryon number, electric charge, and strangeness $(q_B,q_Q,q_S)$ of the flavor. By the chain rule, $\partial/\partial\muh_X=\sum_f q^f_X\,\partial/\partial\muh_f$, so
\begin{equation}
\begin{split}\chi^{BQS}_{ijk}={}&\sum_{\{f_a\}}\Big(\prod_{a=1}^{i}q^{f_a}_B\Big)\Big(\prod_{a=i+1}^{i+j}q^{f_a}_Q\Big)\Big(\prod_{a=i+j+1}^{i+j+k}q^{f_a}_S\Big) 
 \frac{\partial^{\,i+j+k}(P/T^4)}{\partial\muh_{f_1}\cdots\partial\muh_{f_{i+j+k}}} .\end{split}
\label{eq:chiXf}
\end{equation}
At second order, this gives
\begin{align}
\chi^B_2&=\tfrac19\big(\chi^u_2+\chi^d_2+\chi^s_2+2\chi^{ud}_{11}+2\chi^{us}_{11}+2\chi^{ds}_{11}\big),\label{eq:chiB2f}\\
\chi^Q_2&=\tfrac19\big(4\chi^u_2+\chi^d_2+\chi^s_2-4\chi^{ud}_{11}-4\chi^{us}_{11}+2\chi^{ds}_{11}\big),\label{eq:chiQ2f}\\
\chi^S_2&=\chi^s_2,\qquad \chi^{BS}_{11}=-\tfrac13\big(\chi^s_2+\chi^{us}_{11}+\chi^{ds}_{11}\big),\label{eq:chiS2f}\\
\chi^{QS}_{11}&=-\tfrac13\big(2\chi^{us}_{11}-\chi^{ds}_{11}-\chi^s_2\big),\nonumber\\
\chi^{BQ}_{11}&=\tfrac19\big(2\chi^u_2-\chi^d_2-\chi^s_2+\chi^{ud}_{11}+\chi^{us}_{11}-2\chi^{ds}_{11}\big).\label{eq:chiQS2f}
\end{align}
In an ideal quark gas, the off-diagonal flavor terms vanish. In our model, they come from the shared order parameters. The condensate $\sigma_x$ couples $u$ and $d$, the Polyakov loops couple all flavors, and the 't~Hooft term $c$ in $U_\chi$ couples $\sigma_x$ to $\sigma_y$. The meson octet, Eq.~(\ref{eq:OmM}), depends on $\mu_Q$ and $\mu_S$ directly and does not fit Eq.~(\ref{eq:chiXf}). We therefore differentiate with respect to $\muh_B,\muh_Q,\muh_S$ in the numerics and use Eq.~(\ref{eq:chiXf}) only as a check (Appendix~\ref{app:checks}).

\subsection{Implicit response of the order parameters}
\label{sec:implicit}

Let $\mathbf{x}=(\sigma_x,\sigma_y,\phi,\bar{\phi})$ denote the set of order parameters, and let $y$ represent a generic control variable, such as $\hat{\mu}_B$, $\hat{\mu}_Q$, $\hat{\mu}_S$, or any linear combination thereof. We write $\Omega_{,y}$ and $\Omega_{,a}$ for the partial derivatives of $\Omega$ with respect to $y$ and to the component $x_a$. At equilibrium, the gap equations $\Omega_{,a}(\bar{\mathbf{x}}(y),y)=0$ hold for all $y$. Differentiating them with respect to $y$ gives the linear-response equations
\begin{equation}
\sum_b H_{ab}\,\frac{d\bar x_b}{dy}=-\Omega_{,ay},\qquad H_{ab}=\Omega_{,ab}\big|_{\bar{\bm x}} .
\label{eq:dxdy}
\end{equation}
With Eq.~(\ref{eq:envelope}), the second derivative of $P/T^4$ becomes
\begin{eqnarray}
\chi_2\equiv\frac{d^2(P/T^4)}{dy^2} &=& -\frac{1}{T^4}\Big[\Omega_{,yy}+\sum_a\Omega_{,ay}\frac{d\bar x_a}{dy}\Big]
= \underbrace{-\frac{\Omega_{,yy}}{T^4}}_{\chi_2^{\rm expl}}+\frac{1}{T^4}\sum_{ab}\Omega_{,ay}\,\big(H^{-1}\big)_{ab}\,\Omega_{,by} .
\label{eq:chi2impl}
\end{eqnarray}
The first term is an ideal quasiparticle gas with frozen masses and loops. The second is the mean-field enhancement. It is positive for positive-definite $H$, so $\chi_2\ge\chi_2^{\rm expl}$. It diverges when an eigenvalue of $H$ vanishes, which is the mean-field origin of the divergent $\chi^B_2$ at a critical point~\cite{Stephanov:1998,Hatta:2003}. At finite $\mu$, $H$ is not positive definite. With $\phi$ and $\bar\phi$ treated as independent real fields, the solution is a saddle in the $(\phi,\bar\phi)$ plane~\cite{Roessner:2007,FukushimaHatsuda:2011}. The relevant curvature is the chiral one after the loops have relaxed. Splitting $H$ into chiral ($\chi$) and Polyakov ($P$) blocks, it is the Schur complement
\begin{eqnarray}
\mathcal{M}^2 &=& H_{\chi\chi}-H_{\chi P}\,H_{PP}^{-1}\,H_{P\chi}, \qquad
m^2_{\rm eff} = \min \operatorname{spec}\mathcal{M}^2, \qquad
\xi = m_{\rm eff}^{-1}. 
\label{eq:schur}
\end{eqnarray}
Since $\sigma_x,\sigma_y$ are canonically normalized in Eq.~(\ref{eq:Lchi}), $m_{\rm eff}$ is a screening mass and $\xi$ a correlation length (without wave-function renormalization). A phase is stable if $\mathcal{M}^2>0$. Spinodals are lines with $m^2_{\rm eff}=0$, and they merge at the CEP.

\subsection{Higher orders}
\label{sec:higher}

Let $\bar x^{(m)}_a=d^m\bar x_a/dy^m$. Differentiating the gap equation $n$ times yields
\begin{equation}
0=\frac{d^n\Omega_{,a}}{dy^n}=\sum_bH_{ab}\,\bar x^{(n)}_b+R^{(n)}_a\big[\bar{\bm x}^{(1)},\dots,\bar{\bm x}^{(n-1)}\big],
\label{eq:faa}
\end{equation}
where $R_a^{(n)}$ collects the polynomial combinations of lower-order derivatives generated by the Faà di Bruno recursion. The matrix $H$ is the same at every order, so each order costs one linear solve. For example,
\begin{eqnarray}
\bar x^{(2)}_a &=& -\sum_bH^{-1}_{ab}\Big[\Omega_{,byy} + 2\sum_c\Omega_{,bcy}\bar x^{(1)}_c + \sum_{cd}\Omega_{,bcd}\bar x^{(1)}_c\bar x^{(1)}_d\Big],
\label{eq:x2}
\end{eqnarray}
while $\chi_2$ is given by Eq.~(\ref{eq:chi2impl}). At third and fourth order, one finds
\begin{eqnarray}
\chi_3 &=& -\frac{1}{T^4}\Big[\Omega_{,yyy}+3\sum_a\Omega_{,ayy}\bar x^{(1)}_a+3\sum_{ab}\Omega_{,aby}\bar x^{(1)}_a\bar x^{(1)}_b 
+\sum_{abc}\Omega_{,abc}\bar x^{(1)}_a\bar x^{(1)}_b\bar x^{(1)}_c\Big],
\label{eq:chi3impl}\\
\chi_4 &=& -\frac{1}{T^4}\Big[\Omega_{,yyyy}+ 4\sum_a\Omega_{,ayyy}\bar x^{(1)}_a 
+ 6\sum_{ab}\Omega_{,abyy}\bar x^{(1)}_a\bar x^{(1)}_b 
+ 4\sum_{abc}\Omega_{,abcy}\bar x^{(1)}_a\bar x^{(1)}_b\bar x^{(1)}_c \nonumber \\
&+& \sum_{abcd}\Omega_{,abcd}\bar x^{(1)}_a\bar x^{(1)}_b\bar x^{(1)}_c\bar x^{(1)}_d 
- 3\sum_{abcd}\bar x^{(2)}_c H_{ca}H^{-1}_{ab}H_{bd}\bar x^{(2)}_d\Big].
\label{eq:chi4impl}
\end{eqnarray}
The third-order susceptibility $\chi_3$ depends only on the first-order response $\bar{\mathbf{x}}^{(1)}$. Appendix~\ref{app:derivs} shows that this is a general property of the expansion. Because $\Omega$ is stationary in the order parameters, an error in $\bar{\mathbf{x}}$ changes the pressure only at second order. The response coefficients up to order $k$ therefore fix all cumulants through order $2k+1$,
\begin{equation} \bar{\bm x}^{(1)},\dots,\bar{\bm x}^{(k)}\ \Longrightarrow\ \chi_1,\dots,\chi_{2k+1}\ \text{exactly}. \label{eq:2n1} \end{equation}
This is the thermodynamic analogue of Wigner's $(2n+1)$ theorem. It reduces the cost of high-order cumulants. For example, $\chi_8$ needs the response only up to fourth order. We verified Eq.~(\ref{eq:2n1}) numerically to machine precision (Appendix~\ref{app:checks}).

These expressions also show how the higher cumulants grow near a soft mode of $\mathcal{M}^2$. Projecting the fluctuations onto the critical direction, $\delta\bar{x}=\varphi\,\mathbf{v}_0$, gives the effective Landau functional
\begin{equation}
\mathcal{F}(\varphi)=\frac{1}{2}\,\xi^{-2}\varphi^2
+\frac{1}{3}\lambda_3\varphi^3
+\frac{1}{4}\lambda_4\varphi^4
-h(\hat{\mu})\,\varphi, \nonumber
\end{equation}
where $\mathbf{v}_0$ is the eigenvector of the soft mode, $\lambda_3$ and $\lambda_4$ are the effective cubic and quartic couplings and $h$ is the field conjugate to $\varphi$. Each cumulant $\chi_n$ is then a sum of tree diagrams with $n$ external legs and propagators proportional to $\xi^2$, and its scaling is set by the vertices. When cubic vertices dominate, $\chi_n \propto \lambda_3^{\,n-2}\,\xi^{\,2(2n-3)}$, whereas quartic interactions alone lead to $\chi_{2m}\propto \lambda_4^{\,m-1}\,\xi^{\,2(3m-2)}$. Each further derivative adds powers of $\xi$, so the higher cumulants grow faster. In the mean-field scaling region $\lambda_3\propto\lambda_4\langle\varphi\rangle\propto\xi^{-1}$, so all trees scale alike:
\begin{equation}
\chi_n\propto\xi^{\,3n-4}.
\label{eq:chixi}
\end{equation}
Section~\ref{sec:scaling} derives the same exponent from the scaling form of the free energy, and Sec.~\ref{sec:phase} tests it.

\subsection{Temperature and mixed derivatives}

The same formalism gives temperature derivatives. We introduce the trajectory
\begin{equation} 
T(t)=T_0(1+d_T\,t),\qquad \mu_X(t)=\mu_{X,0}+d_X\,T_0\,t , \label{eq:line} 
\end{equation} 
where $T_0$ and $\mu_{X,0}$ define the expansion point (here $T_0$ is not the Polyakov-loop parameter), and $d_T$, $d_X$ fix the direction. We expand $P(t)/T_0^4=\sum_{n=0}^{\infty} c_n\, t^n$ about $t=0$. The coefficients $c_n$ give the response along the chosen direction in $(T,\mu_B,\mu_Q,\mu_S)$ space. With $d_B=1$ and all other coefficients zero, $n!\,c_n=\chi_n^B$. In the thermal direction ($d_T=1$), $c_1=s/T_0^3$ and $2c_2=T_0^2\,\partial_T^2P/T_0^4$, which enter the heat capacity and the speed of sound.

Mixed temperature-density derivatives follow from a combined direction. For $d_T=d_B=1$,
\begin{equation}
2c_2 = \frac{T_0^2}{T_0^4} \left(P_{,TT}+2P_{,T\mu}+P_{,\mu\mu}\right), \nonumber
\end{equation}
so that
\begin{equation} 
\frac{\chi_{T\mu}}{T_0^2}=\frac12 \Big[ 2c_2\big|_{d_T=d_B=1}-2c_2\big|_{d_T=1,d_B=0}-\chi_2^B \Big]. 
\label{eq:polar} 
\end{equation} 
Directional derivatives thus give pure and mixed response functions in one framework.

Mixed susceptibilities also follow from fluctuations of linear combinations of charges. Along $\bm e_X+\lambda\bm e_Y$,
\begin{eqnarray}
\frac{d^4}{dt^4}\frac{P\big(\bm\mu_0+t\,T(\bm e_X+\lambda\bm e_Y)\big)}{T^4}\bigg|_{t=0}
= \sum_{m=0}^{4}\binom{4}{m}\lambda^{m}\chi^{XY}_{4-m,m}.
\label{eq:polar4}
\end{eqnarray}
At second order,
\begin{equation}
\chi^{XY}_{11} = \frac{1}{2}\Big[\chi_2(\lambda=1)-\chi_2^X-\chi_2^Y\Big]. \nonumber
\end{equation}
At fourth order, the values $\lambda\in\{1,-1,2\}$ give a linear $3\times3$ system for $\chi^{XY}_{31}$, $\chi^{XY}_{22}$ and $\chi^{XY}_{13}$. Its determinant is $1152$, so the solution is unique.

\subsection{Checks inherited from QCD}

Three exact properties of QCD susceptibilitiesare conditions that any effective description must satisfy. We use all three to test the numerics:
\begin{enumerate}
\item \emph{Charge-conjugation symmetry.} At vanishing chemical potentials, $\bm\mu=0$, all generalized susceptibilities with odd $i+j+k$ must vanish. Equivalently, $\chi_n(\hat{\mu})$ is an even (odd) function of $\hat{\mu}$ for even (odd) $n$. This tests the derivatives and their numerical accuracy.
\item \emph{Stefan--Boltzmann limits.} For massless quarks at $\bm\mu=0$, the susceptibilities approach the SB values~\cite{Karsch:2003b}
\begin{eqnarray}
\chi_2^B=\frac13,\qquad
\chi_4^B=\frac{2}{9\pi^2},\qquad
\chi_{n\ge 6}^B=0,\qquad
\chi_2^Q=\frac23,\qquad
\chi_2^S=1. 
\end{eqnarray}
Massless squarks add $\chi_2^B=2/3$,  Tab.~\ref{tab:SB}. Unlike fermions, massless bosons give infrared-divergent higher susceptibilities, $\chi_n\propto\sum_{k\ge1}k^{\,n-4}$, so $\chi_{n\ge4}$ diverges for $M_f\to0$. In the exact supersymmetric limit the squark mass is $M_f=m_f>0$, so all susceptibilities stay finite, but those with $n\ge4$ are strongly enhanced in the infrared. Therefore, we restrict the exact-SUSY analysis to $\bm\mu=0$ (Sec.~\ref{sec:exactsoft}) and treat its higher-order values as qualitative.
\item \emph{Hadron-gas limit.} For a dilute gas of baryons with Boltzmann statistics, the cumulant ratios obey
\begin{eqnarray}
\frac{\chi_n^B}{\chi_2^B}=1 \quad \text{(even \(n\))},\qquad
\frac{\chi_n^B}{\chi_2^B} = \tanh(\mu_B/T) \quad \text{(odd \(n\))}. 
\end{eqnarray}
Although baryons are not explicitly incorporated into the model, its low-temperature behavior reflects certain features of baryonic excitations. Specifically, $\mathcal{D}^{\pm}!\to 1+z^3$ selects three-quark contributions with baryon number one, allowing the corresponding hadron-gas ratios to emerge~\cite{Fukushima:2004,Skokov:2010vac}.
\end{enumerate}

\section{Cumulants and their ratios}
\label{sec:cumulants}

\subsection{Cumulants and moments}

The cumulants of the net charge $N_X$ in a volume $V$ are derivatives of the logarithm of the grand-canonical partition function, $\ln\mathcal{Z}=PV/T$,
\begin{eqnarray}
C^X_n=\frac{\partial^n\ln\mathcal{Z}}{\partial\muh_X^n}=VT^3\chi^X_n,\qquad
C^{XY}_{mn}=VT^3\chi^{XY}_{mn}. \label{eq:Cn}
\end{eqnarray}
With $\delta N=N-\langle N\rangle$, the first four cumulants are expressed as
\begin{equation}
C_1=\langle N\rangle,\qquad C_2=\langle(\delta N)^2\rangle,\qquad C_3=\langle(\delta N)^3\rangle,\qquad
C_4=\langle(\delta N)^4\rangle-3\langle(\delta N)^2\rangle^2.
\label{eq:Cmom}
\end{equation}
In general, from $\ln\langle e^{s\,\delta N}\rangle=\sum_nC_ns^n/n!$, the cumulants obey
\begin{eqnarray}
C_n=\langle(\delta N)^n\rangle-\sum_{m=2}^{n-2}\binom{n-1}{m-1}C_m\,\langle(\delta N)^{n-m}\rangle,\qquad
n\ge 4. \label{eq:Crec}
\end{eqnarray}
The first four cumulants give the mean, variance, skewness and excess kurtosis, respectively,
\begin{equation}
M=C_1,\qquad\sigma^2=C_2,\qquad S=\frac{C_3}{C_2^{3/2}},\qquad\kappa=\frac{C_4}{C_2^{2}} .
\label{eq:MSK}
\end{equation}
All ratios below refer to net charges. We write them as $R_{mn}=\chi_m/\chi_n$, in which the volume cancels,
\begin{eqnarray}
\begin{array}{lll}
R_{12}=\frac{\chi_1}{\chi_2}=\frac{M}{\sigma^2}, & R_{21}=\frac{\sigma^2}{M}, & R_{32}=S\sigma,\\[4pt]
R_{42}=\kappa\sigma^2, & R_{31}=\frac{S\sigma^3}{M}, & R_{62}=\frac{\chi_6}{\chi_2},\\[4pt]
R_{82}=\frac{\chi_8}{\chi_2}, & R_{51}=\frac{\chi_5}{\chi_1}, & R_{71}=\frac{\chi_7}{\chi_1}.
\end{array}
\end{eqnarray}
Being volume-independent, these ratios can be compared directly with lattice QCD simulations and with experimental results. The comparison with experiment, however, involves effects that our model does not include~\cite{Kitazawa:2012,Bzdak:2020}, namely,
\begin{enumerate}
\item experiments measure net protons, but not net baryons~\cite{Kitazawa:2012},
\item global baryon conservation changes cumulants beyond second order~\cite{Bzdak:2020,BraunMunzinger:2009},
\item a finite acceptance pushes ratios toward Poisson values, and
\item volume fluctuations and efficiency corrections affect $C_{n\ge3}$.
\end{enumerate}
Therefore, we use the measurement of fluctuations only for trends. No parameter is adjusted to them (Sec.~\ref{sec:compare}).

\subsection{Correlators between charges}

Mixed susceptibilities show which dof carry the charges. We use the following ratios~\cite{Koch:2005,Bazavov:2012fl,Borsanyi:2012chi}
\begin{eqnarray}
C_{BS}=-3\,\frac{\chi^{BS}_{11}}{\chi^S_2},\qquad
C_{QS}=3\,\frac{\chi^{QS}_{11}}{\chi^S_2},\qquad
C_{BQ}=\frac{\chi^{BQ}_{11}}{\chi^Q_2}. \label{eq:CBS}
\end{eqnarray}
In a free quark gas, strangeness sits only on $s$ quarks ($B=1/3$, $Q=-1/3$, $S=-1$), and Eq.~(\ref{eq:chiS2f}) gives $\chi^{BS}_{11}=-\chi^S_2/3$ and $\chi^{QS}_{11}=\chi^S_2/3$, so $C_{BS}=C_{QS}=1$. In a hadron gas, most strangeness sits on kaons with $B=0$, so $C_{BS}$ is small at low $T$. On the lattice, $C_{BS}$ is about $2/3$ at $T_{pc}$ and close to one above 250~MeV~\cite{Bazavov:2012fl,Borsanyi:2012chi}. Squarks carry the same quark charges, so $C_{BS},C_{QS}\to1$ also with SUSY-extension. Gluinos and sgluons are neutral. In our model, the suppression of $C_{BS}$ below $T_{pc}$ comes mainly from the meson gas. At high temperature, the mean-field interactions cause small deviations through $\sigma_y$ and $\phi$. For three massless flavors, Eq.~(\ref{eq:CBS}) gives \begin{equation} 
C_{BQ}^{\rm SB} = \frac{\tfrac19(2\cdot1-1-1)}{\tfrac23}=0, 
\label{eq:CBQSB}
\end{equation} 
because the charges of $u$, $d$ and $s$ add up to zero. Therefore, a nonzero $C_{BQ}$ measures the flavor-$\mathrm{SU}(3)$ breaking caused by the strange-quark mass. Higher mixed susceptibilities, such as $\chi^{BQ}_{31}$, $\chi^{BS}_{31}$ and $\chi^{BS}_{22}$, help separate the contributions of strange mesons and strange baryons~\cite{Bazavov:2012fl}.

\subsection{Critical scaling}
\label{sec:scaling}

Near a second-order point, the singular free energy scales as
\begin{eqnarray}
f_{\rm sing}(r,h)=|r|^{2-\alpha}\,\mathcal{F}_\pm\!\left(\frac{h}{|r|^{\beta\delta}}\right),\qquad
\xi\propto|r|^{-\nu}\ \text{at}\ h=0 \label{eq:fsing}
\end{eqnarray}
with $r$ the temperature-like and $h$ the field-like variable. Here, $\alpha$, $\beta$, $\gamma$, $\delta$, $\nu$ and $\eta$ are the usual critical exponents, and $\mathcal{F}_\pm$ are scaling functions above and below the transition. Near the CEP, both are linear combinations of $T-\Tcep$ and $\mu_B-\mucep$~\cite{Stephanov:1999,Parotto:2020}. Therefore, a $\muh_B$ derivative has, in general, a component along $h$. Also, each $h$ derivative adds a factor $|r|^{-\beta\delta}$. Unless the path is tangent to the $r$ axis,
\begin{eqnarray}
\chi_n^{\rm sing}\propto|r|^{\,2-\alpha-n\beta\delta}\propto\xi^{\,p_n},\qquad
p_n=\frac{n\beta\delta-(2-\alpha)}{\nu}=\frac{(n-2)\beta\delta+\gamma}{\nu} . \label{eq:pn}
\end{eqnarray}
The second form uses $\alpha+2\beta+\gamma=2$ and $\gamma=\beta(\delta-1)$. It gives $\chi_2\propto\xi^{\gamma/\nu}=\xi^{2-\eta}$.

Four remarks are now in order.
\begin{itemize}
\item \emph{Mean-field universality class.} For the mean-field exponents, $\alpha=0$, $\beta=\nu=1/2$ and $\delta=3$, Eq.~(\ref{eq:pn}) gives
\begin{eqnarray}
p_n^{\rm MF}=3n-4,\qquad
\chi_2\propto\xi^2,\quad \chi_4\propto\xi^{8},\quad \chi_6\propto\xi^{14},\qquad \chi_8\propto\xi^{20} 
\label{eq:pnMF}
\end{eqnarray} 
in agreement with Eq.~(\ref{eq:chixi}). Then, the ratios scale as $R_{n2}\propto\xi^{\,3(n-2)}$. Since $\xi\propto |r|^{-1/2}$, the maxima of the susceptibilities along a line of fixed $\mu_B$ that crosses the Widom line in the crossover region ($T>\Tcep$) scale as
\begin{equation} 
\chi_n^{\max}\propto (T-\Tcep)^{-(3n-4)/2}. 
\label{eq:pnT} 
\end{equation} 
Therefore, higher susceptibilities develop sharper peaks as the CEP is approached from above.

\item \emph{3D Ising universality class.} For the 3D Ising class, with $\beta \simeq 0.326$, $\delta \simeq 4.79$, $\nu \simeq 0.630$, and $\alpha \simeq 0.11$, the exponent is $p_n \simeq 2.48\,n - 3.0 \approx (5n-6)/2$~\cite{Stephanov:2009,Stephanov:2011}, so that
\begin{eqnarray}
\chi_3 \propto \xi^{4.5},\qquad
\chi_4 \propto \xi^{7},\qquad
\chi_6 \propto \xi^{12},\qquad
\chi_8 \propto \xi^{17}.
\end{eqnarray}
If QCD has a CEP, it is expected to belong to this class~\cite{Stephanov:1998,Hatta:2003}. Mean-field models cannot reproduce the 3D Ising exponents. They can still be used to study, at a qualitative or semi-quantitative level, the possible location of the CEP (with model-dependent uncertainties), concretely, the extent of the critical region and the sign pattern of the higher cumulants.
\item \emph{Sign structure of higher-order cumulants.} Near the CEP, the sign pattern of the susceptibilities follows from the universal scaling function. Along trajectories with $\mu_B<\mu_{\rm CEP}$, $\chi_3$ is expected to change from positive to negative as the crossover region is traversed, while $\chi_4$ develops a characteristic negative dip bounded by positive contributions on either side~\cite{Stephanov:2011,Asakawa:2009}. These sign changes are the basis for the expected non-monotonic dependence of $R_{42}=\kappa\sigma^2$ on $\sqrt{s_{NN}}$~\cite{Li:2019epjc}. Higher cumulants, being higher derivatives of the free energy, change sign several times in the crossover region. For this reason, $\chi_6$ and $\chi_8$ are considered sensitive probes of the crossover and of a nearby critical region~\cite{Stephanov:2011,Asakawa:2009,Friman:2011}.
\item \emph{Finite-size and dynamical effects.} In heavy-ion collisions, the finite size of the system and critical slowing down limit the growth of $\xi$, which is expected to stay below about $2\!-\!3~\mathrm{fm}$ even near the critical point~\cite{Stephanov:1999,Berdnikov:2000}. Therefore, equilibrium susceptibilities overestimate the observable critical signal. Thus, we use $\xi$ only as a diagnostic of the critical behavior of the model (Sec.~\ref{sec:methods}), not as a prediction of measured fluctuations.
\end{itemize}

\subsection{Consistency relations and Taylor series}

At fixed $T$, every grand-canonical model obeys
\begin{eqnarray}
\frac{\partial\chi_n}{\partial\muh_B}=\chi_{n+1},\qquad
\chi_n(\muh_B)=\sum_{k\ge0}\frac{\chi_{n+k}(0)}{k!}\,\muh_B^{\,k}. \label{eq:chain}
\end{eqnarray}
The first relation holds by construction in our Taylor-mode method. We check it against finite differences (Appendix~\ref{app:checks}). The second relation is the lattice Taylor method~\cite{Allton:2002,Bazavov:2017eos}. Its truncation fails near the CEP, where the nearest singularity sets the radius of convergence. We test this by comparing the exact $\chi_2(\muh_B)$ with its eighth-order reconstruction from $\bm\mu=0$, and by the ratio estimators~\cite{Gavai:2005,Bazavov:2017eos}
\begin{equation}
r_{2n}=\sqrt{\left|\frac{(2n+2)(2n+1)\,\chi_{2n}}{\chi_{2n+2}}\right|},\qquad n=1,2,3.
\label{eq:radius}
\end{equation}
They converge to the distance of the nearest singularity only, if it lies on the real axis. In mean-field models, it is usually a complex branch point (Lee--Yang edge), at $T>\Tcep$, so convergence becomes slow. Section~\ref{sec:phase} reports the estimators with this limitation.

\section{Phase structure and critical endpoint}
\label{sec:phase}

We start at $\bm{\mu}=0$, where lattice QCD simulations test the model directly, and then turn to the phase diagram, the location of the CEP as well as its signatures in the fluctuations. Throughout, PLSM denotes the non-supersymmetric SU(3) Polyakov linear-sigma model with the parameters of Tab.~\ref{tab:params}, and BM1, BM2 and HB denote the supersymmetric benchmarks of Tab.~\ref{tab:bench}.

\subsection{Zero density: order parameters and equation of state}

\begin{figure}[tbp]
\centering
\includegraphics[width=\textwidth,height=0.72\textheight,keepaspectratio]{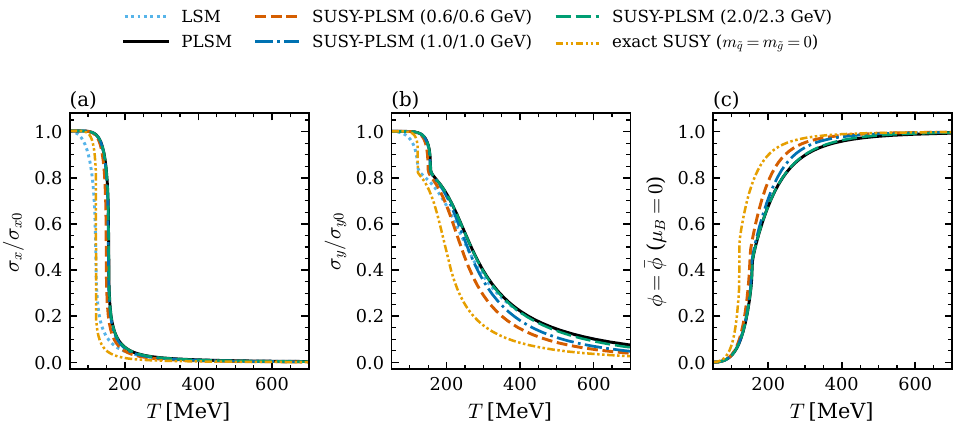}
\caption{(a) Light and (b) strange chiral condensates normalized to their vacuum values, and (c) the Polyakov loop $\phi=\bar\phi$, as functions of temperature at $\bm\mu=0$, for the LSM, the PLSM, and the supersymmetric benchmarks of Tab.~\ref{tab:bench}.}
\label{fig:orderparams}
\end{figure}

Figure~\ref{fig:orderparams} shows the chiral condensates and the Polyakov loop as functions of temperature. In the PLSM, the light condensate $\sigma_x$ falls fastest at $T=156$~MeV, the chiral crossover. At the same temperature, the screening mass $m_{\rm eff}$ of Eq.~(\ref{eq:schur}) has its minimum, 49.2~MeV, and $\chi_2^B$ its maximum. The steepest rise of $\phi$ lies within about 1~MeV of this temperature, so chiral restoration and deconfinement go together. The strange condensate $\sigma_y$ falls much more slowly and keeps roughly $30\%$ of its vacuum value, at $T=350$~MeV. Without the Polyakov loop, the LSM gives $T_{pc}=121$~MeV, well below lattice QCD and other effective-model results~\cite{Ratti:2006,Schaefer:2007pqm}.

Supersymmetric dof lower the pseudocritical temperature. In BM1, the minimum of $m_{\rm eff}$ lies at $T=149$~MeV. It is broader and shallower, with a value of $102$~MeV. In BM2, the minimum lies at $T=155$~MeV, and in HB, it stays, at $T=156$~MeV. Compared with the lattice value $T_{pc}=156.5\pm1.5$~MeV~\cite{Bazavov:2019tc}, BM1 lies clearly below the allowed range, while BM2 and HB are consistent with it. In the exact supersymmetric limit, where squarks are degenerate with quarks, the extra light bosons make the transition first order already at $\bm{\mu}=0$. The critical temperature is then $T_c=121.5$~MeV, with spinodals at 119.75 and 122.75~MeV, and $\sigma_x$ and $\phi$ jump by $56.9$~MeV and $0.18$. This limit is not realistic, but it shows that a sufficiently light colored scalar sector can turn the crossover into a first-order transition.

\begin{figure}[tbp]
\centering
\includegraphics[width=\textwidth,height=0.72\textheight,keepaspectratio]{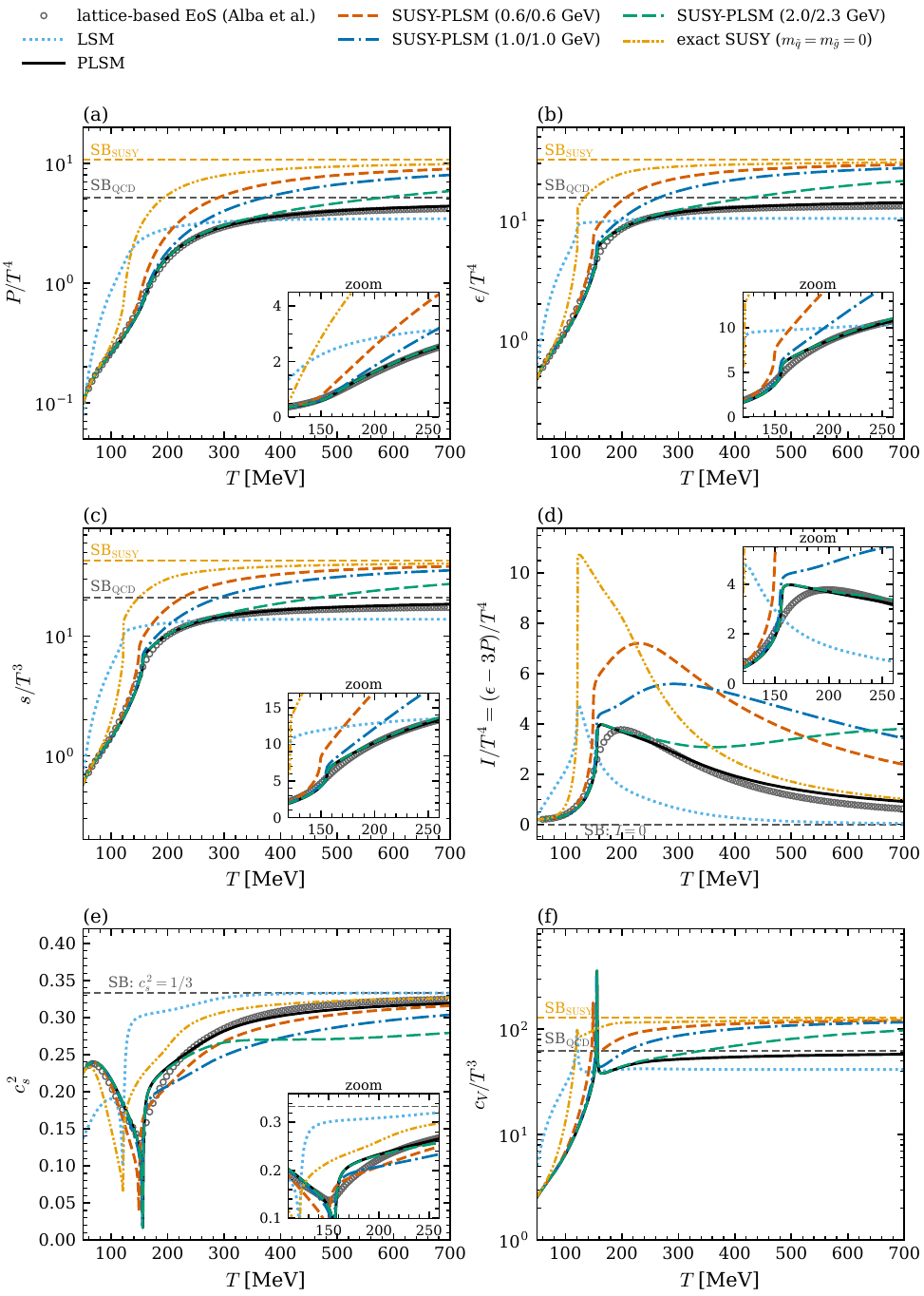}
\caption{Equation of state at $\bm\mu=0$: (a) pressure, (b) energy density, (c) entropy density, (d) trace anomaly, (e) $c_s^2$ and (f) specific heat. Open symbols represent lattice-based parametrization~\cite{Alba:2018}. Gray dashed lines depicts SB limits for gluons and three quark flavors. Yellow dashed lines are SB limits with massless gluinos and squarks (Tab.~\ref{tab:SB}). Panels (a)--(c) and (f) use a log scale, where insets show $120\le T\le260$~MeV on a linear scale.}
\label{fig:eos}
\end{figure}

Figure~\ref{fig:eos} compares the equation of state with the lattice-based parametrization of Ref.~\cite{Alba:2018}. For $200\leq T \leq 400$~MeV,  the PLSM pressure agrees with it within $3\%$. At $T=150$~MeV, it is about $9\%$ too low. The trace anomaly peaks at $I/T^4=3.97$ at $T=164$~MeV. The speed of sound differs more. It has a deep minimum, $c_s^2=0.017$ at $T=156$~MeV, where the lattice gives about $0.14$. This strong softening is a first sign that the PLSM is close to critical already at $\bm{\mu}=0$, a point we return to in Sec.~\ref{sec:discussion}.

At high temperature, the PLSM approaches the QCD SB limit much as the lattice does. At $T=700$~MeV, it gives $P/T^4=4.39$, about $84\%$ of the SB value $5.21$,  Tab.~\ref{tab:SB}. The ratio $P/P_{\rm SB}$ is 0.57, 0.70 and 0.81 at $T=300$, 400, and 600~MeV, against 0.57, 0.69, and 0.78 in the parametrization of Ref.~\cite{Alba:2018}. Light superpartners change this picture. In BM1, the pressure rises to $P/T^4=8.97$, at $T=700$~MeV, exceeding the QCD SB limit by about $72\%$, while the exact-SUSY scenario reaches $92\%$ of its own SB limit of $10.69$. The additional dof contribute appreciably once $T\gtrsim m/5$, and the pressure then exceeds the lattice result more and more. For BM1, the excess reaches $62\%$ at $T=200$~MeV and $83\%$ at $T=300$~MeV. In BM2, the excess is smaller, $16\%$ and $36\%$, and HB stays within $10\%$ of the lattice result up to $T=400$~MeV. The BM1 trace anomaly peaks at $I/T^4\simeq 7.2$ near $T\approx230$~MeV. Since the lattice equation of state is known to percent-level precision~\cite{Borsanyi:2014eos,Bazavov:2014eos}, these results constrain light colored superpartners. Within this model, colored states with masses of about $1$~GeV or less give pressures incompatible with the lattice equation of state. This conclusion hardly depends on the chiral sector, because the excess comes from the additional thermal dof themselves.

\subsection{Zero density: susceptibilities and ratios}
\label{sec:mu0susc}

\begin{figure}[tbp]
\centering
\includegraphics[width=\textwidth,height=0.72\textheight,keepaspectratio]{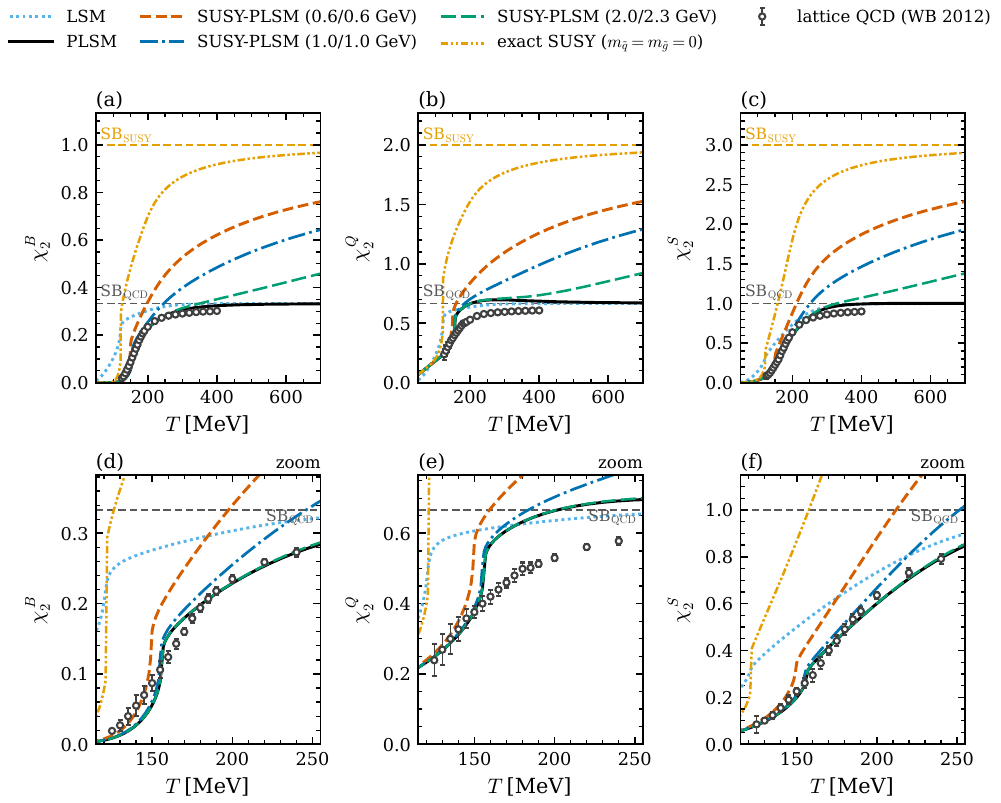}
\caption{Second-order susceptibilities of (a) baryon number, (b) electric charge and (c) strangeness at $\bm\mu=0$. Upper row (a)--(c) cover full range $50\le T\le700$~MeV, while in lower row (d)--(f), the crossover region is enlarged. Symbols represent continuum-extrapolated lattice QCD (Wuppertal-Budapest~\cite{Borsanyi:2012chi}). Dashed gray lines show SB limits of the massless three-flavor quark gas, $\chi^B_2=1/3$, $\chi^Q_2=2/3$, $\chi^S_2=1$. Dashed yellow lines stand for the corresponding limits with massless squarks, which are three times larger.}
\label{fig:chi2}
\end{figure}

Figure~\ref{fig:chi2} compares $\chi_2^B$, $\chi_2^Q$, and $\chi_2^S$ with continuum-extrapolated lattice results~\cite{Borsanyi:2012chi}. Table~\ref{tab:latt} (Sec.~\ref{sec:compare}) gives the mean squared deviations in units of the lattice errors. In the PLSM, $\chi_2^B$ rises somewhat more steeply through the crossover than on the lattice, and the two agree above $200$~MeV. Superpartners move the rise to lower temperatures, and squarks, which carry the quark charges, add to the susceptibilities. BM1, for example, gives $\chi_2^B=0.53$ at $T=300$~MeV, exceeding the lattice value of $0.291(5)$ by roughly $80\%$. The same holds for $\chi_2^Q$ and $\chi_2^S$. The lighter the superpartners, the larger the fluctuations and the deviation from the lattice.

\begin{figure}[tbp]
\centering
\includegraphics[width=\textwidth,height=0.72\textheight,keepaspectratio]{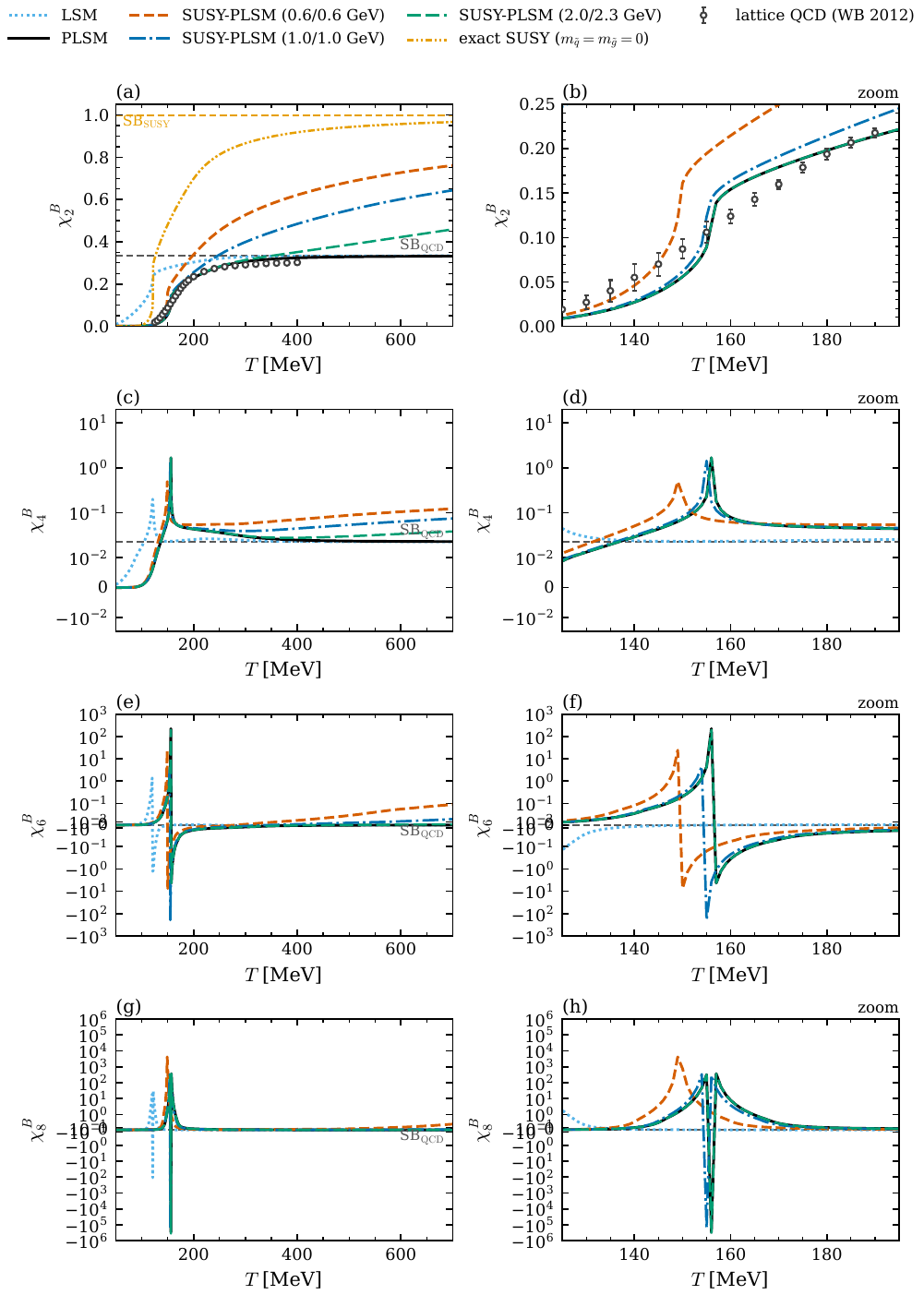}
\caption{Baryon-number susceptibilities $\chi^B_n$, where $n=2,4,6,8$, at $\bm\mu=0$. Left column cover the full range $50\le T\le700$~MeV. In right column, the transition region is enlarged. For $n\ge4$, the ordinate is symmetric-logarithmic (linear within the smallest decade shown). Dashed gray lines depict SB limits, $\chi^B_4=2/(9\pi^2)$, while $\chi^B_{6,8}=0$. The narrow structures at $T\simeq156$~MeV in the PLSM reflect its small screening mass at the pseudocritical temperature. Exact SUSY is shown only for $n=2$, because the light squarks make $\chi^B_{n\ge4}$ strongly enhanced in the infrared (Sec.~\ref{sec:susc}).}
\label{fig:chin}
\end{figure}

\begin{figure}[tbp]
\centering
\includegraphics[width=\textwidth,height=0.72\textheight,keepaspectratio]{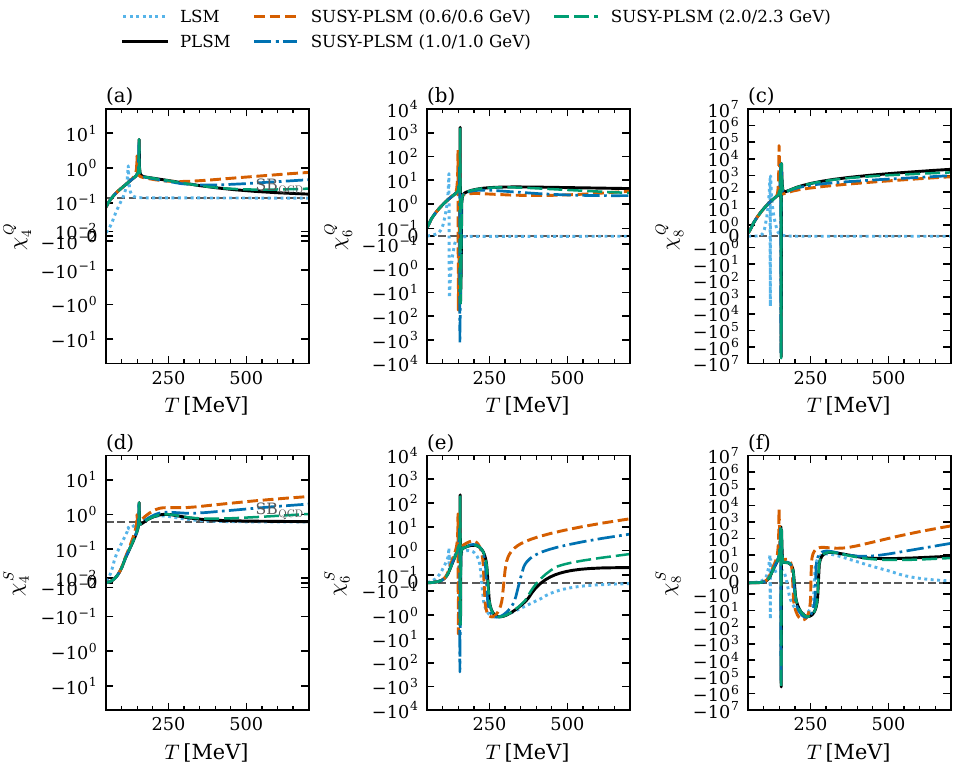}
\caption{Electric-charge and strangeness susceptibilities $\chi^Q_n$ and $\chi^S_n$, where $n=4,6,8$, at $\bm\mu=0$, over $50\le T\le700$~MeV on a symmetric-logarithmic scale. Dashed gray lines in the $n=4$ panels represent SB limits $\chi^Q_4=4/(3\pi^2)$ and $\chi^S_4=6/\pi^2$. The growth of $\chi^Q_{6,8}$ at high $T$ is the pion gas, which the weight $(1-\phi\bar\phi)$ does not fully remove (see text).}
\label{fig:chiQSn}
\end{figure}

\begin{figure}[tbp]
\centering
\includegraphics[width=\textwidth,height=0.72\textheight,keepaspectratio]{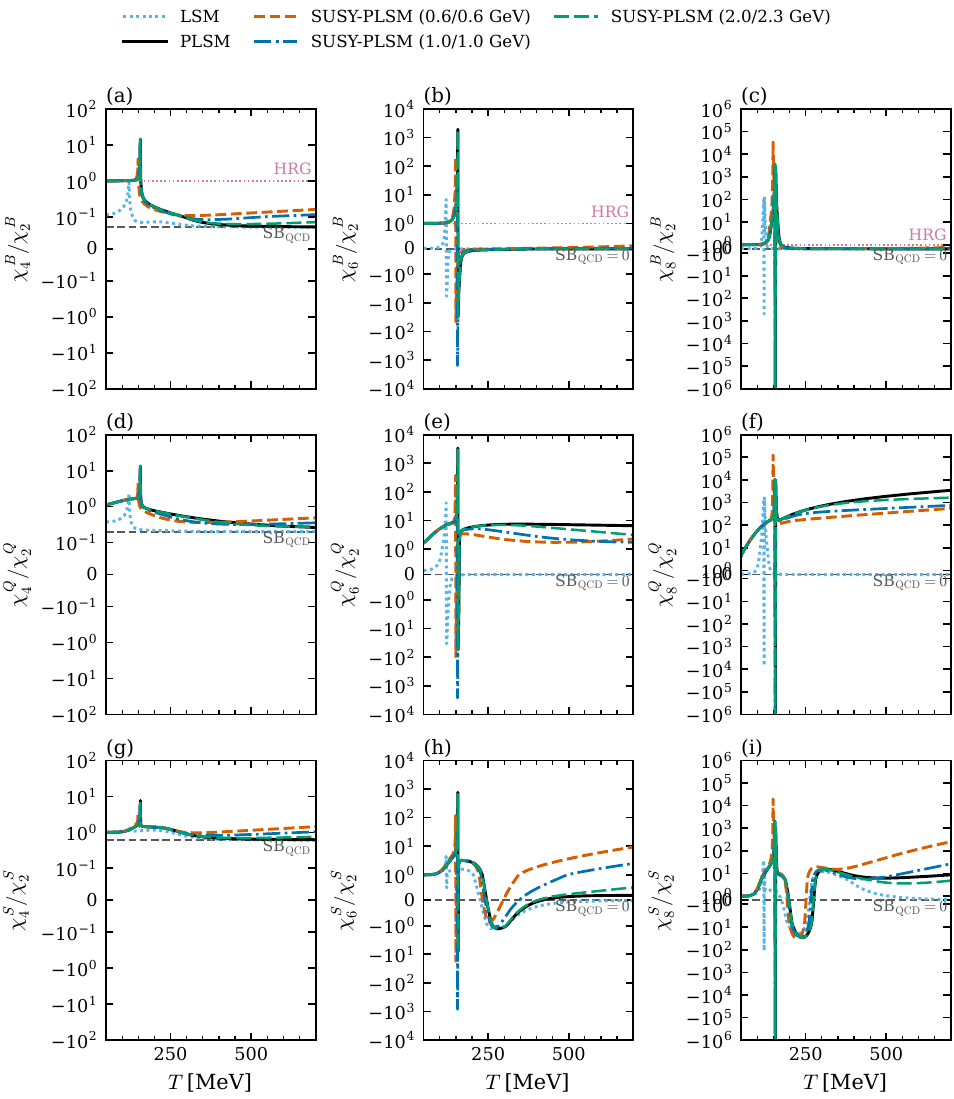}
\caption{Cumulant ratios $R_{42}=\chi_4/\chi_2$, $R_{62}$, and $R_{82}$ of baryon number, electric charge and strangeness at $\bm\mu=0$, over $50\le T\le700$~MeV. Dashed gray lines show SB limits ($R^B_{42}=2/(3\pi^2)$, $R^Q_{42}=2/\pi^2$, $R^S_{42}=6/\pi^2$, $R_{62}=R_{82}=0$). Dotted purple line depicts the hadron-resonance-gas value $R^B_{n2}=1$.}
\label{fig:ratios}
\end{figure}

Figures~\ref{fig:chin}, \ref{fig:chiQSn}, and \ref{fig:ratios} show the higher susceptibilities and the ratios $R_{42}$, $R_{62}$ and $R_{82}$. At low temperature, all baryon-number ratios approach one, the hadron-gas limit of Sec.~\ref{sec:susc}. Above $T_{pc}$, they move toward their free-quark values. Near $T_{pc}$, however, the PLSM gives very large values. At $T=156$~MeV, $R_{42}=14.5$, $R_{62}=1.95\times10^{3}$, and $R_{82}=-2.5\times10^{6}$. On the lattice, by contrast, $R_{42}$ falls smoothly from values of order one across the crossover~\cite{Bazavov:2017eos,Borsanyi:2018}, while $R_{62}$ remains of order one and exhibits no comparable enhancement~\cite{Bazavov:2020}. These excursions come from the small screening mass $m_{\rm eff}$ near $T_{pc}$, which amplifies the higher cumulants strongly [Eq.~(\ref{eq:pnT})]. The mean-field CEP lies close to the temperature axis, so the fluctuations are enhanced already at $\mu_B=0$. We regard this as a limitation of the mean-field approximation, not as a prediction for QCD.

At high temperature, most ratios approach their SB values. At $T=700$~MeV, the PLSM gives $\chi_2^B=0.332$ and $\chi_4^B=0.0228$, against the SB values $1/3$ and $0.0225$. The exception is the higher electric-charge susceptibilities, $\chi_6^Q$ and $\chi_8^Q$, which begin to increase again above $T\simeq 300$~MeV. In particular, $\chi_8^Q$ reaches $2.3\times10^3$ at $T=700$~MeV. The growth comes from the pions, which keep their vacuum masses. For an ideal Bose gas with $T\gg m_\pi$, the massless sum $\sum_k k^{\,n-4}$ is cut off at $k\sim T/m_\pi$, so that
\begin{equation}
\chi_n^Q \propto \left(\frac{T}{m_\pi}\right)^{n-3}.
\end{equation}
The factor $(1-\phi\bar{\phi})$ in Eq.~(\ref{eq:OmM}) reduces this effect but does not remove it. A more realistic description would need a stronger suppression of the meson gas as $\phi,\bar{\phi}\to1$.

BM1 is much less critical at $\bm{\mu}=0$. Its $R_{42}$ has only a modest peak, about $1.5$ at $T=150$~MeV, and $R_{62}$ and $R_{82}$ reach $-46$ and $4.8\times10^{3}$. These values are still large, but far smaller than in the PLSM, so light superpartners soften the transition at $\mu_B=0$. This fits the shift of the CEP to larger $\mu_B$ (Sec.~\ref{sec:cepshift}). The farther the CEP lies from the $\mu_B=0$ axis, the weaker its imprint on the ratios there.

\subsection{Phase diagram}

\begin{figure}[tbp]
\centering
\includegraphics[width=\textwidth,height=0.72\textheight,keepaspectratio]{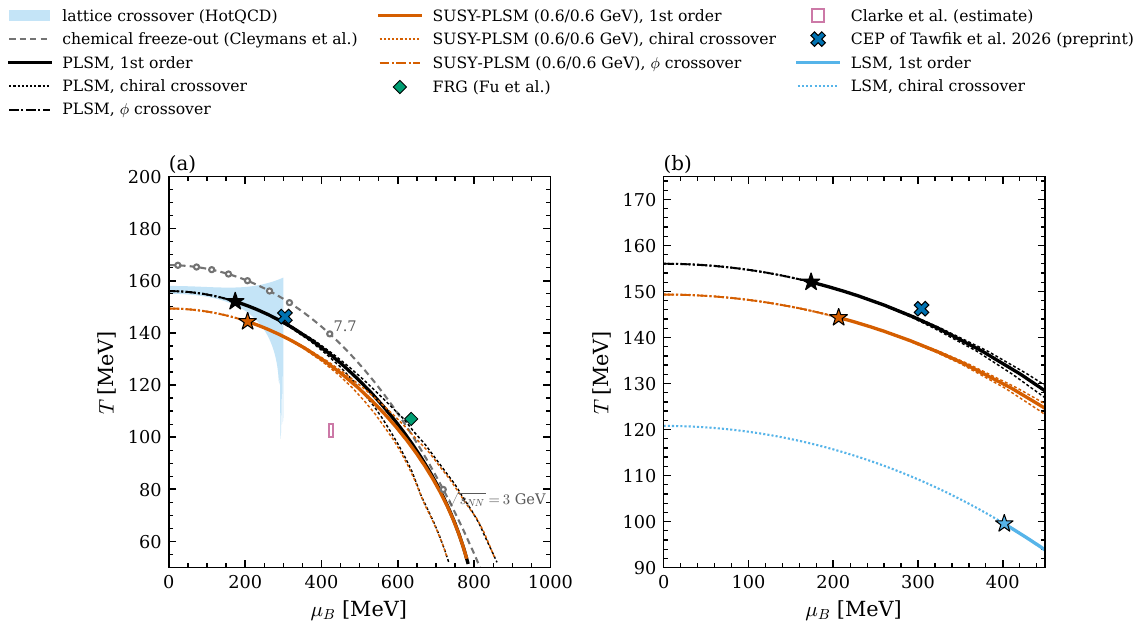}
\caption{Resulting QCD phase diagram. Panel (a) displays both PLSM and BM1 results, first-order lines (thick), spinodals (thin dashed), chiral and deconfinement crossover lines. Stars display CEP deduced from our model. Dashed line depicts the chemical freeze-out curve of Ref.~\cite{Cleymans:2006}, where open circles mark the STAR beam energies. Band mark the lattice crossover borrowed from HotQCD up to $\mu_B\le300$~MeV~\cite{Bazavov:2019tc}, while symbols are for the FRG estimate of the CEP~\cite{Fu:2020} and that of Ref.~\cite{Clarke:2025}. Panel (b) gives close-up of the first-order lines and CEPs of all four mean-field models.}
\label{fig:phase}
\end{figure}

Figure~\ref{fig:phase} shows the phase diagram. The first-order line is the set of points where two solutions have the same $\Omega$. The spinodals bound the region is where both solutions exist as local minima. Outside this region, only one solution survives. In the crossover region, the transition lines are the maxima of the chiral and deconfinement susceptibilities, that is, the peaks of $|\partial\sigma_x/\partial T|$ and $\partial\phi/\partial T$ at fixed baryon chemical potential $\mu_B$.

The two models give the following phase diagrams.
\begin{itemize}
\item \emph{PLSM.} The first-order transition line emerges at $(T,\mu_B)=(152.0,173.8)$~MeV and extends through $(149.0,229.6)$, $(142.0,323.5)$, $(127.0,461.1)$, $(97.0,639.6)$, and $(52.0,783.2)$~MeV. The coexistence region widens as the temperature falls. The corresponding spinodal boundaries are located at $\mu_B=318.6$ and $326.6$~MeV for $T=142$~MeV, at $601.8$ and $672.8$~MeV for $T=97$~MeV, and at $733.5$ and $860.0$~MeV for $T=52$~MeV. For $\mu_B<\mucep$, the chiral, strange, and deconfinement crossover temperatures differ by less than $0.01$~MeV. At $\mu_B=0$, all three are $T_{pc}=156.02$~MeV. Lattice QCD likewise finds chiral and deconfinement pseudocritical temperatures that agree within errors~\cite{Bazavov:2019tc,Borsanyi:2020tc}. We describe the curvature of the crossover line by the coefficients $\kappa_2$ and $\kappa_4$ in
\begin{equation}
T_{pc}(\mu_B)=T_{pc}(0)\left[1-\kappa_2\left(\frac{\mu_B}{T_{pc}}\right)^2-\kappa_4\left(\frac{\mu_B}{T_{pc}}\right)^4\right].
\end{equation}
A fit for $\mu_B\leq110$~MeV gives
\begin{equation} 
\kappa_2^{\rm PLSM}=0.0205,\qquad \kappa_4^{\rm PLSM}=0.0001, 
\label{eq:kappa} 
\end{equation} 
with statistical fit uncertainties below $10^{-4}$. The lattice values are $\kappa_2=0.012(4)$~\cite{Bazavov:2019tc} and $\kappa_2=0.0153(18)$~\cite{Borsanyi:2020tc}, while current lattice calculations find $\kappa_4$ to be consistent with zero. The PLSM crossover line therefore bends down faster with $\mu_B$ than on the lattice. Its $\kappa_2$ is larger by a factor $1.3$--$1.7$, i.e., by two to three standard deviations. The stronger curvature goes together with the other recurring feature of the model, a CEP at small $\mu_B$.

\item \emph{BM1.} The first-order line begins at $(T,\mu_B)=(144.3,206.4)$~MeV and passes through $(136.8,323.9)$, $(124.0,455.4)$, $(109.0,565.0)$, and $(94.0,647.8)$~MeV. The line lies at larger $\mu_B$ than in the PLSM. At fixed temperature, the two lines are about $54$~MeV apart at $T=136.8$~MeV, $27$~MeV at $T=124$~MeV and only $5$~MeV at $T=94$~MeV. Below about $80$~MeV they differ by less than $2$~MeV. This is the expected thermal suppression. There $m/T\gtrsim7.5$ and $e^{-m/T}<6\times10^{-4}$, so the superpartners drop out and BM1 approaches the PLSM. The BM1 crossover line starts at $T_{pc}=149.3$~MeV with $\kappa_2=0.0174$. Thus superpartners bring the curvature closer to the lattice values, but they lower $T_{pc}$ by $6.7$~MeV relative to the PLSM, which puts it outside the lattice range. The supersymmetric sector improves one lattice comparison and worsens the other.
\end{itemize}

\subsection{Location of the CEP}

Table~\ref{tab:cep} lists the CEP coordinates obtained from the cusp condition, Eq.~(\ref{eq:cusp}), which locates the end of the first-order line. In this regard, we emphasize that all residuals are below $10^{-12}$. The hysteresis test of Sec.~\ref{sec:cuspsolver} gives $\sigma_x$ differences of 11--18~MeV at $\Tcep-1.5$~MeV (Appendix~\ref{app:checks}), which confirms two coexisting solutions just below the CEP.

\begin{table}[tbp]
\caption{CEP coordinates from the cusp conditions (columns 2 and 3) and shifts relative to the PLSM (columns 4 and 5). The uncertainties of the PLSM and BM1 endpoints quoted in the text are parametric. The numerical errors are below $10^{-3}$~MeV.}
\label{tab:cep}
\begin{tabular}{lrrrr}
\hline\noalign{\smallskip}
Model & $\Tcep$ & $\mucep$ & $\Delta\Tcep$ & $\Delta\mucep$\\
 & [MeV] & [MeV] & [MeV] & [MeV]\\
\hline
PLSM & 152.03 & 173.84 & 0 & 0\\
HB (2.0/2.3 GeV) & 152.03 & 173.89 & $-0.005$ & $+0.05$\\
BM2 (1.0 GeV) & 150.66 & 183.86 & $-1.38$ & $+10.02$\\
BM1 (0.6 GeV) & 144.33 & 206.40 & $-7.70$ & $+32.57$\\
$\sq$ only, 0.6 GeV & 145.62 & 200.57 & $-6.42$ & $+26.73$\\
$\gl$ only, 0.6 GeV & 150.25 & 181.38 & $-1.78$ & $+7.54$\\
$O$ only, 0.6 GeV & 150.24 & 181.43 & $-1.79$ & $+7.59$\\
common, 0.4 GeV & 138.26 & 177.66 & $-13.77$ & $+3.82$\\
common, 0.3 GeV & 135.94 & 65.75 & $-16.09$ & $-108.09$\\
\noalign{\smallskip}\hline
\end{tabular}
\end{table}

For the PLSM and BM1, we obtain
\begin{align}
\text{PLSM:}\quad&(\Tcep,\mucep)=(152.0^{+2.4}_{-2.5},\,173.8^{+2.1}_{-0.0})\ {\rm MeV},
\label{eq:cepPLSM}\\
\text{BM1:}\quad&(\Tcep,\mucep)=(144.3^{+2.2}_{-2.3},\,206.4^{+4.7}_{-2.8})\ {\rm MeV}.
\label{eq:cepBM1}
\end{align}
The uncertainties come from varying $T_0\pm8$~MeV. Without the meson gas, the two CEPs move to $(149.0,187.6)$~MeV and $(142.0,219.0)$~MeV. The uncertainties do not include the Yukawa coupling $g$, the dominant source of model dependence (Sec.~\ref{sec:gdep}). They measure the internal stability of the CEP determination, not the uncertainty of the QCD critical point. Both CEPs, with $\mucep/\Tcep=1.14$ and $1.43$, lie where lattice QCD finds no evidence of critical behavior, $\mu_B\lesssim300$~MeV or $\mu_B/T\lesssim2$~\cite{Borsanyi:2020tc,Bazavov:2019tc}.

\subsection{Shift of CEP by superpartners}
\label{sec:cepshift}

\begin{figure}[tbp]
\centering
\includegraphics[width=\textwidth,height=0.72\textheight,keepaspectratio]{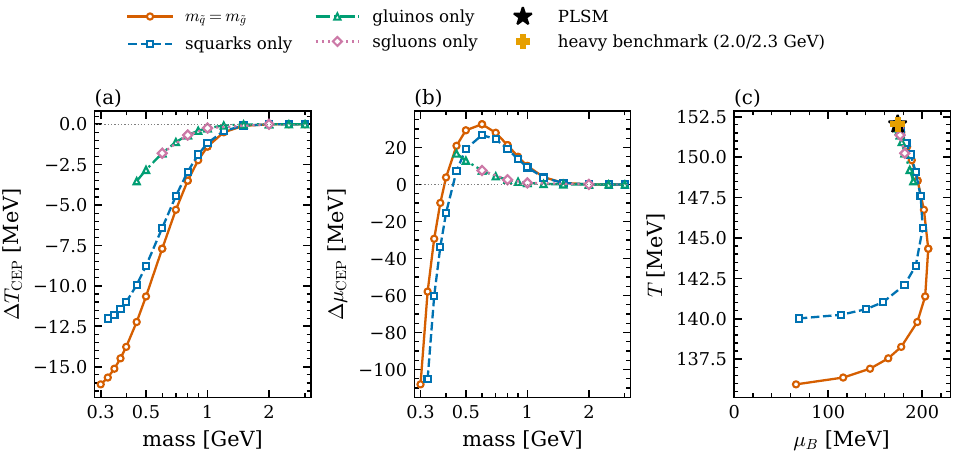}
\caption{Evolution of the CEP with decreasing superpartner mass relative to the baseline PLSM prediction. Panel (a) displays the shift in the CEP temperature, $\Delta T_{\mathrm{CEP}}$, while panel (b) shows the corresponding shift in the CEP baryon chemical potential, $\Delta \mu_{\mathrm{CEP}}$. Panel (c) illustrates the trajectory of the CEP in the $(\mu_B,T)$ plane as the superpartner masses are varied. Circles denote the common-mass scenario, where squarks and gluinos are assigned the same mass. Squares correspond to squarks only, triangles to gluinos only, and diamonds to sgluons only. The masses lie well below current LHC bounds and serve as theoretical benchmarks.}
\label{fig:cepmass}
\end{figure}

Figure~\ref{fig:cepmass} shows how the CEP moves as the superpartner masses are lowered. Four features stand out.
\begin{enumerate} 
\item \emph{Decoupling of heavy superpartners.} For masses of $2$~GeV and above the shifts are below $0.01$~MeV in $\Tcep$ and $0.05$~MeV in $\mucep$. Therefore,  superpartners with masses allowed by the LHC leave the CEP unchanged.
\item \emph{Systematic reduction of $\Tcep$.} Lowering the mass of any species lowers $\Tcep$. At a common mass of $0.6$~GeV, $\Tcep$ drops by $7.7$~MeV. Squarks alone give $6.4$~MeV of this and gluinos alone $1.8$~MeV. Thus, additional light dof favor earlier chiral restoration.
\item \emph{Non-monotonic behavior of $\mucep$.} Unlike $\Tcep$, $\mucep$ responds non-monotonically. As the masses decrease, $\mucep$ first grows, with maximum shifts of about $+32.6$~MeV (common mass) and $+26.7$~MeV (squarks only), both near $m_{\mathrm{SUSY}}\simeq0.6$~GeV. For smaller masses, it falls quickly. We attribute the turnover to the squarks. Through the Bose--Einstein factor in Eq.~(\ref{eq:Omsq}), the squark pressure grows with $\mu_B$ and favors the chirally restored phase at large $\mu_B$, which pushes the first-order line toward smaller $\mu_B$. Gluinos and sgluons carry no baryon number. Thus, they mainly move the CEP along the crossover line without changing the shape of the first-order boundary.
\item \emph{Approach to a first-order transition at $\bm{\mu=0}$.} Extrapolating the nearly linear dependence of
$\mucep^2$ on the superpartner mass suggests that $\mucep$ reaches zero at a common mass of about 0.29~GeV, or 0.31~GeV for squarks only. Below these values the CEP is gone and the transition at $\mu=0$ is first order, in line with the exact supersymmetric limit.
\end{enumerate}

Gluinos and sgluons of equal mass have nearly the same effect. At $m=0.6$~GeV, they give CEPs at $(150.25,181.38)$~MeV and $(150.24,181.43)$~MeV. Both are color octets with the same number of states, and both couple to the medium only through the weight of Eq.~(\ref{eq:wA}). Their masses are well above the temperature, so the difference between Fermi and Bose statistics is Boltzmann suppressed.

\subsection{Dependence on Yukawa coupling}
\label{sec:gdep}

\begin{figure}[tbp]
\centering
\includegraphics[width=\textwidth,height=0.72\textheight,keepaspectratio]{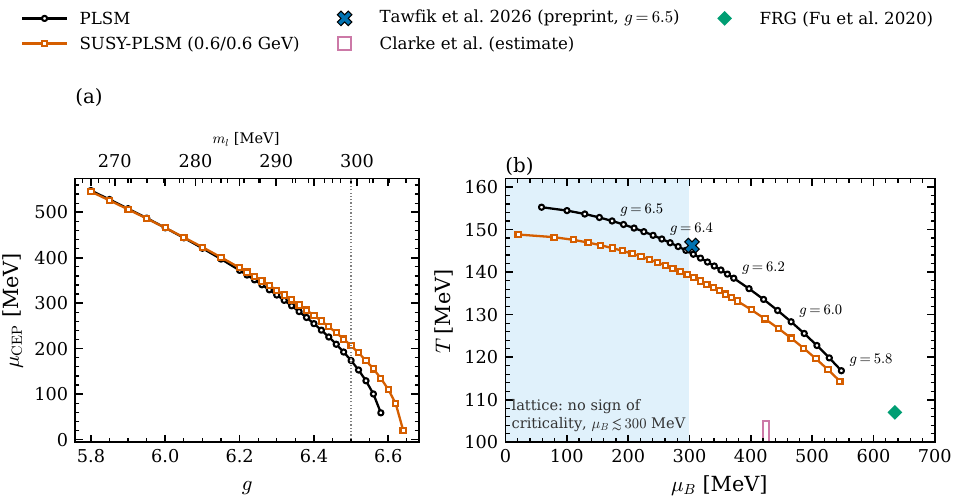}
\caption{Dependence of the CEP on the Yukawa coupling $g$. Panel (a) shows $\mucep$ versus $g$ where the upper axis shows the light constituent-quark mass. The vertical dotted line marks the default $g=6.5$. Panel (b) illustrates trajectories of the endpoint in the phase diagram for PLSM and BM1, labelled by $g$. The shaded region, $\mu_B \leq 300$~MeV, indicates the domain in which current lattice-QCD calculations have found no evidence for critical behavior or the presence of CEP~\cite{Borsanyi:2020tc}. The diamond symbol denotes the FRG prediction~\cite{Fu:2020}, while the open square represents the recent CEP estimate obtained in Ref.~\cite{Clarke:2025}.}
\label{fig:cepg}
\end{figure}

In chiral effective models, the CEP location depends strongly on the vacuum properties, in particular the constituent quark mass and the sigma mass~\cite{Schaefer:2009,Schaefer:2010}. Figure~\ref{fig:cepg} and Tab.~\ref{tab:gscan} show the CEP as the Yukawa coupling $g$ is varied from $5.8$ to the largest value with a CEP, with all other parameters fixed. This range corresponds to $m_l=267$--$304$~MeV.

Near $g=6.5$, the PLSM gives $d\mu_{\rm CEP}/dg \approx -900$~MeV. With $dm_l/dg=\sigma_{x0}/2=46$~MeV, $\mu_{\rm CEP}$ moves by about 20~MeV for each MeV of $m_l$. At $g=5.8$ the CEP lies at $(116.8,547.7)$~MeV. As $g$ grows, it moves quickly to smaller $\mu_B$ and then disappears: for $g\ge6.6$ in the PLSM and for $g\ge6.66$ in BM1.

Two lattice QCD results constrain the relevant range of $g$:
\begin{itemize} 
\item The pseudocritical temperature is determined to be $T_{pc}=156.5\pm1.5$~MeV~\cite{Bazavov:2019tc}. In the model, $T_{pc}$ depends only weakly on $g$. It is $158.5$, $157.0$, $156.0$ and $155.5$~MeV for $g=6.0$, $6.3$, $6.5$ and $6.6$ (on a $0.5$~MeV grid). Therefore, $T_{pc}$ alone constrains $g$ only weakly.
\item Lattice QCD has found no evidence of critical behavior at $\mu_B\lesssim300$~MeV~\cite{Borsanyi:2020tc,Bazavov:2019tc}. Both the PLSM and BM1 respect this only for $g\lesssim6.3$, a much stronger restriction.
\end{itemize}
The value $g=6.5$ of Ref.~\cite{Tawfik:2026susy} agrees with the lattice $T_{pc}$ but not with the absence of criticality at small $\mu_B$. Both conditions are met for $g\approx6.3$, where $T_{pc}=157.0$~MeV and the CEP lies at $(143.3,318.0)$~MeV. There the PLSM and BM1 endpoints differ by at most 11~MeV in $\mu_{\rm CEP}$ and 6.2~MeV in $\Tcep$. Thus the Yukawa coupling is the main source of CEP uncertainty in this framework, larger than the numerical and other parameter variations.

Figures~\ref{fig:cepmass} and \ref{fig:cepg} together show that the CEP shift caused by light superpartners is small compared with the parameter sensitivity of the model. The largest superpartner effect, $\Delta\mucep\approx+33$~MeV at 0.6~GeV, equals the shift from a change of less than 2~MeV in $m_l$ (Sec.~\ref{sec:discussion}).

\subsection{Extracting CEP from fluctuations}
\label{sec:methods}

Neither experiments nor lattice QCD simulations observe the CEP directly. Its location has to be concluded from fluctuations measured some distance away from it. We test four reconstruction methods on noise-free model data from the crossover side and compare the results with the exact CEP of Tab.~\ref{tab:cep}. Since the true CEP is known here, this is a test of the methods, not a determination of the QCD critical point.

For the PLSM, we take 13 values of $\Delta\mu\equiv\mu_{\rm CEP}-\mu_B$ from 64 to 1~MeV, spaced by factors of $\sqrt{2}$. At each $\mu_B$, we locate the maximum of $\chi_2^B$ in $T$ to $10^{-7}$~MeV and record $\chi_n^B$ ($n\leq8$), the screening mass $m_{\rm eff}$, a 161-point temperature profile around the peak and the zeros of $\chi_4^B$. All derivatives come from the Taylor-mode procedure of Appendix~\ref{sec:jets}. We fit the data with $\Delta\mu\le64$, $32$ and $16$~MeV.

\begin{figure}[tbp]
\centering
\includegraphics[width=\textwidth,height=0.72\textheight,keepaspectratio]{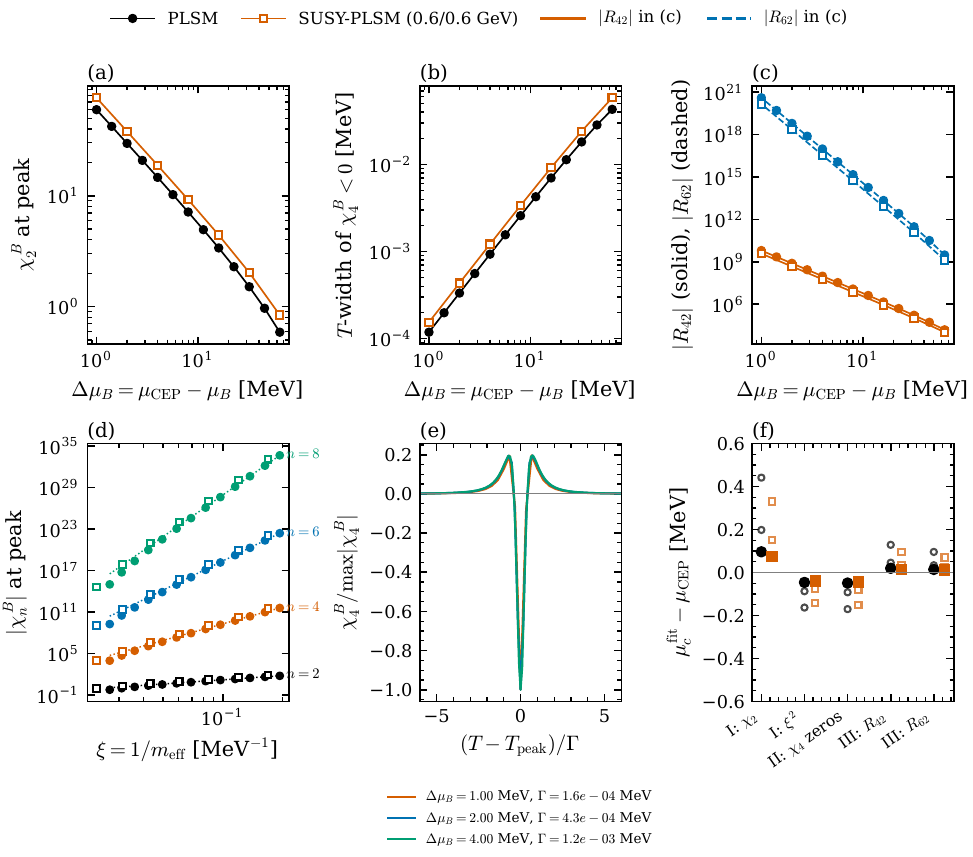}
\caption{Reconstruction of the CEP in the PLSM and BM1 using fluctuation observables evaluated along fixed-$\mu_B$ trajectories, parameterized by $\Delta\mu=\mu_{\rm CEP}-\mu_B$. Panel (a) shows the critical growth of the peak susceptibility $\chi_2^B$ used in Method~I. Panel (b) presents the width of the temperature interval where $\chi_4^B<0$, which forms the basis of Method~II. Panel (c) shows the peak values of $|R_{42}|$ and $|R_{62}|$ used in Method~III. Panel (d) illustrates the scaling of the peak cumulants $|\chi_n^B|$ with the correlation length, $\xi=1/m_{\rm eff}$, together with reference lines of slope $3n-4$ corresponding to the mean-field expectation (Method~IV). Panel (e) depicts the normalized PLSM $\chi_4^B$ profiles for $\Delta\mu=1$, $2$, and $4$~MeV plotted against the scaled variable $(T-T_{\rm peak})/\Gamma$, where $\Gamma$ denotes the half-width of the $\chi_2^B$ peak, demonstrating the underlying scaling collapse. Panel (f) compares the CEP chemical potential extracted from each method with the exact value. Open symbols correspond to fits performed over the ranges $\Delta\mu\le64$ and 32~MeV, while filled symbols denote fits restricted to $\Delta\mu\le16$~MeV. Circles: PLSM; squares: BM1.}
\label{fig:cepmethods}
\end{figure}

The four methods are the following.
\begin{enumerate}
\item \emph{Method I, divergence of $\chi_2^B$ and the correlation length}. We fit
\begin{equation} 
\chi_2^{B,\max}=A\,(\mu_c-\mu_B)^{-a}, \quad \xi^2=B\,(\mu_c-\mu_B)^{-b}, 
\label{eq:fitI} 
\end{equation} 
with fit parameters $A$, $B$, $a$, $b$ and the fitted critical chemical potential $\mu_c$. We obtain the CEP temperature by extrapolating the peak line $T_{\rm peak}(\mu_B)$ quadratically to $\mu_c$. For $\Delta\mu\le16$~MeV, the fits give $\mu_c=173.93$~MeV with $a=1.06$ from $\chi_2^B$, and $\mu_c=173.79$~MeV with $b=0.97$ from $\xi^2$, panel (a) of Fig.~\ref{fig:cepmethods}. Both exponents are close to the mean-field value $a=b=\gamma=1$, and $m_{\rm eff}$ scales as $\Delta\mu^{0.487}$, close to the expected $\Delta\mu^{1/2}$.
\item \emph{Method II, zeros of $\chi_4^B$.} On the crossover side, $\chi_4^B$ is negative in a narrow temperature band around $T_{\rm peak}$. Moving in $\mu_B$ along the crossover line changes mainly the scaling variable $r$, while moving in $T$ changes mainly $h$. The width of the negative-$\chi_4^B$ band should therefore scale as $|r|^{\beta\delta}\propto\Delta\mu^{3/2}$. Fitting the width according to $w_4=W(\mu_c-\mu_B)^c$ gives $\mu_c=173.79$~MeV and $c=1.45$, close to the expected $3/2$, panel (b) of Fig.~\ref{fig:cepmethods}. The half-width of the $\chi_2^B$ peak also scales as $\Delta\mu^{1.5}$. The band is, however, extremely narrow. At $\Delta\mu=64$~MeV, it is only 0.043~MeV wide, far below the temperature resolution of any freeze-out analysis.
\item \emph{Method III, divergence of cumulant ratios.} By Eq.~(\ref{eq:pnMF}), the peak values of $R_{42}$ and $R_{62}$ diverge as $\Delta\mu^{-3}$ and $\Delta\mu^{-6}$, respectively. The fits give $\mu_c=173.86$ and $173.85$~MeV with exponents $e_4=3.04$ and $e_6=6.05$, panel (c) of Fig.~\ref{fig:cepmethods}. Because it grows fastest, $R_{62}$ gives the most accurate $\mu_c$. In practice, its use may be limited, since $\chi_6^B$ changes sign across the peak and is easily averaged out by finite resolution.
\item \emph{Method IV, scaling with the correlation length.} This method removes the dependence on the path by using $\xi=1/m_{\rm eff}$ as the variable. Panel (d) of Fig.~\ref{fig:cepmethods} shows clean power laws of the peak $|\chi_n^B|$ in $\xi$. The local slopes from the points nearest the CEP,
\begin{equation} 
p_2=2.02,\quad p_4=8.05,\qquad p_6=14.08,\quad p_8=20.11, 
\label{eq:pnfit} 
\end{equation} 
are in good agreement with the mean-field value $p_n=3n-4$ of Eq.~(\ref{eq:pnMF}). A global fit over $\Delta\mu\le16$~MeV gives slightly larger values, 2.10, 8.23, 14.35, and 20.47, because the regular background grows away from the CEP. For $n\ge4$, these exponents exceed the 3D Ising values $(5n-6)/2=2$, $7$, $12$, $17$~\cite{Stephanov:2009}. Therefore, the mean-field approximation seems to overestimate the growth of the higher cumulants. Panel~(e) shows the collapse of the normalized $\chi_4^B$ profiles onto one curve, the scaling behind Method~II.
\end{enumerate}

Table~\ref{tab:methods} and Fig.~\ref{fig:cepmethods}(f) compare the fitted endpoints with the exact CEP, $(152.034,173.838)$~MeV. With data at $\Delta\mu\le32$~MeV, all methods reproduce it within 0.2~MeV in $\mu_B$ and $0.01$~MeV in $T$. With $\Delta\mu\le16$~MeV the agreement is within 0.1~MeV. The largest deviation, 0.44~MeV, comes from the $\chi_2^B$ fit over $\Delta\mu\le64$~MeV. The statistical fit errors are smaller than these deviations, so the error is dominated by the regular background. In practice, the accuracy is limited by experimental errors, which grow quickly with the cumulant order, and by freeze-out paths that are not lines of fixed $\mu_B$.

\begin{table}[tbp]
\caption{CEP coordinates extracted from fits to fluctuation observables in the PLSM for three fitting intervals, $\Delta\mu\le\Delta_{\max}$. The exact CEP location is $\mu_{\rm CEP}=173.838$~MeV and $\Tcep=152.034$~MeV. Numbers in parentheses indicate the statistical uncertainties in the last quoted digits. The CEP temperature, $T_c$, is obtained by quadratically extrapolating the peak trajectory $T_{\rm peak}(\mu_B)$ to the fitted critical chemical potential. The $\xi^2$ fit and the $\chi_4^B$-zero fit agree to the quoted precision and differ in the next digit.}
\label{tab:methods}
\centering
\begin{tabular}{lcccc}
\hline\noalign{\smallskip}
\hline
Method & $\mu_c$ ($\Delta_{\max}=64$) & $\mu_c$ (32) & $\mu_c$ (16) & $T_c$ (16) \\
\hline
I: $\chi_2^{B,\max}$ & 174.28(12) & 174.04(5) & 173.93(2) & 152.03 \\
I: $\xi^2$ & 173.67(4) & 173.75(2) & 173.79(1) & 152.04 \\
II: $\chi_4^B$ zeros & 173.67(4) & 173.75(2) & 173.79(1) & 152.04 \\
III: $R_{42}$ & 173.97(4) & 173.88(1) & 173.858(5) & 152.03 \\
III: $R_{62}$ & 173.93(3) & 173.871(9) & 173.852(3) & 152.03 \\
\hline
\noalign{\smallskip}\hline
\end{tabular}
\end{table}

For BM1, seven trajectories ($\Delta\mu=64,32,\ldots,1$~MeV) give the same picture. With $\Delta\mu\le16$~MeV the five fits give $\mu_c=206.36$--206.48~MeV, against the exact 206.405~MeV, and $T_c=144.330$--144.336~MeV, against 144.334~MeV. The exponents are nearly the same as in the PLSM, e.g., $p_n=(2.02,\,8.05,\,14.08,\,20.10)$. This is expected, since the supersymmetric sector adds only regular terms to $\Omega$ and changes neither the order parameter nor the universality class. Thus, fluctuations can locate the CEP precisely, but they carry no signature of the supersymmetric dof.

\subsection{Contour maps of ratios}

\begin{figure}[tbp]
\centering
\includegraphics[width=\textwidth,height=0.72\textheight,keepaspectratio]{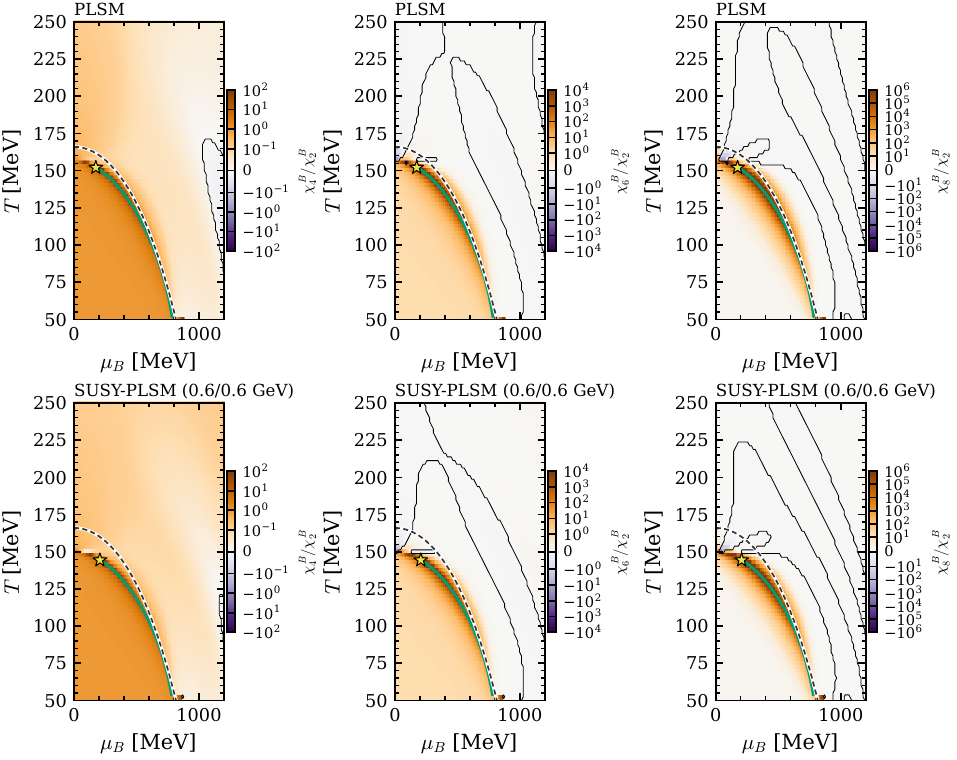}
\caption{Cumulant ratios $\chi_4^B/\chi_2^B$ (left), $\chi_6^B/\chi_2^B$ (middle) and $\chi_8^B/\chi_2^B$ (right) for the PLSM (top) and BM1 (bottom), on a symmetric logarithmic color scale (linear within the smallest decade shown). Black lines show zero contours. Green line are first-order transition. Star depicts CEP. White-dashed line presents chemical freeze-out curve of Ref.~\cite{Cleymans:2006}. Grid spacing 2.5~MeV in $T$ and 15~MeV in $\mu_B$.}
\label{fig:contours}
\end{figure}

Figure~\ref{fig:contours} maps $\chi_4^B/\chi_2^B$, $\chi_6^B/\chi_2^B$ and $\chi_8^B/\chi_2^B$ over the $(T,\mu_B)$ plane on the stable branch. Four regions can be distinguished.
\begin{enumerate}
\item \emph{Confined phase.} At low $T$ and $\mu_B$ all ratios are close to one, within $10^{-3}$ at $T=50$~MeV and 4\% at $T=100$~MeV. This is the hadron-gas limit of Sec.~\ref{sec:susc}, in line with lattice results below $T_{pc}$~\cite{Bazavov:2020,Borsanyi:2018}.
\item \emph{Near the first-order line.} From the hadronic side the ratios grow quickly. At $T=100$~MeV, $\chi_4^B/\chi_2^B$ rises from 1.04 at $\mu_B=300$~MeV to 4.5 at 600~MeV and 7.4 at 615~MeV. The growth is stronger for higher orders.
\item \emph{Chirally restored phase.} Here, the ratios drop quickly. At $T=100$~MeV, $\chi_4^B/\chi_2^B$ falls from 7.4 to 1.8 between $\mu_B=615$ and 630~MeV and reaches the free-quark range, 0.05--0.07, within about 100~MeV. Above $T_{pc}$ at small $\mu_B$, $\chi_6^B/\chi_2^B$ is negative, about $-0.074$ at $T=200$~MeV, as on the lattice~\cite{Bazavov:2020}. For $\mu_B\gtrsim1000$~MeV the strange condensate starts to melt, and $\chi_4^B/\chi_2^B$ becomes negative as $\mu_B/3$ approaches the strange constituent mass.
\item \emph{Critical region.} Near the CEP, the ratios take large values of both signs. The band with $\chi_4^B<0$ on the crossover side is too thin for the grid, but the zero contours mark it.
\end{enumerate}
The freeze-out curve crosses the PLSM first-order line at $\mu_B\approx600$--700~MeV, i.e., at $\sqrt{s_{NN}}\approx3$--4~GeV. This is why the 3 and 3.5~GeV points of Sec.~\ref{sec:hic} lie on the chirally restored branch. BM1 (lower row of Fig.~\ref{fig:contours}) shows the same four regions, with the critical region displaced together with the CEP. Near the first-order line, its ratios are larger ($\chi_4^B/\chi_2^B=5.9$ against 4.5 at $T=100$~MeV and $\mu_B=600$~MeV). Above $T_{pc}$ they are closer to the free-quark limits ($R_{42}=0.159$ and $R_{62}=-0.022$ at $T=200$~MeV, against 0.188 and $-0.074$). In the hadronic phase at $\mu_B=0$, the two models agree to better than $10^{-3}$. Thus, the supersymmetric sector changes mainly the dense and near-critical regions.

\section{Correlations between charges}
\label{sec:corr}

Off-diagonal susceptibilities show which dof carry the charges. Squarks carry the same quantum numbers as quarks, so the leading correlators cannot distinguish them. Here, we check how far this holds with the mean-field couplings, the Polyakov loop, and the meson gas included. All numbers refer to $\bm\mu=0$.

\begin{figure}[tbp]
\centering
\includegraphics[width=\textwidth,height=0.72\textheight,keepaspectratio]{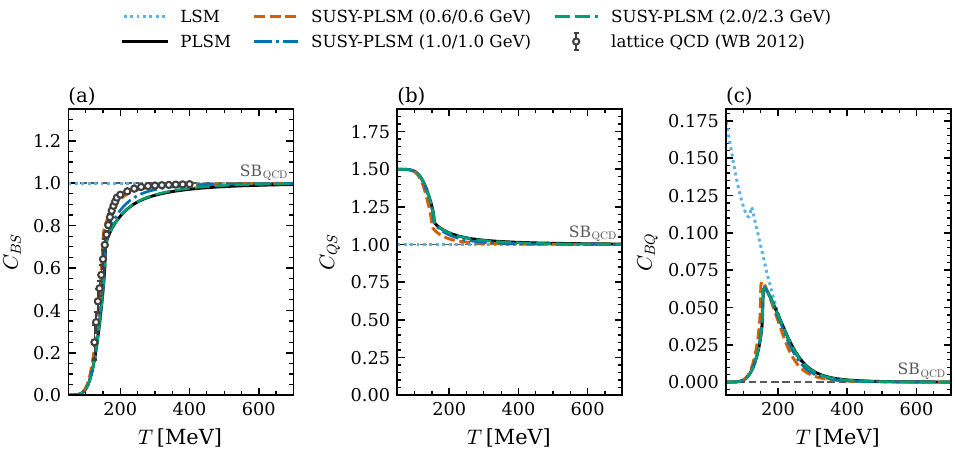}
\caption{Correlators of conserved charges at $\bm{\mu}=0$. Panels (a), (b), and (c) show the temperature dependence of the second-order correlators $C_{BS}$, $C_{QS}$, and $C_{BQ}$, respectively, as well as Eq.~(\ref{eq:CBS}). Symbols in panel (a) depict continuum-extrapolated lattice QCD (Wuppertal-Budapest~\cite{Borsanyi:2012chi}). The LSM and SUSY-LSM give $C_{BS}=C_{QS}=1$ at all temperatures and are omitted from panels (a) and (b).}
\label{fig:correlators}
\end{figure}

Figure~\ref{fig:correlators} shows the correlators $C_{BS}$, $C_{QS}$ and $C_{BQ}$ of Eq.~(\ref{eq:CBS}). Without the Polyakov loop and the meson gas, that is in the LSM and SUSY-LSM, $C_{BS}=C_{QS}=1$ at all temperatures, because strangeness sits only on $s$ and $\tilde{s}$ and $\sigma_y$ does not change their charges. Since $\chi^{BS}_{11}$ and $\chi^{S}_{2}$ come from different combinations in Eq.~(\ref{eq:polar4}), this is also a check of the numerics.

In the confined regime, $\phi \rightarrow 0$, the one- and two-quark terms in Eq.~(\ref{eq:fplus}) are strongly suppressed, and strangeness is carried mainly by kaon-like mesons and by the three-quark term $\propto z^3$. At $T=100$~MeV, the PLSM gives $C_{BS}=0.029$ and $C_{QS}=1.485$. At $T=125$~MeV lattice QCD gives $C_{BS}=0.249(81)$~\cite{Borsanyi:2012chi}, and the PLSM and BM1 give 0.17 and 0.22. The difference reflects a known limitation of PLSM-type models, the lack of a realistic strange-baryon spectrum~\cite{Skokov:2010vac,Schaefer:2010}. Their three-quark states are much heavier than physical strange baryons and cannot compete with kaons at low temperature. Superpartners of 0.6~GeV or heavier are Boltzmann suppressed below $T\simeq130$~MeV and do not change this. At $T=100$~MeV, all Polyakov-loop models give $\chi^{BS}_{31}/\chi^{BS}_{11}=\chi^{BQ}_{31}/\chi^{BQ}_{11}=1.0$, the value expected when the carriers have baryon number $|B|=1$, as in a hadron gas~\cite{Bazavov:2012fl}. For free quarks, the ratio is $q_B^2\,\chi_4^s/\chi_2^s$, which is 1/9 in the Boltzmann (heavy-quark) limit and $2/(3\pi^2)\approx 0.068$ for massless quarks. The LSM, which has no confinement, gives 0.13--0.15 at all temperatures and stays quark-like even at low temperature.

Toward the chiral crossover $C_{BS}$ rises quickly, to 0.66 in the PLSM at $T=156$~MeV, close to the lattice value $0.709(28)$ at $T=155$~MeV~\cite{Borsanyi:2012chi}. The PLSM transition is nevertheless somewhat too abrupt. $C_{BS}$ lies below the lattice data over $130\text{--}150$~MeV and agrees much better over $155\text{--}170$~MeV. Table~\ref{tab:latt} summarizes the agreement.

Superpartners act on the correlators in two ways:
\begin{enumerate}
\item \emph{Direct effects.} Thermal squarks are additional charge carriers with quark charges, so they drive $C_{BS}$ and $C_{QS}$ toward their free-quark value, one. Gluinos and sgluons carry no flavor charges and do not contribute directly.
\item \emph{Indirect effects.} All superpartners change the effective potential. This shifts the order parameters and lowers $T_{pc}$, so quark-like dof appear at lower temperatures.
\end{enumerate}

Near the crossover, the two can be separated. At $T=150$~MeV, the PLSM gives $C_{BS}=0.492$. Squarks alone (0.6~GeV) raise it to 0.670, gluinos alone to 0.536, and BM1, with both, to 0.753. The gluino effect is thus almost entirely indirect, through the shift of $T_{pc}$ from 156 to 154~MeV, while the squark effect is mainly direct. At high temperature the differences shrink. At $T=300$~MeV, all Polyakov-loop variants give $C_{BS}=0.94\text{--}0.99$, consistent with the lattice value $0.989(3)$~\cite{Borsanyi:2012chi}. The correlator $C_{BQ}$ adds information because it vanishes for three massless flavors, Eq.~(\ref{eq:CBQSB}). All Polyakov-loop models show a maximum, $C_{BQ}=0.063\text{--}0.067$, at $T=154\text{--}161$~MeV, and $C_{BQ}$ falls below 0.01 by $T=300$~MeV. Superpartners change $C_{BQ}$ little at all temperatures. We attribute this to $M_f^2=m_f^2+m_{\sq}^2$. A common soft mass raises all flavors alike and reduces the relative flavor breaking that drives $C_{BQ}$.

\begin{figure}[tbp]
\centering
\includegraphics[width=\textwidth,height=0.72\textheight,keepaspectratio]{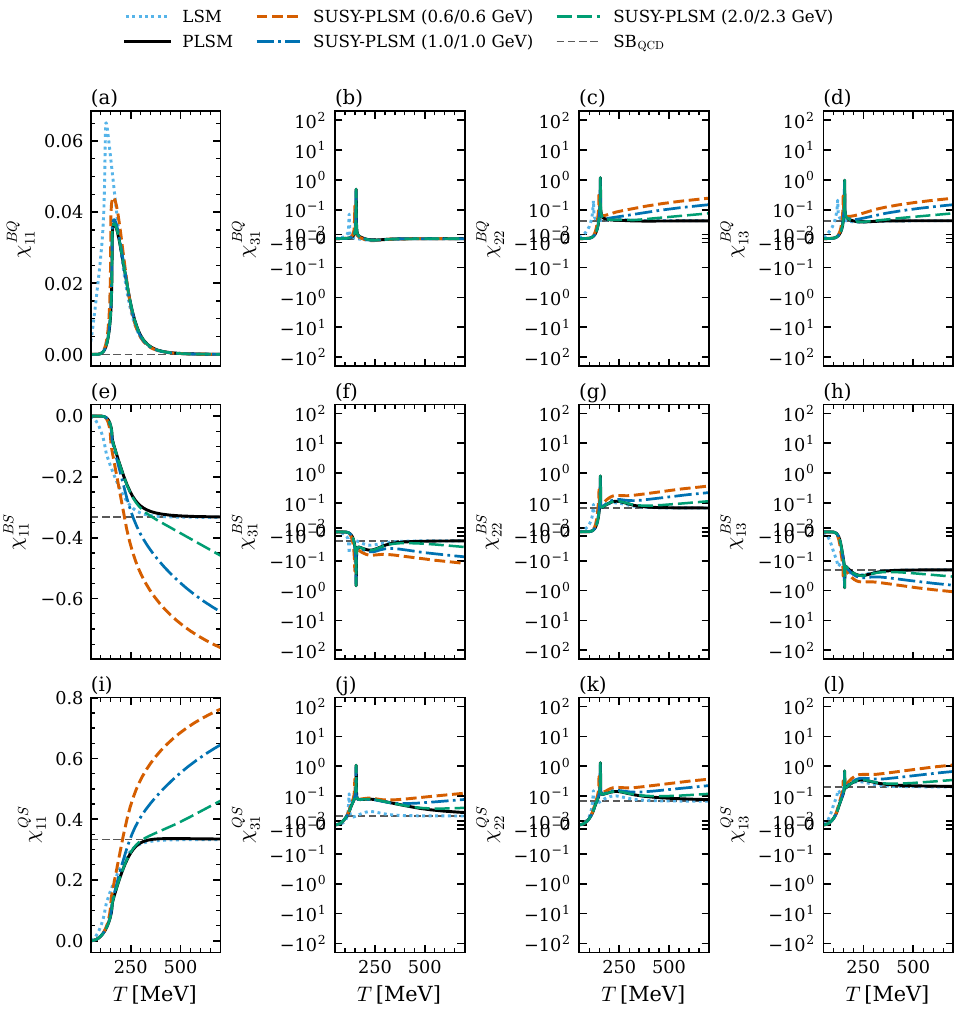}
\caption{Fourth-order mixed susceptibilities $\chi^{XY}_{31}$, $\chi^{XY}_{22}$, $\chi^{XY}_{13}$ and the second-order $\chi^{XY}_{11}$ for $XY=BQ$, $BS$, $QS$ at $\bm\mu=0$, computed with the polarization identity of Eq.~(\ref{eq:polar4}).}
\label{fig:mixed}
\end{figure}

Figure~\ref{fig:mixed} shows the mixed susceptibilities. In the confined phase, the fourth-order ones divided by $\chi_{11}^{XY}$ stay close to the hadronic values. Through the crossover, they develop peaks like those of $\chi_4^B$, because the fourth-order susceptibilities contain several powers of $H^{-1}$, Eq.~(\ref{eq:chi4impl}), and respond strongly to the softening of $\Omega$. In the PLSM, $\chi_{31}^{BS}/\chi_{11}^{BS}$ peaks at about 11 at $T=156$~MeV. BM1 peaks much lower, at 3.2 at $T=149$~MeV, because its crossover at $\mu=0$ is smoother, with a minimum $m_{\rm eff}$ of 102~MeV against 49~MeV in the PLSM. These narrow peaks are a feature of the model, not a universal prediction (Sec.~\ref{sec:discussion}).

Exact supersymmetry is different. There $M_f=m_f$, so the squarks become light above the transition. As explained in Sec.~\ref{sec:susc}, they enhance the fourth-order susceptibilities strongly. At $T=300$~MeV, we obtain $\chi_{31}^{BQ}/\chi_{11}^{BQ}=171$ and $\chi_4^B/\chi_2^B=3.8$, far above the massless-quark value $2/(3\pi^2)\approx0.068$. These numbers are qualitative, but they show that higher-order fluctuations are much more sensitive to light colored scalars than the equation of state.

\section{Comparison with lattice QCD, experiment, and other approaches}
\label{sec:compare}

This section compares our results with (i) lattice QCD at $\mu_B \simeq 0$, (ii) heavy-ion experiments, and (iii) other effective approaches. Lattice and experimental values are taken from tables in the original publications. The only exceptions are the STAR net-proton cumulant ratios $C_4/C_2$ and $C_6/C_2$ at $\sqrt{s_{NN}}=7.7\text{--}200$~GeV, which are reported only graphically and were therefore extracted from the published figures (Sec.~\ref{sec:hic}).

\subsection{Lattice QCD simulation at zero density}

Table~\ref{tab:latt} compares the models with the continuum-extrapolated lattice susceptibilities of Ref.~\cite{Borsanyi:2012chi}at 25 temperatures in the range $125\leq T\leq400$~MeV. As a measure of agreement, we use the mean of $[(y_{\rm model}-y_{\rm lat})/\delta y_{\rm lat}]^2$ over these temperatures. This is not a statistical $\chi^2$, because the lattice points are correlated and the model carries no uncertainty. It measures the typical model--lattice difference in units of the lattice error.

\begin{table}[tbp]
\caption{Distance between the model predictions and continuum-extrapolated lattice-QCD results at $\bm{\mu}=0$~\cite{Borsanyi:2012chi}. Results are shown for $\chi_2^B$, $\chi_2^Q$, $\chi_2^S$, and $C_{BS}$. The last column gives the pseudocritical temperature $T_{pc}$, taken from the minimum of the screening mass $m_{\rm eff}$. For each observable, the entry is the mean squared deviation from the lattice data in units of the lattice uncertainty, averaged over $125\leq T\leq400$~MeV. For comparison, lattice QCD yields $T_{pc}=156.5\pm1.5$~MeV~\cite{Bazavov:2019tc}.}
\label{tab:latt}
\begin{tabular}{lrrrrr}
\hline\noalign{\smallskip}
Model & $\chi^B_2$ & $\chi^Q_2$ & $\chi^S_2$ & $C_{BS}$ & $T_{pc}$ [MeV]\\
\hline
LSM & 745 & 73 & 124 & 100 & 121\\
PLSM & 8.2 & 75 & 11 & 169 & 156\\
HB (2.0/2.3 GeV) & 18 & 92 & 23 & 159 & 156\\
BM2 (1.0 GeV) & 255 & 391 & 260 & 67 & 155\\
BM1 (0.6 GeV) & 1092 & 1300 & 994 & 6.0 & 149\\
$\sq$ only, 0.6 GeV & 1016 & 1274 & 955 & 15 & 151\\
$\gl$ only, 0.6 GeV & 14 & 72 & 12 & 76 & 154\\
$O$ only, 0.6 GeV & 15 & 72 & 12 & 75 & 154\\
SUSY-LSM (0.6 GeV) & 2349 & 1411 & 1331 & 100 & 119\\
exact SUSY & 8606 & 7619 & 5828 & 55 & 121\\
\noalign{\smallskip}\hline
\end{tabular}
\end{table}

The comparison shows four trends:
\begin{enumerate} 
\item The PLSM reproduces $\chi_2^B$ and $\chi_2^S$ within a few lattice uncertainties, and its $T_{pc}$ agrees with lattice QCD. It overestimates $\chi_2^Q$ above the crossover: at $T=200$~MeV it gives $\chi_2^Q=0.66$, against the lattice value 0.530(10). The quark sector approaches its Stefan--Boltzmann limit too quickly, while the mesons still contribute. In addition, the rise of $C_{BS}$ occurs too late relative to the lattice results (see Sec.~\ref{sec:corr}).
\item Scenarios with squarks lighter than about 1~GeV overpredict all three diagonal susceptibilities by a large factor. Squarks carry baryon number, electric charge and strangeness with the full color and flavor multiplicity of quarks, so their thermal population raises these fluctuations well above the lattice values.
\item Gluinos and sgluons of about 0.6~GeV have a much smaller effect on the susceptibilities. They carry no electric or flavor charge and act only indirectly, through the thermodynamic background. They move $T_{pc}$ by about 2~MeV. As shown in Sec.~\ref{sec:phase}, they are nevertheless in conflict with the lattice equation of state.
\item BM1 describes $C_{BS}$ much better than the PLSM (6.0 against 169). This is not evidence for thermal squarks, because it comes with a severe loss of agreement in the diagonal susceptibilities. The strange squarks supply the baryon--strangeness correlation that the PLSM lacks because its strange-baryon sector is incomplete.
\end{enumerate}

\subsection{Do supersymmetric dof improve the agreement with lattice QCD?}
\label{sec:verdict}

\begin{table}[tbp]
\caption{Summary of the comparison between the model predictions, lattice-QCD results, and heavy-ion collision data. Row 1 gives the excess pressure relative to the lattice-based equation of state of Ref.~\cite{Alba:2018} at $T=300$~MeV. Rows 2--5 list the mean squared deviations from the continuum-extrapolated lattice-QCD data of Ref.~\cite{Borsanyi:2012chi}, expressed in units of the corresponding lattice uncertainty (see Tab.~\ref{tab:latt}). Smaller values indicate better agreement. Row 6 gives $T_{pc}$, and row 7 gives the maximum value of $\chi_4^B/\chi_2^B$ at $\bm{\mu}=0$, noting that current lattice-QCD calculations do not exhibit a peak exceeding unity~\cite{Bazavov:2017eos,Borsanyi:2018}. Row 8 shows the root-mean-square deviation of the model predictions for the net-baryon ratio $C_1/C_2$, evaluated at the STAR freeze-out points, relative to the measured STAR net-proton values (Table~\ref{tab:c1c2}). The HRG result is 0.049. Values in parentheses refer to the same model with $g=6.32$ (Sec.~\ref{sec:preprint}). In each row, the best-performing result is highlighted in bold.}
\label{tab:verdict}
\begin{tabular}{llllll}
\hline\noalign{\smallskip}
Observable & Reference & PLSM & HB (2.0/2.3 GeV) & BM2 (1.0 GeV) & BM1 (0.6 GeV)\\
\hline
$\Delta P/P_{\rm lat}$ at 300 MeV & $\pm$ few \% & $\mathbf{<3\%}$ & $<10\%$ & $+36\%$ & $+83\%$\\
$\chi^B_2$ & lattice & 8.2 (\textbf{7.7}) & 17.9 (17.4) & 255 (255) & 1092 (1093)\\
$\chi^Q_2$ & lattice & \textbf{75} (76) & 92 (92) & 391 (391) & 1300 (1299)\\
$\chi^S_2$ & lattice & 11.2 (\textbf{10.8}) & 23.4 (23.0) & 260 (259) & 994 (997)\\
$C_{BS}$ & lattice & 169 (161) & 159 (151) & 67 (62) & 6.0 (\textbf{5.7})\\
$T_{pc}$ [MeV] & $156.5\pm1.5$ & \textbf{156} (\textbf{157}) & \textbf{156} (\textbf{157}) & 155 (156) & 149 (150)\\
max $\chi^B_4/\chi^B_2$ & $\lesssim1$ & 14.5 (3.65) & 14.6 & 11.6 & \textbf{4.1}\\
$C_1/C_2$ rms & STAR & \textbf{0.257} & \textbf{0.257} & 0.271 & 0.335\\
\noalign{\smallskip}\hline
\end{tabular}
\end{table}

Table~\ref{tab:verdict} collects all comparisons. Within the benchmarks studied, supersymmetric dof do not improve the overall agreement with lattice QCD and experiment, for three reasons.
\begin{enumerate}
\item \emph{Light superpartners ($\lesssim1$~GeV) worsen the agreement.} They move the pressure, the diagonal susceptibilities, $T_{pc}$ and the STAR $C_1/C_2$ away from the reference values. For the susceptibilities the deviation measure grows by one to two orders of magnitude, and the excess pressure is far larger than the lattice precision~\cite{Borsanyi:2014eos,Bazavov:2014eos}. The reason hardly depends on model details. Superpartners add colored dof, squarks also add charges, and the lattice EoS leaves little room for extra excitations. BM1 and BM2 exceed the QCD SB pressure above 292 and 375~MeV.
\item \emph{Heavy superpartners ($\gtrsim2$~GeV) have no visible effect.} HB agrees with the PLSM within the precision of every observable, and its CEP moves by only 0.05~MeV in $\mu_B$. For masses allowed by collider searches~\cite{ATLAS:2021,CMS:2020} the extension is compatible with lattice QCD, but only because the superpartners are too heavy to matter thermodynamically.
\item \emph{The apparent improvements are side effects.} The inclusion of light superpartners improves the description of three key observables: the baryon-strangeness correlation $C_{BS}$, the peak of the susceptibility ratio $\chi_4^B/\chi_2^B$, and the curvature parameter $\kappa_2$, which reaches 0.0174 in BM1, compared with 0.0205. The better $C_{BS}$ comes with a loss of more than two orders of magnitude in the diagonal susceptibilities. The smaller peak and $\kappa_2$ follow mainly from the lower $T_{pc}$. A 2.8\% reduction of $g$ lowers the peak in the same way without superpartners (Sec.~\ref{sec:preprint}). The two shortcomings that light superpartners seem to cure, the missing strange baryons and a CEP too close to the temperature axis, belong to the non-supersymmetric part of the model.
\end{enumerate}

Taken together, the lattice results at $\bm{\mu}=0$ exclude colored superpartners of 1~GeV or lighter in the SUSY-PLSM, while at 2~GeV their effect is already negligible. Our benchmarks do not resolve the range in between. This holds for both couplings and for every criterion in Table~\ref{tab:verdict}.

\subsection{Comparison with heavy-ion experiments}
\label{sec:hic}

We evaluate the cumulant ratios along the freeze-out curve of Ref.~\cite{Cleymans:2006},
\begin{equation}
T_{\rm fo}=a-b\,\mu_B^2-c\,\mu_B^4,\qquad \mu_B=\frac{d}{1+e\sqrt{s_{NN}}} ,
\label{eq:fo}
\end{equation}
with $a=0.166$~GeV, $b=0.139$~GeV$^{-1}$, $c=0.053$~GeV$^{-3}$, $d=1.308$~GeV and $e=0.273$~GeV$^{-1}$. The chemical freeze-out curve can also be defined by other conditions~\cite{Tawfik:2014eba}, for instance a constant normalized entropy density $s/T^3$~\cite{Tawfik:2006fo}, a constant trace anomaly $(\epsilon-3p)/T^4$~\cite{Tawfik:2013ta}, or a vanishing product $\kappa\sigma^2$ of higher-order moments~\cite{Tawfik:2013dba}. These conditions are closely related to each other~\cite{Abbas:2016fo}. At each energy, we keep the branch with lower $\Omega$. We set $\mu_Q=\mu_S=0$ and do not impose strangeness neutrality~\cite{Andronic:2018}. The model gives grand-canonical net-baryon ratios, so the limitations of Sec.~\ref{sec:cumulants} apply. We compare trends and orders of magnitude. We also use the nine freeze-out points that STAR deduced for 0--5\% Au+Au, from $(200~{\rm GeV},164.3,28)$ to $(7.7~{\rm GeV},144.3,398)$ in MeV, given as $(\sqrt{s_{NN}},T,\mu_B)$ in Table~I of Ref.~\cite{STAR:2021prc}. Compared with Eq.~(\ref{eq:fo}), they lie 2--8~MeV lower in $T$ for $\sqrt{s_{NN}}\ge14.5$~GeV. All lie above the PLSM phase boundary, by about 2~MeV at 39~GeV and 10~MeV at 7.7~GeV. As a baseline, we use the ideal hadron resonance gas (HRG) \cite{Karsch:2003vd,Karsch:2003zq,Tawfik:2004vv,Tawfik:2004sw,Tawfik:2014eba}, with $C_1/C_2=C_3/C_2=\tanh(\mu_B/T)$ and $C_4/C_2=C_6/C_2=1$~\cite{Andronic:2018}.

\begin{figure}[tbp]
\centering
\includegraphics[width=\textwidth,height=0.72\textheight,keepaspectratio]{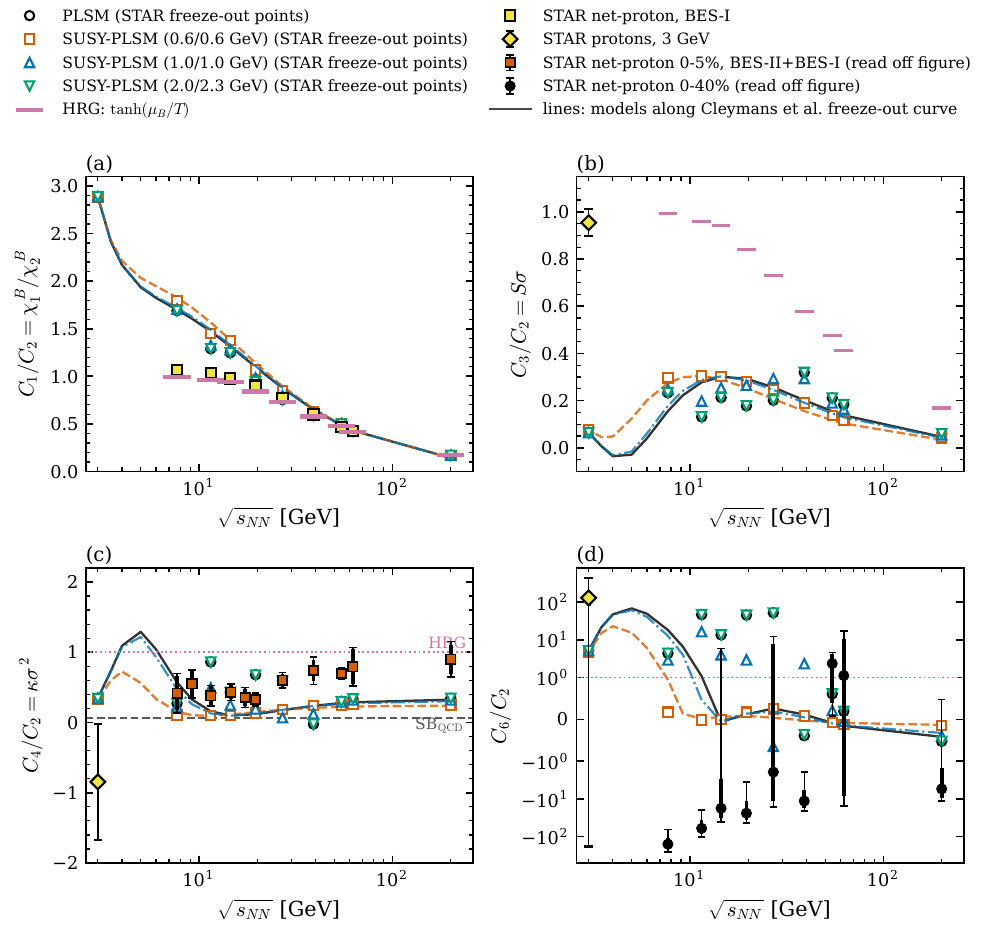}
\caption{Net-baryon cumulant ratios along the freeze-out curve as functions of $\sqrt{s_{NN}}$: (a) $C_1/C_2$, (b) $C_3/C_2$, (c) $C_4/C_2$, and (d) $C_6/C_2$. Curves show model predictions from Eq.~(\ref{eq:fo}), where open symbols denote the corresponding values at the STAR freeze-out points~\cite{STAR:2021prc} and at 3 GeV. The purple curve represents the Boltzmann HRG. The gray dashed line in panel (c) indicates the Stefan--Boltzmann limit, $2/(3\pi^2)$. Filled symbols show STAR measurements: net-proton $C_1/C_2$ from BES-I~\cite{STAR:2021prl}, proton cumulant ratios at 3 GeV~\cite{STAR:2023}, net-proton $C_4/C_2$ from BES-II (7.7--27 GeV) and BES-I (39--200 GeV)~\cite{STAR:2025bes2}, and net-proton $C_6/C_2$~\cite{STAR:2023prl}. The latter two data sets were digitized from the published figures. The estimated digitization uncertainties were added in quadrature to the experimental errors. Thick and thin error bars denote statistical and total uncertainties, respectively.}
\label{fig:fo}
\end{figure}

\begin{table}[tbp]
\centering
\caption{Goodness-of-fit of the model predictions to the STAR net-proton cumulant ratios $C_4/C_2$ (0--5\% centrality) and $C_6/C_2$ (0--40\% centrality), evaluated at the nine collision energies for which both STAR measurements and STAR freeze-out parameters are available, $\sqrt{s_{NN}}=7.7$, 11.5, 14.5, 19.6, 27, 39, 54.4, 62.4, and 200 GeV. The fit-quality measure is defined as $\chi^2/N=(1/N)\sum_i (d_i-m_i)^2/\sigma_i^2$, where $d_i$ and $m_i$ denote the data and model values, respectively, and $\sigma_i$ includes the statistical, systematic, and digitization uncertainties of the data added in quadrature. No model uncertainty is included. The $C_4/C_2$ and $C_6/C_2$ data were digitized from the STAR figures shown in Fig.~\ref{fig:fo}. For comparison, the Boltzmann HRG baseline predicts $C_4/C_2=C_6/C_2=1$.}
\label{tab:c4c6}
\begin{tabular}{lcc}
\hline\noalign{\smallskip}
\hline
 & $\chi^2/N$, $C_4/C_2$ & $\chi^2/N$, $C_6/C_2$\\
\hline
HRG & 14.2 & 1.18\\
PLSM & 7.90 & 4.46\\
BM2 (SPLSM2) & 7.81 & 1.43\\
BM1 (SPLSM1) & 8.59 & 1.17\\
HB (SPLSM$_{\rm LHC}$) & 7.87 & 4.40\\
\hline
\noalign{\smallskip}\hline
\end{tabular}
\end{table}

\begin{table}[tbp]
\caption{Net-baryon $C_1/C_2$ evaluated at the STAR freeze-out points determined in Ref.~\cite{STAR:2021prc} and compared with the corresponding STAR net-proton measurements~\cite{STAR:2021prl}. The last row reports the root-mean-square deviation between the model predictions and the eight STAR data points. For reference, the Boltzmann HRG baseline is given by $C_1/C_2=\tanh(\mu_B/T)$.}
\label{tab:c1c2}
\begin{tabular}{lccccc}
\hline\noalign{\smallskip}
$\sqrt{s_{NN}}$ [GeV] & STAR & HRG & PLSM & BM2 (1.0 GeV) & BM1 (0.6 GeV)\\
\hline
7.7  & 1.067 & 0.992 & 1.689 & 1.706 & 1.795\\
11.5 & 1.035 & 0.958 & 1.289 & 1.325 & 1.450\\
14.5 & 0.979 & 0.940 & 1.247 & 1.277 & 1.376\\
19.6 & 0.901 & 0.840 & 0.941 & 0.981 & 1.065\\
27   & 0.770 & 0.730 & 0.754 & 0.794 & 0.853\\
39   & 0.597 & 0.577 & 0.589 & 0.606 & 0.630\\
54.4 & 0.468 & 0.477 & 0.499 & 0.501 & 0.506\\
62.4 & 0.425 & 0.411 & 0.424 & 0.426 & 0.429\\
\hline
rms deviation & -- & 0.049 & 0.257 & 0.271 & 0.335\\
\noalign{\smallskip}\hline
\end{tabular}
\end{table}

The ratio $C_1/C_2$, the mean over the variance, is the best-measured cumulant ratio and the least sensitive to critical fluctuations. Therefore, it tests whether the dof at freeze-out are mainly hadronic. At 39~GeV and above, all models reproduce the STAR data within about $9\%$. At lower energies the PLSM increasingly overestimates the data, by up to 58\% at 7.7~GeV, with an rms deviation of 0.257. The HRG stays within 8\% at all energies, with an rms deviation of 0.049. For $\mu_B\gtrsim250$~MeV the STAR freeze-out points lie close to the model crossover, where thermal quarks contribute. For quark-like carriers $C_1/C_2$ grows almost linearly with $\mu_B/T$, while the hadronic value $\tanh(\mu_B/T)$ stays bounded. Squarks add carriers with the same $\mu_B$ dependence, so BM2 and BM1 do worse, with rms deviations of 0.271 and 0.335. HB is practically identical to the PLSM. Isospin corrections change the net-proton ratio by only a few percent~\cite{Kitazawa:2012,Asakawa:2016}. The excess therefore points to a limitation of the mean-field quark--meson description in the freeze-out region.

For the skewness ratio $C_3/C_2$, the difference is larger. The HRG gives 0.17 at 200~GeV and 0.99 at 7.7~GeV. The PLSM gives only 0.06--0.32, and BM1 0.04--0.30. At 3~GeV, the PLSM gives 0.06, while STAR finds $0.954\pm0.005\,(\mathrm{stat})\pm0.058\,(\mathrm{syst})$ for protons~\cite{STAR:2023}. This is a difference of about $15\sigma$, while the HRG agrees with the data. In the model the 3-GeV freeze-out point lies deep in the chirally restored region, where the carriers are quark-like. Superpartners do not change this. Their effect on $C_3/C_2$ is negligible at all energies considered.

Along Eq.~(\ref{eq:fo}), the PLSM kurtosis ratio $C_4/C_2$ is non-monotonic. It falls from 0.32 at 200~GeV to 0.10 at 14.5~GeV, rises to 1.29 at 5~GeV and drops to 0.34 at 3~GeV. BM1 shows a weaker version (minimum 0.095 at 11.5~GeV, maximum 0.73 at 4~GeV), and the LSM stays near the free-quark value 0.08. At the STAR points, the PLSM values range from $-0.02$ at 39~GeV to 0.86 at 11.5~GeV, because $\chi_4^B$ changes sign within a few MeV of the crossover.

STAR found a non-monotonic energy dependence of $C_4/C_2$ in BES-I with a significance of about $3.1\sigma$~\cite{STAR:2021prl,STAR:2021prc}. The BES-II data show a minimum near 19.6~GeV that differs from non-critical baselines by $2$--$5\sigma$~\cite{STAR:2025bes2}. The 0--5\% data of Fig.~\ref{fig:fo}(c), read off Fig.~3(c) of Ref.~\cite{STAR:2025bes2}, fall from $0.90\pm0.25$ at 200~GeV to $0.33\pm0.09$ at 19.6~GeV and stay at 0.36--0.55 below. They lie below the HRG value everywhere, by up to $7.3\sigma$ at 19.6~GeV, and above all models at 39--200~GeV. The PLSM reproduces a minimum followed by a rise toward lower energies, but near 14.5~GeV rather than 19.6~GeV. All models give $\chi^2/N\simeq8$,  Tab.~\ref{tab:c4c6}, and lie below the data by factors of 2--3 at the highest energies. Superpartners do not help (BM2: 7.8, BM1: 8.6). The HRG does even worse ($\chi^2/N=14.2$), mainly because it cannot produce the suppression below one, which is partly due to global baryon-number conservation~\cite{Bzdak:2020}.

At the lowest available energy, $\sqrt{s_{NN}}=3$~GeV, STAR reports $C_4/C_2=-0.85\pm0.09\,(\mathrm{stat})\pm0.82\,(\mathrm{syst})$~\cite{STAR:2023}. The PLSM value, $C_4/C_2=0.34$, lies about $1.4\sigma$ above it, so the present uncertainty at this energy is too large to constrain the model. Along Eq.~(\ref{eq:fo}) the model $C_6/C_2$ is large and positive at 4--10~GeV (up to 68 at 5~GeV in the PLSM) and small and negative above 50~GeV ($-0.52$ for the PLSM and $-0.15$ for BM1 at 200~GeV). The negative sign at 200~GeV agrees with lattice QCD~\cite{Bazavov:2020} and STAR~\cite{STAR:2023prl}. Figure~\ref{fig:fo}(d) shows the 0--40\% STAR values read off Fig.~4 of Ref.~\cite{STAR:2023prl}. They are negative except at 54.4 and 62.4~GeV, from $-158\pm93$ at 7.7~GeV to $-5.4\pm5.9$ at 200~GeV. The PLSM and HB give $+13$ to $+52$ at 11.5--27~GeV, 1.3--3.8 standard deviations above the data, with $\chi^2/N=4.5$. BM1 and BM2 stay closer to zero ($\chi^2/N=1.2$ and 1.4) but do no better than the HRG (1.2). The large errors and the different centrality class make $C_6/C_2$ the weakest test. At 3~GeV, STAR reports $C_6/C_2=129\pm51\,({\rm stat})\pm307\,({\rm syst})$~\cite{STAR:2023}, compatible with the model values 5.2 (PLSM) and 4.6 (BM1).

At $\sqrt{s_{NN}}\leq4$~GeV, the freeze-out points deduced from the model lie on the chirally restored side of the first-order boundary (Sec.~\ref{sec:phase}). This is hard to reconcile with the STAR data at 3~GeV, which hadronic transport models describe well~\cite{STAR:2023}. The $15\sigma$ difference in $C_3/C_2$ is the clearest sign. It suggests that the model places the first-order boundary at too small $\mu_B$, which is consistent with the finding of Sec.~\ref{sec:gdep} that $g=6.5$ puts the CEP at small $\mu_B$.

At LHC energies, the ALICE experiment has measured net-proton cumulants up to third order at $\sqrt{s_{NN}}=2.76$ and $5.02$~TeV~\cite{ALICE:2020,ALICE:2023}. After correction for baryon-number conservation, $C_3/C_1\simeq1$, in agreement with lattice QCD and the HRG within about 4\%. For $\mu_B\to0$, $C_3/C_1\to\chi_4^B/\chi_2^B$. In the PLSM, this ratio falls from 14.5 at $T_{pc}$ to 0.29 at $T=170$~MeV (Fig.~\ref{fig:ratios}) and is 0.35 at the 200-GeV freeze-out point. This is well below the near-unity value indicated by ALICE. Matching it would require freeze-out several MeV below the model $T_{pc}$. Superpartners do not help: BM1 gives an even smaller ratio, $0.25$, at 200~GeV.

\subsection{Other determinations of the CEP}

\begin{table}[tbp]
\caption{Comparison of CEP estimates obtained from different theoretical approaches. Results from the present work are calculated explicitly, while the remaining estimates are taken from the corresponding cited references.}
\label{tab:cepcomp}
\begin{tabular}{lll}
\hline\noalign{\smallskip}
Approach & $(\Tcep,\mucep)$ [MeV] & Ref.\\
\hline
PLSM, $g=6.5$ & $(152.0^{+2.4}_{-2.5},\,173.8^{+2.1}_{-0.0})$ & this work\\
BM1, $g=6.5$ & $(144.3^{+2.2}_{-2.3},\,206.4^{+4.7}_{-2.8})$ & this work\\
PLSM, $g=6.32$ & $(144.2,\,306.2)$ & this work\\
SUSY-PLSM (cusp conditions), $g=6.5$ & $(146.3,\,304.1)$ & \cite{Tawfik:2026susy}\\
PLSM, $g=6.0$ & $(128.3,\,465.8)$ & this work\\
PLSM, $g=5.8$ & $(116.8,\,547.7)$ & this work\\
FRG & $(107,\,635)$ & \cite{Fu:2020}\\
Lattice-based estimate & $T\approx100$--$105$, $\mu\approx420$--$430$ & \cite{Clarke:2025}\\
Lattice QCD & no criticality for $\mu_B\lesssim300$ & \cite{Borsanyi:2020tc,Bazavov:2019tc}\\
\noalign{\smallskip}\hline
\end{tabular}
\end{table}

Table~\ref{tab:cepcomp} compares our CEPs with other estimates. None of them is a first-principles result, but recent FRG and lattice-based studies favor a CEP at large chemical potential, $\mucep\gtrsim400$~MeV, and low temperature, $\Tcep\lesssim110$~MeV. In the PLSM, this region is approached by lowering the coupling to $g\simeq5.8$--6.1, i.e., $m_l=267$--281~MeV. At $g=5.8$ the CEP reaches $\mucep=548$~MeV, but $\Tcep$ is still 117~MeV. BM1 behaves similarly (Fig.~\ref{fig:cepg}). A large shift of the CEP by superpartners would require light superpartners, which the lattice equation of state disfavors. Within the parameter space considered, changing the quark--meson coupling moves the CEP toward this region more effectively than adding superpartners.

\section{Discussion}
\label{sec:discussion}

\paragraph{CEP shift versus parameter uncertainty.} Squarks carry $B$, $Q$ and $S$, and their masses $M_f^2=m_f^2+m_{\sq}^2$ depend on the condensates. Therefore, they enter both the susceptibilities and the gap equations. Gluinos and sgluons carry no flavor charge and act on the chiral sector only through the Polyakov loop. The largest supersymmetric shift found here, $\Delta\mucep=+33$~MeV, is reproduced without superpartners by lowering $g$ by 0.04 (Sec.~\ref{sec:gdep}). This changes $m_l$ by less than 2~MeV, which is well within the uncertainty of the vacuum inputs. The mass of the $f_0(500)$, for example, is known only within a broad range~\cite{PDG:2024}. A measured CEP location alone would therefore not separate supersymmetric effects from a reparametrization of the chiral sector. Other model uncertainties behave similarly. Varying $T_0$ by $\pm8$~MeV moves the CEP by about 2.5~MeV in $T$ and 2~MeV in $\mu_B$, and removing the meson octet moves it by $-3$~MeV in $T$ and $+14$~MeV in $\mu_B$. None of these variations, however, produces a pressure excess comparable to the 80\% caused by superpartners of 0.6~GeV at $T=300$~MeV. The EoS and the susceptibilities at $\bm\mu=0$ therefore separate the two kinds of effects, while the CEP does not.

\paragraph{Mean-field exponents.} Method~IV reproduces the mean-field law $p_n=3n-4$ within 0.11 for $n\le8$. This validates the numerics but is not a prediction for QCD. Fluctuations of the order parameter change the exponents to the 3D Ising values, $p_n\approx(5n-6)/2$~\cite{Stephanov:2009}. For $\chi_6$ and $\chi_8$, the two laws differ by two and three powers of $\xi$. FRG studies with mesonic fluctuations~\cite{Skokov:2011,Fu:2020,Braun:2009epjc} show that such fluctuations also move the CEP and change the size of the critical region. The mean-field width of the critical region, which shrinks as $\Delta\mu^{3/2}$, is not reliable either, since the critical region of QCD is expected to be narrow~\cite{Hatta:2003}. Therefore, the CEP coordinates of Tab.~\ref{tab:cep} carry a systematic uncertainty that may be larger than the parameter variations studied here.

\paragraph{No-sea approximation.} At $T_{pc}$, the PLSM gives $R_{42}=14.5$ and $R_{62}\approx2\times10^3$, while lattice QCD finds both ratios of order one~\cite{Bazavov:2020,Borsanyi:2018}. The enhancement comes with a small screening mass, $m_{\rm eff}=49$~MeV, so the model lies close to criticality in parameter space. A likely cause is the omission of the fermionic vacuum term, which is known to soften the chiral transition~\cite{Skokov:2010vac,Schaefer:2012}. We keep the no-sea approximation for consistency with Ref.~\cite{Tawfik:2026susy}. Therefore, the higher-order cumulants of the PLSM at $\bm\mu=0$ are not quantitatively reliable. The observables we use to test the superpartners, namely the second-order susceptibilities, the EoS and $T_{pc}$, are much less sensitive to this approximation.

\paragraph{Further approximations.}
\begin{enumerate}
\item \emph{Charge conditions.} We set $\mu_Q=\mu_S=0$. Heavy-ion collisions have net strangeness zero and $n_Q/n_B\simeq0.4$, which gives $\mu_S\simeq\mu_B/4$ and a small negative $\mu_Q$~\cite{Bazavov:2012fo,Borsanyi:2014fo}. We have not evaluated the effect on the phase boundary and the susceptibilities.
\item \emph{Polyakov-loop potential.} The potential is fitted to pure-gauge thermodynamics and is not refitted after the adjoint superpartners are added. These fields may change the effective scale $T_0$. The variation $T_0\pm8$~MeV estimates this effect but does not replace a new fit.
\item \emph{Soft breaking.} We use common soft masses and $A=0$. Squark mixing would lower the lightest squark and increase its contribution.
\item \emph{Exact supersymmetry at finite density.} The Bose distribution becomes singular for $M_f\to\mu_f$, which signals possible squark condensation. Therefore, we study exact supersymmetry only at $\bm\mu=0$.
\item \emph{Sgluons.} Sgluons exist only for Dirac gluinos~\cite{Plehn:2009,Choi:2008}. At 0.6~GeV, gluinos and sgluons each give about a quarter of the combined shift of $\Tcep$, so Majorana gluinos without sgluons would give a smaller color-octet effect.
\end{enumerate}

\paragraph{Heavy-ion data.} The comparison of Sec.~\ref{sec:hic} is semi-quantitative. Net-proton cumulants differ from net-baryon susceptibilities because of isospin, acceptance, volume fluctuations and baryon-number conservation~\cite{Kitazawa:2012,Bzdak:2020,Bluhm:2017epjc,Bzdak:2017epjc}. Near the CEP, the system may also be out of equilibrium because of critical slowing down~\cite{Berdnikov:2000}. Two discrepancies are nevertheless clear. Below $\sqrt{s_{NN}}=20$~GeV the models overestimate $C_1/C_2$ by up to 58\%, while the HRG stays within 8\% of the data. The corrections listed above are of the order of a few percent and cannot explain this difference. At 3~GeV, the model skewness lies $15\sigma$ below the STAR value. Both results suggest that the model phase boundary at large $\mu_B$ lies at too low temperatures for the empirical freeze-out conditions.

\paragraph{Can fluctuations test supersymmetry?} The CEP location is not a reliable signature, because it is degenerate with the chiral parameters and uncertain in the mean-field approximation. The second-order susceptibilities $\chi_2^B$, $\chi_2^Q$ and $\chi_2^S$ at high temperature are more promising. Lattice QCD constrains them at the few-percent level up to 400~MeV and beyond~\cite{Borsanyi:2012chi,Bazavov:2012fl,Bollweg:2021}. Additional light colored scalars with baryon number would raise them above the quark SB limits. In the present framework, colored superpartners of about 1~GeV or lighter would therefore produce visible deviations from lattice QCD. Such thermodynamic bounds are much weaker than the collider limits~\cite{ATLAS:2021,CMS:2020}. Their value is that they test additional colored dof without any assumption about how these states are produced in collisions.

\section{Conclusions}
\label{sec:concl}

We have extended the SU(3) LSM and PLSM with $N_f=2+1$ quark flavors by squarks, gluinos and sgluons, for exact and softly broken supersymmetry. We computed all susceptibilities $\chi^{BQS}_{ijk}$ up to eighth order, including the response of the order parameters, with an exact Taylor-mode recursion. We studied the thermodynamics, the cumulant ratios, the charge correlators, and the phase structure for $50\le T\le700$~MeV and $0\le\mu_B\le1200$~MeV. The CEP was located from the cusp conditions and from four methods based on fluctuations. The results were compared with lattice QCD and with heavy-ion data. Our main conclusions are the following.
\begin{enumerate}
\item \emph{PLSM at $\bm\mu=0$.} The model reproduces $T_{pc}\simeq156$~MeV and the lattice pressure for $T=150$--400~MeV within $-9\%$ to $+3\%$. The susceptibilities $\chi_2^B$ and $\chi_2^S$ agree with lattice QCD within a few lattice errors. The higher-order cumulant ratios are far too large near $T_{pc}$, most likely because the fermionic vacuum term is omitted.
\item \emph{PLSM endpoint.} The CEP lies at $(\Tcep,\mucep)=(152.0^{+2.4}_{-2.5},\,173.8^{+2.1}_{-0.0})$~MeV, where the errors come from $T_0$ alone. It depends strongly on the quark--meson coupling, $d\mucep/dg\approx-900$~MeV. For $g\lesssim6.3$, it moves to $\mucep\gtrsim300$~MeV, as required by lattice QCD.
\item \emph{CEP from fluctuations.} All four methods recover the CEP within 0.2~MeV from data no farther than 32~MeV away. The exponents follow the mean-field law $p_n=3n-4$ within 0.11 and differ from the 3D Ising values for $n\ge4$. This is a check of the calculation, not evidence for QCD critical behavior.
\item \emph{Superpartners.} Exact supersymmetry makes the transition at $\bm\mu=0$ first order, with $T_c=121.5$~MeV. A common soft mass of 0.6~GeV moves the CEP to $(144.3^{+2.2}_{-2.3},\,206.4^{+4.7}_{-2.8})$~MeV. The shift of $\mucep$ is non-monotonic in the mass and is driven mainly by the squarks. Below about 0.29~GeV, the transition at $\bm\mu=0$ becomes first order. Superpartners of 2~GeV and heavier move the CEP by less than 0.05~MeV.
\item \emph{Degeneracy.} The supersymmetric CEP shift equals the effect of a change of less than 2~MeV in $m_l$. The CEP shift alone is therefore not an independent signature of supersymmetry.
\item \emph{Comparison with lattice QCD and STAR.} Superpartners of 1~GeV or lighter worsen the agreement with lattice QCD for the pressure, $\chi_2^B$, $\chi_2^Q$, $\chi_2^S$ and $T_{pc}$, and with the STAR $C_1/C_2$. Superpartners of 2~GeV or heavier decouple. The three observables that improve with light superpartners do so for reasons unrelated to supersymmetry. This holds for both couplings studied. None of the models describes the STAR $C_4/C_2$ ($\chi^2/N\simeq8$) or the sign of $C_6/C_2$ at 11.5--27~GeV.
\item \emph{Relation to Ref.~\cite{Tawfik:2026susy}.} The differences come from a 2.8\% difference in the effective quark--meson coupling, not from supersymmetry. With $g=6.32$ we recover the endpoint $(146.3,304.1)$~MeV of Ref.~\cite{Tawfik:2026susy} within 2~MeV.
\end{enumerate}

The CEP coordinates of this work are mean-field estimates. Future work should include critical fluctuations and the vacuum term, impose strangeness neutrality and charge conservation, refit the Polyakov-loop potential with adjoint superpartners and treat possible squark condensation at finite density. We expect one conclusion to survive these improvements. Conserved-charge fluctuations at $\bm\mu=0$ probe additional colored dof more sensitively than the CEP location, because they count the thermally active charge carriers directly.

\begin{acknowledgments}
All numerical results and figures were produced with Python code written for this work. We use published data of the STAR Collaboration~\cite{STAR:2021prl,STAR:2021prc,STAR:2023,STAR:2023prl,STAR:2025bes2}, continuum-extrapolated lattice-QCD susceptibilities of the Wuppertal--Budapest Collaboration~\cite{Borsanyi:2012chi} and the lattice-based equation-of-state tables of Ref.~\cite{Alba:2018}. The STAR $C_4/C_2$ and $C_6/C_2$ values were read off Fig.~3(c) of Ref.~\cite{STAR:2025bes2} and Fig.~4 of Ref.~\cite{STAR:2023prl}. The published tables of the collaboration remain the reference values. We thank the authors of Ref.~\cite{Alba:2018} for making their tables publicly available.
\end{acknowledgments}

\medskip\noindent\textbf{Author contributions.} AT conceived and supervised the study, developed the theoretical framework, derived the expressions, interpreted the results and wrote the manuscript. FMR and NMR contributed to data curation, verification and visualization. SOA, AAA, AFE and MN provided software and computing resources and revised the manuscript. All authors read and approved the final manuscript.

\medskip\noindent\textbf{Funding.} This research received no specific grant from any funding agency in the public, commercial or not-for-profit sectors.

\medskip\noindent\textbf{Data Availability Statement.} This manuscript has no associated data or the data will not be deposited. [Authors' comment: The lattice-QCD and experimental data used in this work are openly available in Refs.~\cite{Borsanyi:2012chi,Alba:2018,STAR:2021prl,STAR:2021prc,STAR:2023,STAR:2023prl,STAR:2025bes2}. The model results are available from the authors on reasonable request.]

\medskip\noindent\textbf{Code Availability Statement.} Code/software will be made available on reasonable request. [Authors' comment: The Python code used for all calculations is available from the authors on reasonable request.]

\medskip\noindent\textbf{Conflict of interest.} The authors declare that they have no conflict of interest.

\appendix

\renewcommand{\thefigure}{A\arabic{figure}}
\setcounter{figure}{0}
\setcounter{table}{0}
\renewcommand{\thetable}{A\arabic{table}}

\section{Numerical method}
\label{sec:numerics}

\subsection{Taylor-mode differentiation}
\label{sec:jets}

Finite differences fail at eighth order. For an $n$-th difference with step $\delta$, the truncation error scales as $\delta^2$ and the roundoff error as $\epsilon_{\rm mach}/\delta^n$, where $\epsilon_{\rm mach}$ is the machine precision. For $n=8$ the best relative error is therefore $\epsilon_{\rm mach}^{1/5}\sim10^{-3}$, and it becomes much worse near a transition. Therefore, we carry truncated Taylor series (``jets'') through every operation. A jet of order $N$ is the set $(c_0,\dots,c_N)$ that represents $f(t)=\sum_{n\le N}c_nt^n$. Sums act coefficient by coefficient, and products are convolutions,
\begin{equation}
(fg)_n=\sum_{m=0}^{n}f_m\,g_{n-m}.
\label{eq:jetprod}
\end{equation}
Elementary functions follow from their differential equations. From $e'=f'e$ for $e=\exp f$ and from $f\ell'=f'$ for $\ell=\ln f$,
\begin{eqnarray}
e_0 &=& e^{f_0},\qquad\; e_n=\frac1n\sum_{m=1}^{n}m\,f_m\,e_{n-m},
\label{eq:jetexp} \\
\ell_0 &=& \ln f_0,\qquad \ell_n=\frac{1}{f_0}\Big(f_n-\frac1n\sum_{m=1}^{n-1}m\,\ell_m\,f_{n-m}\Big).
\label{eq:jetlog}
\end{eqnarray}
The cost is ${\mathcal O}(N^2)$ plain evaluations, and the result is exact up to rounding. Integrands are evaluated as jets on the whole quadrature grid at once.

Along a line, Eq.~(\ref{eq:line}), $T$ and $\bm\mu$ become first-order polynomials in $t$, and the order parameters become unknown jets $\bar{\bm x}(t)=\sum_m\bar{\bm x}_mt^m$. We find the $\bar{\bm x}_m$ order by order from Eq.~(\ref{eq:faa}). With $\bar{\bm x}_0,\dots,\bar{\bm x}_{m-1}$ known, the $m$-th coefficient of $\partial\Omega/\partial\bm x$ computed with $\bar{\bm x}_m=0$ is $\bm R^{(m)}/m!$, and
\begin{equation}
\bar{\bm x}_m=-H^{-1}\,\bm R^{(m)}/m! .
\label{eq:xm}
\end{equation}
The Hessian $H$ itself comes from first-order jets, one column at a time. Finally, we evaluate $\Omega$ as an order-$N$ jet and read off $\chi_n=-n!\,\Omega_n/T^4$. By Eq.~(\ref{eq:2n1}), $\lfloor N/2\rfloor$ steps would suffice. We run all $N$ steps as an internal check. For quarks and squarks at fixed order parameters, we also derived closed forms in polylogarithms (Appendix~\ref{app:derivs}). They agree with the jets to $10^{-13}$ through eighth order.

\subsection{Momentum integrals}

The integrals have the form $\int_0^\infty dk\,k^2F(E_k)$ with $E_k=\sqrt{k^2+m^2}$. At low $T$, they are sharp near $k\simeq\mu_f$. We use Gauss--Legendre quadrature with ten nodes per panel of width $1.5\,T$. If the largest flavor potential exceeds $6T$, a panel edge is placed at $k=\mu_{\max}$. The cutoff $k_{\max}=\mu_{\max}+46\,T+50$~MeV leaves a remainder below $e^{-46}\approx10^{-20}$. We find that halving the panels and raising $k_{\max}$ by $20\,T$ changes $\chi^B_{2,\dots,8}$ at $\mu_B=0$ by less than $2\times10^{-8}$. At $T=\mu_B=150$~MeV, the change is below $3\times10^{-11}$ for the PLSM and $2\times10^{-5}$ for BM1, where $\chi^B_8$ suffers from cancellations. Fermi functions use overflow-safe forms. For squarks, $E_k-|\mu_f|>0$ holds in all soft-breaking benchmarks.

\subsection{Gap equations}

We solve Eq.~(\ref{eq:gap}) by damped Newton steps with the exact Hessian. A step is halved until $\sigma_x,\sigma_y>0.5$~MeV, $-0.2<\phi,\bar\phi<1.3$ and the Haar measure is positive. The iteration stops, when every step component is below $10^{-9}$ in units of $(100~{\rm MeV},100~{\rm MeV},1,1)$. This takes three to six iterations from a neighbouring point. Where several solutions exist, we sweep each scan line up and down and keep the branch with lower $\Omega$. A point is defined as metastable if the two branches differ in $\sigma_x$ by more than 1~MeV.

\subsection{Scans}

For every model in Table~\ref{tab:bench}, we ran:
\begin{enumerate}
\item $T$ scans at $\bm\mu=0$ from 50 to 300~MeV (step 1~MeV) and from 300 to 700~MeV (step 5~MeV). This makes 331 points. At each point, $P$, $s$, $c_V$, $c_s^2$, $I$, $\chi^X_n$ where $X=B,Q,S$ and $n\le8$, all second- and fourth-order mixed terms, and $m_{\rm eff}$ are determined.
\item $T$ scans at $\mu_B=100$, 200, 300 and 450~MeV.
\item $81\times81$ grids with $50\le T\le250$~MeV and $0\le\mu_B\le1200$~MeV for LSM, PLSM and BM1. Above 250~MeV, the matter is deconfined and chirally restored for all $\mu_B$ considered.
\item Fine $\mu_B$ scans (steps 0.05--0.5~MeV) at $T=\Tcep+\Delta T$ for Methods I--IV (Sec.~\ref{sec:methods}).
\end{enumerate}
One point with all these observables takes about one second on one core.

\subsection{CEP as a cusp condition}
\label{sec:cuspsolver}

We compute the CEP directly as a cusp of $\Omega$ in order-parameter space. To this end, let $\hat H=D^{-1/2}HD^{-1/2}$ with $D={\rm diag}(|H_{aa}|)$, let $\hat{\bm v}$ be its eigenvector with the smallest $|$eigenvalue$|$, and $\bm v=D^{-1/2}\hat{\bm v}$. The CEP must satisfy:
\begin{eqnarray}
\frac{\partial\Omega}{\partial\bm x}=0,\qquad \det\hat H=0, \qquad
\Omega^{(3)}[\bm v,\bm v,\bm v]\equiv\frac{d^3}{d\epsilon^3}\Omega(\bar{\bm x}+\epsilon\bm v)\Big|_{\epsilon=0}=0 . \label{eq:cusp}
\end{eqnarray}
Here, $n_x=4$ is the number of order parameters. These are $n_x+2$ equations for $(\bar{\bm x},T,\mu_B)$ at $\mu_Q=\mu_S=0$. The first two conditions define the spinodals, and the third picks the point where they meet. Since $\det H=\det H_{PP}\det\mathcal{M}^2$, the condition $\det\hat H=0$ equals $m^2_{\rm eff}=0$ in Eq.~(\ref{eq:schur}), when $H_{PP}$ is regular. We solve Eq.~(\ref{eq:cusp}) with Powell's hybrid method and accept residuals below $10^{-8}$. In practice, the residuals reach $10^{-14}$--$10^{-13}$. Every CEP is then checked. At $\Tcep-1.5$~MeV, up and down sweeps must show hysteresis. At $\Tcep+1.5$~MeV, the up sweep must be continuous.

\subsection{Uncertainties}
\label{sec:uncert}

We separate three sources of uncertainty.
\begin{enumerate}
\item \emph{Numerical}: Below $10^{-3}$~MeV for $(\Tcep,\mucep)$ and $10^{-8}$ for $\chi_n$ away from the transition (Appendix~\ref{app:checks}). 
\item \emph{Method}: The spread of the four CEP methods of Sec.~\ref{sec:methods}.
\item \emph{Parametric}: We vary $T_0$ by $\pm8$~MeV, switch off the meson gas and scan $g$ from 5.8 to 6.6 ($m_l=267$--304~MeV). These ranges show sensitivity, not confidence intervals.
\end{enumerate}
The error of the mean-field approximation itself cannot be estimated inside the model (Sec.~\ref{sec:discussion}).

\section{Parameters and benchmarks}
\label{app:params}

\begin{table}[tbp]
\caption{PLSM parameters (from Ref.~\cite{Tawfik:2026susy}) are compared with the derived vacuum quantities. All dimensionful quantities in MeV.}
\label{tab:params}
\begin{tabular}{lr|lr}
\hline\noalign{\smallskip}
$m^2$ & $2.176\times10^{5}$ & $a_0$ & $3.51$\\
$\lambda_1$ & $-4.435$ & $a_1$ & $-5.703$\\
$\lambda_2$ & $46.507$ & $a_2$ & $3.160$\\
$c$ & $4785.5$ & $b_3$ & $-0.369$\\
$h_x$ & $(120.73)^3$ & $T_0$ & $195.64$\\
$h_y$ & $(336.22)^3$ & $g$ & $6.5$\\
$m_\pi$ & $138.0$ & $m_K$ & $495.6$\\
$m_\eta$ & $547.85$ & $N_c$ & $3$\\
\hline
$\sigma_{x0}$ & $92.087$ & $m_l$ & $299.3$\\
$\sigma_{y0}$ & $94.334$ & $m_s$ & $433.6$\\
$\Omega_0$ & $-2.2036\times10^{9}$ & & \\
\noalign{\smallskip}\hline
\end{tabular}
\end{table}

\begin{table}[tbp]
\caption{Model variants. Masses in GeV, where ``--'' means that the field is absent (decoupled). Sgluons arise only in extensions with Dirac gluinos and are decoupled in all benchmarks. Their effect is studied separately,  Sec.~\ref{sec:cepshift}. All finite benchmark masses lie far below the LHC exclusion limits of about 2~TeV~\cite{ATLAS:2021,CMS:2020,PDG:2024}. The status column states the role of each variant.}
\label{tab:bench}
\begin{tabular}{lcccl}
\hline\noalign{\smallskip}
Label & Polyakov & $m_{\sq}$ & $m_{\gl}$ & status\\
\hline
LSM & no & -- & -- & QCD-like model\\
PLSM & yes & -- & -- & QCD-like model\\
SLSM1 & no & 0.6 & 0.6 & excluded, probe\\
BM1 (SPLSM1) & yes & 0.6 & 0.6 & excluded, probe\\
BM2 (SPLSM2) & yes & 1.0 & 1.0 & excluded, probe\\
HB & yes & 2.0 & 2.3 & decoupling test\\
Exact SUSY & yes & 0 & 0 & unphysical limit\\
$\sq$-only & yes & 0.4--3 & -- & mass scan\\
$\gl$-only & yes & -- & 0.4--3 & mass scan\\
common & yes & 0.4--3 & $=m_{\sq}$ & mass scan\\
$O$-only & yes & -- & -- & $m_O=0.3$--$2$\\
\noalign{\smallskip}\hline
\end{tabular}
\end{table}

Table~\ref{tab:params} lists the parameters of the PLSM used throughout the manuscript, the one taken from Ref.~\cite{Tawfik:2026susy}, and the vacuum quantities that follow from them. Table~\ref{tab:bench} defines the model variants and SUSY benchmarks. The soft trilinear couplings are set to zero, so that the squark mass matrix is diagonal with $M_f^2=m_f^2+m_{\sq}^2$ for both chiralities,  Eq.~(\ref{eq:Msq}). The $D$-term contributions to the squark masses, ${\mathcal O}(m_Z^2)$, are negligible against $m_{\sq}$ in all benchmarks and are dropped. For the exact-SUSY limit, we keep the Polyakov loop but we set the soft masses to zero. This variant is evaluated only at $\bm\mu=0$, because squarks with $M_f=m_f$ condense as soon as $|\mu_f|\ge m_f$, which in the chirally restored phase happens at very small $\mu_B$ (Sec.~\ref{sec:exactsoft}). The mass scans in Sec.~\ref{sec:cepshift} use the masses $3.0$, $2.5$, $2.0$, $1.5$, $1.2$, $1.0$, $0.9$, $0.8$, $0.7$, $0.6$, $0.5$, $0.45$ and $0.4$~GeV. The common and squark-only scans continue to $0.375$, $0.35$, $0.325$ and $0.3$~GeV, and the common scan to $0.275$~GeV. Sgluons are studied at $2.0$, $1.0$, $0.8$ and $0.6$~GeV (and at 0.3~GeV for $g=6.32$, Table~\ref{tab:preprint}) with all other superpartners decoupled.

\section{Gap equations and Mesonic potential}
\label{app:gap}

This appendix gives the explicit form of the stationarity conditions~(\ref{eq:gap}). We use $N_c=3$, the abbreviations $\int_k\equiv\int d^3k/(2\pi)^3$, $E_f=\sqrt{k^2+m_f^2}$ and $\tilde E_f=\sqrt{k^2+M_f^2}$ with $M_f^2=m_f^2+m_{\sq}^2$, and $z_f^\pm$, $w_f^\pm$ as defined below Eqs.~(\ref{eq:Dpm}) and (\ref{eq:Omsq}).


From Eq.~(\ref{eq:Uchi}), we have
\begin{eqnarray}
\frac{\partial U_\chi}{\partial\sigma_x} &=& m^2\sigma_x-h_x-\frac{c}{\sqrt2}\sigma_x\sigma_y +\frac{2\lambda_1+\lambda_2}{2}\sigma_x^3+\lambda_1\sigma_x\sigma_y^2,\label{eq:dUx} \\
\frac{\partial U_\chi}{\partial\sigma_y}&=& m^2\sigma_y-h_y-\frac{c}{2\sqrt2}\sigma_x^2 + \lambda_1\sigma_x^2\sigma_y+(\lambda_1+\lambda_2)\sigma_y^3 .\label{eq:dUy}
\end{eqnarray}
In vacuum, vanishing $\partial U_\chi/\partial\sigma_x$ and $\partial U_\chi/\partial\sigma_y$ determines $(\sigma_{x0},\sigma_{y0})$. We solve these two cubic equations with a Newton method to $10^{-13}$ relative accuracy.

\subsection{Polyakov-dressed distribution functions}

Differentiating $\ln\mathcal{D}^\pm_f$ with respect to the energy and recalling that $\partial z/\partial E=-z/T$ lead to
\begin{eqnarray}
-T\frac{\partial\ln\mathcal{D}^+_f}{\partial E_f}=N_c\,f^+_f,\qquad
f^+_f=\frac{\phi\,z_f^++2\bar\phi\,(z_f^+)^2+(z_f^+)^3}{1+3\phi\,z_f^++3\bar\phi\,(z_f^+)^2+(z_f^+)^3}. \label{eq:fplus}
\end{eqnarray}
The antiquark function $f^{-}_{f}$ follows with $\phi\leftrightarrow\bar\phi$ and $z^+\to z^-$. For $\phi=\bar\phi=1$, $f^\pm$ reduces to the Fermi function $z/(1+z)=1/(e^{(E\mp\mu)/T}+1)$. For $\phi=\bar\phi=0$, it becomes $z^3/(1+z^3)$, a Fermi function for an object of energy $3E$ and chemical potential $3\mu$. The squark analogues are
\begin{equation}
g^+_f=\frac{\phi\,w_f^+-2\bar\phi\,(w_f^+)^2+(w_f^+)^3}{1-3\phi\,w_f^++3\bar\phi\,(w_f^+)^2-(w_f^+)^3},
\label{eq:gplus}
\end{equation}
and $g^-_f$ with $\phi\leftrightarrow\bar\phi$ and $w^+\to w^-$. For $\phi=\bar\phi=1$, $g^\pm=w/(1-w)$, the Bose function.

\subsection{Chiral gap equations}

Using $m_l=g\sigma_x/2$, $m_s=g\sigma_y/\sqrt2$ and $\partial M_f/\partial m_f=m_f/M_f$, the chiral equations read
\begin{eqnarray}
0=\frac{\partial\Omega}{\partial\sigma_x} &=& \frac{\partial U_\chi}{\partial\sigma_x}+\frac g2\sum_{f=u,d}\Big[\rho_f+\tilde\rho_f\Big],\label{eq:gapx}\\
0=\frac{\partial\Omega}{\partial\sigma_y} &=& \frac{\partial U_\chi}{\partial\sigma_y}+\frac{g}{\sqrt2}\Big[\rho_s+\tilde\rho_s\Big],\label{eq:gapy}
\end{eqnarray}
with the thermal scalar densities of quarks and squarks
\begin{eqnarray}
\rho_f=2N_c\int_k\frac{m_f}{E_f}\big(f^+_f+f^-_f\big),\qquad
\tilde\rho_f=2N_c\int_k\frac{m_f}{\tilde E_f}\big(g^+_f+g^-_f\big). \label{eq:rho}
\end{eqnarray}
Both densities are positive and reduce the condensates. The squark term is suppressed relative to the quark term by $e^{-(M_f-m_f)/T}$ and by $m_f/M_f$, but enhanced by Bose statistics. It is the main way squarks shift the chiral transition. Gluinos and sgluons have no Yukawa coupling to $\sigma_{x,y}$ in our setup (Sec.~\ref{sec:exactsoft}) and do not appear in Eqs.~(\ref{eq:gapx}) and (\ref{eq:gapy}). The meson gas uses vacuum masses and does not appear either.

\subsection{Polyakov-loop gap equations}

With $\mathcal{H}(\phi,\bar\phi)=1-6\phi\bar\phi+4(\phi^3+\bar\phi^3)-3(\phi\bar\phi)^2$, we find that
\begin{eqnarray}
0=\frac{\partial\Omega}{\partial\phi} &=& T^4\Big[-\frac{a(T)}{2}\bar\phi+b(T)\frac{-6\bar\phi+12\phi^2-6\phi\bar\phi^2}{\mathcal{H}}\Big]
-6T\sum_f\int_k\Big[\frac{z_f^+}{\mathcal{D}^+_f}+\frac{(z_f^-)^2}{\mathcal{D}^-_f}\Big]\nonumber\\
&+& 6T\sum_f\int_k\Big[-\frac{w_f^+}{\mathcal{B}^+_f}+\frac{(w_f^-)^2}{\mathcal{B}^-_f}\Big] - 8\bar\phi\,\big[P_{\gl}+P_O\big]-\bar\phi\,\Omega_M^{(0)},
\label{eq:gapphi}
\end{eqnarray}
where $\mathcal{B}^+_f=\mathcal{B}(w_f^+;\phi,\bar\phi)$, $\mathcal{B}^-_f=\mathcal{B}(w_f^-;\bar\phi,\phi)$, and $\Omega_M^{(0)}=T\sum_i\int_k\ln(1-e^{-(E_i-\mu_i)/T})$ is the unweighted meson-gas potential. The equation for $\bar\phi$ follows by exchanging $\phi\leftrightarrow\bar\phi$ in the explicit factors and $z^+\leftrightarrow z^-$, $w^+\leftrightarrow w^-$ in the integrands:
\begin{eqnarray}
0=\frac{\partial\Omega}{\partial\bar\phi}&=&T^4\Big[-\frac{a(T)}{2}\phi+b(T)\frac{-6\phi+12\bar\phi^2-6\phi^2\bar\phi}{\mathcal{H}}\Big] -  6T\sum_f\int_k\Big[\frac{(z_f^+)^2}{\mathcal{D}^+_f}+\frac{z_f^-}{\mathcal{D}^-_f}\Big]\nonumber\\
&+&6T\sum_f\int_k\Big[\frac{(w_f^+)^2}{\mathcal{B}^+_f}-\frac{w_f^-}{\mathcal{B}^-_f}\Big] -  8\phi\,\big[P_{\gl}+P_O\big]-\phi\,\Omega_M^{(0)}.\label{eq:gapphib}
\end{eqnarray}
At $\bm\mu=0$, we have $z^+=z^-$ and $w^+=w^-$, so the two gap equations admit the symmetric solution $\phi=\bar\phi$. Turning on a finite baryon chemical potential ($\mu_B>0$) suppresses antiquarks so that the quark term in Eq.~(\ref{eq:gapphib}), which depends linearly on $z^-$, becomes smaller in magnitude than the corresponding term in Eq.~(\ref{eq:gapphi}), i.e., shifting the solution to $\bar\phi>\phi$.

The four signs in front of the squark integrals differ from the quark ones, because $\mathcal{B}$ has alternating signs. In the confined limit $\phi=\bar\phi=0$ and at $\bm\mu=0$ ($w^+=w^-=w$), the squark term in Eq.~(\ref{eq:gapphi}) is $-6T\int_k w(1-w)/(1-w^3)<0$. It has the same sign as the quark term. Squarks, like quarks, pull the Polyakov loop to larger values. This is why squarks lower the deconfinement temperature in Fig.~\ref{fig:orderparams}.

\section{Numerical checks}
\label{app:checks}

This appendix lists the checks behind the numerical results. All were run with the code used in the main text. We start with the closed-form derivatives against Taylor-mode jets.

\subsection{Closed-form derivatives against Taylor-mode jets}

Table~\ref{tab:polylog} compares the closed polylogarithm form of App.~\ref{app:derivs} [Eqs.~(\ref{eq:dnlnD}) and (\ref{eq:chisqclosed})] with Taylor-mode differentiation. The test point is $T=150$~MeV, $\mu_q=60$~MeV, $\phi=0.30$, $\bar\phi=0.36$, with quark and squark mass 120~MeV. The two independent codes agree to machine precision through eighth order.

\begin{table}[tbp]
\caption{Relative difference between the closed polylogarithm form and Taylor-mode jets for the $n$th $\muh$-derivative of the integrated quark and squark terms. Parameters as in the main text.}
\label{tab:polylog}
\begin{tabular}{rcc}
\hline\noalign{\smallskip}
$n$ & quarks & squarks\\
\hline
1 & $5.5\times10^{-16}$ & $<10^{-16}$\\
2 & $2.4\times10^{-16}$ & $4.4\times10^{-16}$\\
3 & $2.5\times10^{-16}$ & $<10^{-16}$\\
4 & $<10^{-16}$ & $2.6\times10^{-16}$\\
5 & $2.1\times10^{-15}$ & $5.1\times10^{-15}$\\
6 & $1.8\times10^{-14}$ & $6.4\times10^{-16}$\\
7 & $<10^{-16}$ & $9.8\times10^{-15}$\\
8 & $4.1\times10^{-14}$ & $2.0\times10^{-15}$\\
\noalign{\smallskip}\hline
\end{tabular}
\end{table}

To define the rule of $(2k+1)$, we emphasize that by Eq.~(\ref{eq:2n1}), $\chi_n$ needs the solution jet only up to order $k=\lfloor n/2\rfloor$. We truncated the jet at $k=0,\dots,4$ and compared $\chi^B_n$, $n\le8$, with the full result at $(T,\mu_B)=(150,120)$~MeV. Table~\ref{tab:2n1} shows the PLSM. BM1 behaves in the same way. For $n\le2k+1$ the deviation is $\lesssim3\times10^{-13}$. For $n\ge2k+2$, it is 10\% or more, as the proof in App.~\ref{app:derivs} requires. The rule halves the cost of $\chi_8$.

\begin{table}[tbp]
\caption{Relative deviation of $\chi^B_n$ computed with the solution jet truncated at order $k$, PLSM at $(T,\mu_B)=(150,120)$~MeV. Entries below $10^{-13}$ are shown as 0.}
\label{tab:2n1}
\begin{tabular}{rcccccccc}
\hline\noalign{\smallskip}
$k$ & $n=1$ & 2 & 3 & 4 & 5 & 6 & 7 & 8\\
\hline
0 & 0 & 0.096 & 0.90 & 0.95 & 1.00 & 1.00 & 1.00 & 1.00\\
1 & 0 & 0 & 0 & 0.85 & 0.98 & 1.00 & 1.00 & 1.00\\
2 & 0 & 0 & 0 & 0 & 0 & 0.83 & 1.20 & 1.07\\
3 & 0 & 0 & 0 & 0 & 0 & 0 & 0 & 0.92\\
4 & 0 & 0 & 0 & 0 & 0 & 0 & 0 & 0\\
\noalign{\smallskip}\hline
\end{tabular}
\end{table}

\subsection{Momentum quadrature}

The momentum integrals use 10-point Gauss--Legendre panels of width $1.5T$ up to $k_F+46T+50$~MeV (Sec.~\ref{sec:numerics}). Halving the panel width and extending the cutoff by $20T$ changes the even susceptibilities $\chi^B_{0,2,\dots,8}$ at $(150,0)$~MeV by at most $4\times10^{-12}$ (PLSM) and $2\times10^{-8}$ (BM1), and all $\chi^B_n$ at $(150,150)$~MeV by at most $3\times10^{-11}$ (PLSM) and $2\times10^{-5}$ (BM1, $\chi^B_6$). At $(100,400)$~MeV, where the Fermi surface is sharp, the changes are below $10^{-13}$. The CEP coordinates of the PLSM and BM1 change by less than $10^{-3}$~MeV. BM1 is more sensitive at high order because the squark distributions peak more strongly at small momenta.

\subsection{Hysteresis below CEP}

For each CEP, we checked that the transition below it is first order. At $T=\Tcep-1.5$~MeV, we swept $\mu_B$ from $\mucep-60$ to $\mucep+80$~MeV up and down in 1~MeV steps and recorded the largest difference in $\sigma_x$. All benchmarks of Tab.~\ref{tab:cep} with masses of 0.4~GeV and above, and the decoupled limits, show differences of 11.4--17.6~MeV. The endpoints below 0.4~GeV were located with the cusp solver only. Two cases showed no difference at $\Tcep-1.5$~MeV, because the hysteresis region is narrower than the 1~MeV step there. For the PLSM with $g=6.00$, $\Tcep-3$~MeV gives 16.6~MeV. For gluinos at 0.4~GeV the test was inconclusive, and we excluded this mass from Fig.~\ref{fig:cepmass}.

\subsection{Dependence on  Yukawa coupling}

The CEPs displayed in Fig.~\ref{fig:cepg} are summarized in Tab.~\ref{tab:gscan}. Each endpoint was obtained by initializing the cusp solver with the solution corresponding to the neighboring value of $g$, thereby facilitating the numerical tracking of the CEP as the coupling parameter varies. All computed solutions have residuals smaller than $10^{-12}$, supporting the numerical consistency and accuracy of the reported endpoints.

\begin{table}[tbp]
\caption{CEP of the PLSM and of BM1 as a function of the Yukawa coupling $g$. All other parameters fixed. ``--'' means no CEP at $\mu_B>0$, i.e., crossover everywhere.}
\label{tab:gscan}
\begin{tabular}{lcccc}
\hline\noalign{\smallskip}
 & \multicolumn{2}{c}{PLSM} & \multicolumn{2}{c}{BM1}\\
$g$ & $\Tcep$ & $\mucep$ & $\Tcep$ & $\mucep$\\
\hline
5.80 & 116.82 & 547.7 & 114.36 & 545.3\\
5.90 & 122.75 & 507.8 & 119.62 & 506.3\\
6.00 & 128.32 & 465.8 & 124.48 & 465.8\\
6.10 & 133.58 & 420.9 & 129.00 & 423.2\\
6.20 & 138.57 & 372.2 & 133.22 & 377.8\\
6.30 & 143.30 & 318.0 & 137.16 & 328.4\\
6.40 & 147.78 & 254.9 & 140.86 & 272.9\\
6.50 & 152.03 & 173.8 & 144.33 & 206.4\\
6.56 & 154.47 & 100.3 & 146.31 & 155.5\\
6.58 & 155.27 & 58.8 & 146.96 & 134.7\\
6.60 & -- & -- & 147.59 & 110.4\\
6.64 & -- & -- & 148.84 & 20.6\\
6.66 & -- & -- & -- & --\\
\noalign{\smallskip}\hline
\end{tabular}
\end{table}

\section{High-order derivatives in closed form}
\label{app:derivs}

\subsection{Explicit derivatives of the quark sector}

At fixed order parameters, the quark sector can be differentiated in $\muh$ to any order in closed form. The SU(3) color trace makes $\mathcal{D}^+_f(z)$ a cubic in $z$ with $\mathcal{D}^+_f(0)=1$. It factorizes over its three (generally complex) roots $\zeta_j$:
\begin{eqnarray}
\mathcal{D}^+_f(z)=\prod_{j=1}^{3}\Big(1-\frac{z}{\zeta_j}\Big),\qquad
\mathcal{D}^+_f(\zeta_j)=\zeta_j^3+3\bar\phi\,\zeta_j^2+3\phi\,\zeta_j+1=0 . \label{eq:Droots}
\end{eqnarray}
The roots $\bar\zeta_j$ of $\mathcal{D}^-$ follow with $\phi\leftrightarrow\bar\phi$. With $z^+=e^{\muh_f}e^{-E/T}$, one has $\partial z^+/\partial\muh_f=z^+$. Repeated application of $y\,d{\rm Li}_s(y)/dy={\rm Li}_{s-1}(y)$, starting from $\ln(1-y)=-{\rm Li}_1(y)$, gives
\begin{eqnarray}
\frac{\partial^n}{\partial\muh_f^{\,n}}\ln\mathcal{D}^+_f=-\sum_{j=1}^{3}{\rm Li}_{1-n}\Big(\frac{z_f^+}{\zeta_j}\Big),\qquad
n \ge 1. 
\label{eq:dnlnD}
\end{eqnarray}
For the antiquark term, $\partial z^-/\partial\muh_f=-z^-$ produces an extra factor $(-1)^n$. The explicit contribution of flavor $f$ to the susceptibilities therefore reads
\begin{equation}
\frac{\partial^n}{\partial\muh_f^{\,n}}\frac{P_q}{T^4}\bigg|_{\bm x}=-\frac{2}{T^3}\int_k\sum_{j=1}^3\Big[{\rm Li}_{1-n}\Big(\frac{z_f^+}{\zeta_j}\Big)
+(-1)^n{\rm Li}_{1-n}\Big(\frac{z_f^-}{\bar\zeta_j}\Big)\Big].
\label{eq:chiqclosed}
\end{equation}
For $n\ge1$, the polylogarithms of nonpositive order are rational functions,
\begin{eqnarray}
{\rm Li}_{-m}(y)=\frac{y\,A_m(y)}{(1-y)^{m+1}}, \qquad
A_m(y)=\sum_{k=0}^{m-1}\Big\langle{m\atop k}\Big\rangle y^k,\qquad
A_0=1 \label{eq:Limin}
\end{eqnarray}
with the Eulerian numbers
\begin{equation}
\Big\langle{m\atop k}\Big\rangle=\sum_{j=0}^{k+1}(-1)^j\binom{m+1}{j}(k+1-j)^m .
\label{eq:Euler}
\end{equation}
The first few are $A_1=1$, $A_2=1+y$, $A_3=1+4y+y^2$, $A_4=1+11y+11y^2+y^3$, $A_5=1+26y+66y^2+26y^3+y^4$, $A_6=1+57y+302y^2+302y^3+57y^4+y^5$ and $A_7=1+120y+1191y^2+2416y^3+1191y^4+120y^5+y^6$. Thus, Eq.~(\ref{eq:chiqclosed})  expresses $\chi_n$ at fixed order parameters as a one-dimensional integral of a rational function of $e^{-E/T}$, $\phi$ and $\bar\phi$.

Two limits check Eq.~(\ref{eq:chiqclosed}). For $\phi=\bar\phi=1$, the cubic is $(z+1)^3$, so $\zeta_j=-1$ for all $j$, and
\begin{eqnarray}
\frac{\partial^n\ln\mathcal{D}^+}{\partial\muh^n}=-3\,{\rm Li}_{1-n}(-z),\qquad
-{\rm Li}_0(-z)=\frac{z}{1+z}=n_F(E-\mu) \label{eq:limitfree}
\end{eqnarray}
which is $N_c$ times the derivative of the free Fermi gas. For $\phi=\bar\phi=0$, the roots are the cube roots of $-1$, $\zeta_j=-e^{2\pi ij/3}$, and the sum over $j$ projects the series $\sum_k(-1)^{k+1}z^k/k$ onto powers $z^{3k}$:
\begin{equation}
\sum_{j=1}^3{\rm Li}_{s}\big(-z\,e^{-2\pi ij/3}\big)=3^{1-s}\,{\rm Li}_s(-z^3) .
\label{eq:limitconf}
\end{equation}
Each $\muh_f$-derivative of $-3^{1-s}\mathrm{Li}_s(-z^3)$ produces a factor $3$. Since $\muh_f=\muh_B/3$, the baryon-number derivatives of the confined quark gas are exactly those of a Fermi gas of baryon-number-one objects with energy $3E$. This is the statistical-confinement mechanism quoted in Sec.~\ref{sec:susc}.

\subsection{Squarks}

For squarks, $\mathcal{B}^+_f(w)=\prod_j(1-w/\omega_j)$ with $\omega_j$ being the roots of $1-3\phi\omega+3\bar\phi\omega^2-\omega^3=0$. The overall sign of $\Omega_{\sq}$ is opposite to that of $\Omega_q$. Hence
\begin{equation}
\frac{\partial^n}{\partial\muh_f^{\,n}}\frac{P_{\sq}}{T^4}\bigg|_{\bm x}=+\frac{2}{T^3}\int_k\sum_{j=1}^3\Big[{\rm Li}_{1-n}\Big(\frac{w_f^+}{\omega_j}\Big) 
+(-1)^n{\rm Li}_{1-n}\Big(\frac{w_f^-}{\bar\omega_j}\Big)\Big].
\label{eq:chisqclosed}
\end{equation}
For $\phi=\bar\phi=1$, $\omega_j=1$, and ${\rm Li}_0(w)=w/(1-w)$ is the Bose function. The rational form Eq.~(\ref{eq:Limin}) has a pole of order $m+1$, at $y=1$. For squarks, this pole is reached when $w^+/\omega_j=1$. For a real positive root, this happens at $\phi=\bar\phi=1$ when $\tilde E_f=\mu_f$, which is the onset of Bose condensation. This is where the infrared behavior of exact SUSY comes from. For $M_f\to0$ at $\mu=0$, the pole moves to $k=0$, with $1-w\simeq k/T$. Then, the integrand of ${\rm Li}_{-m}$ behaves as $k^2/k^{m+1}$, which is integrable only for $m\le1$. Since $\chi_n$ involves ${\rm Li}_{1-n}$, i.e., $m=n-1$, only $\chi_2$ stays finite. $\chi_4$ and higher diverge (Sec.~\ref{sec:susc}).

Equations~(\ref{eq:chiqclosed}) and (\ref{eq:chisqclosed}) were coded independently of the Taylor-mode program and found to agree with it to $10^{-13}$ relative accuracy or better for $n=1,\dots,8$ (Table~\ref{tab:polylog} in Appendix~\ref{app:checks}).

\subsection{The $(2k+1)$ theorem}

Let $\bar{\bm x}(y)$ be the exact stationary point and $\tilde{\bm x}(y)=\bar{\bm x}(y)+\bm\delta(y)$ an approximation with $\bm\delta(y)=O(y^{k+1})$, e.g., the Taylor polynomial of $\bar{\bm x}$ truncated after order $k$. Expanding $\Omega$ around $\bar{\bm x}$,
\begin{equation}
\Omega(\tilde{\bm x}(y),y)=\Omega(\bar{\bm x}(y),y)+\underbrace{\Omega_{,a}(\bar{\bm x},y)}_{=0}\delta_a+\frac12\Omega_{,ab}\,\delta_a\delta_b+O(\delta^3)
=\Omega(\bar{\bm x}(y),y)+O\big(y^{2k+2}\big).
\label{eq:2n1proof}
\end{equation}
Hence, the Taylor coefficients of $P(y)$ through order $2k+1$ are reproduced exactly by $\tilde{\bm x}$, which proves Eq.~(\ref{eq:2n1}). The same argument underlies the variational principle of the Hartree approximation and Wigner's $(2n+1)$ rule for Rayleigh--Schr\"odinger perturbation theory.

\bibliographystyle{unsrtnat}
\bibliography{2026-31-31-LSM-PLSM-Susy-FluctuationsCEP-Refs}

@article{Tawfik:2012si,
    author = "Tawfik, A.",
    title = "{On the Higher Moments of Particle Multiplicity, Chemical Freeze-Out and QCD Critical Endpoint}",
    eprint = "1205.1761",
    archivePrefix = "arXiv",
    primaryClass = "hep-ph",
    reportNumber = "ECTP-2012-01",
    doi = "10.1155/2013/574871",
    journal = "Adv. High Energy Phys.",
    volume = "2013",
    pages = "574871",
    year = "2013"
}

@article{Tawfik:2014uka,
    author = "Tawfik, A. and Magdy, N. and Diab, A.",
    title = "{Polyakov linear SU(3) $\sigma$ model: Features of higher-order moments in a dense and thermal hadronic medium}",
    eprint = "1405.0577",
    archivePrefix = "arXiv",
    primaryClass = "hep-ph",
    reportNumber = "ECTP-2013-15, WLCAPP-2013-12",
    doi = "10.1103/PhysRevC.89.055210",
    journal = "Phys. Rev. C",
    volume = "89",
    number = "5",
    pages = "055210",
    year = "2014"
}

@article{Tawfik:2014bna,
    author = "Tawfik, Abdel Nasser and Magdy, Niseem",
    title = "{Thermodynamics and higher order moments in SU(3) linear $\sigma$-model with gluonic quasi-particles}",
    eprint = "1411.1871",
    archivePrefix = "arXiv",
    primaryClass = "hep-ph",
    reportNumber = "ECTP-2013-20-WLCAPP-2013-17",
    doi = "10.1088/0954-3899/42/1/015004",
    journal = "J. Phys. G",
    volume = "42",
    number = "1",
    pages = "015004",
    year = "2015"
}

@article{Tawfik:2015tga,
    author = "Tawfik, Abdel Nasser and Magdy, Niseem",
    title = "{SU(3) Polyakov linear-{\ensuremath{\sigma}} model in magnetic fields: Thermodynamics, higher-order moments, chiral phase structure, and meson masses}",
    eprint = "1501.01124",
    archivePrefix = "arXiv",
    primaryClass = "hep-ph",
    reportNumber = "ECTP-2014-06, WLCAPP-2014-06",
    doi = "10.1103/PhysRevC.91.015206",
    journal = "Phys. Rev. C",
    volume = "91",
    pages = "015206",
    year = "2015"
}

@article{Tawfik:2014hwa,
    author = "Tawfik, Abdel Nasser and Magdy, Niseem",
    title = "{SU(3) Polyakov linear-$\sigma$ model in an external magnetic field}",
    eprint = "1406.7488",
    archivePrefix = "arXiv",
    primaryClass = "hep-ph",
    reportNumber = "ECTP-2014-02, WLCAPP-2014-02",
    doi = "10.1103/PhysRevC.90.015204",
    journal = "Phys. Rev. C",
    volume = "90",
    number = "1",
    pages = "015204",
    year = "2014"
}

@article{Tawfik:2019tkp,
    author = "Tawfik, Abdel Nasser and Diab, Abdel Magied and Ghoneim, M. T. and Anwer, H.",
    title = "{SU(3) Polyakov Linear-Sigma Model With Finite Isospin Asymmetry: QCD Phase Diagram}",
    eprint = "1904.09890",
    archivePrefix = "arXiv",
    primaryClass = "hep-ph",
    reportNumber = "ECTP-2019-03-03 and WLCAPP-2019-03-03",
    doi = "10.1142/S0217751X19501999",
    journal = "Int. J. Mod. Phys. A",
    volume = "34",
    number = "31",
    pages = "1950199",
    year = "2019"
}

@article{Tawfik:2026susy,
  author = {Tawfik, Abdel Nasser and Allehabi, Saleh O. and Rfeek, Fatima M. and Rfeek, Nourhan M. and Alshehri, Azzah A. and El-Sherif, Ashraf F. and Nasar, Mahmoud},
  title = {Expanding the {Polyakov} Linear-Sigma Model through Supersymmetric Degrees of Freedom: Incorporation of Squarks and Sgluons and Their Thermodynamic, Chiral, and Deconfinement Signatures},
  journal = {arXiv e-prints},
  eprint = {2611.38095}, archivePrefix = {arXiv}, primaryClass = {hep-ph}, year = {2026}}

@article{GellMann:1960,
  author = {Gell-Mann, M. and L\'evy, M.},
  title = {The axial vector current in beta decay},
  journal = {Nuovo Cim.}, volume = {16}, pages = {705}, year = {1960},
  doi = {https://doi.org/10.1007/BF02859738}}

@article{Nambu:1961,
  author = {Nambu, Y. and Jona-Lasinio, G.},
  title = {Dynamical Model of Elementary Particles Based on an Analogy with Superconductivity. {I}},
  journal = {Phys. Rev.}, volume = {122}, pages = {345}, year = {1961},
  doi = {https://doi.org/10.1103/PhysRev.122.345}}

@article{tHooft:1976,
  author = {'t Hooft, G.},
  title = {Computation of the quantum effects due to a four-dimensional pseudoparticle},
  journal = {Phys. Rev. D}, volume = {14}, pages = {3432}, year = {1976},
  doi = {https://doi.org/10.1103/PhysRevD.14.3432}}

@article{Polyakov:1978,
  author = {Polyakov, A. M.},
  title = {Thermal properties of gauge fields and quark liberation},
  journal = {Phys. Lett. B}, volume = {72}, pages = {477}, year = {1978},
  doi = {https://doi.org/10.1016/0370-2693(78)90737-2}}

@article{Lenaghan:2000,
  author = {Lenaghan, J. T. and Rischke, D. H. and Schaffner-Bielich, J.},
  title = {Chiral symmetry restoration at nonzero temperature in the {SU(3)}$_r\times${SU(3)}$_l$ linear sigma model},
  journal = {Phys. Rev. D}, volume = {62}, pages = {085008}, year = {2000},
  doi = {https://doi.org/10.1103/PhysRevD.62.085008}}

@article{Pisarski:2000,
  author = {Pisarski, R. D.},
  title = {Quark-gluon plasma as a condensate of {Z(3)} {Wilson} lines},
  journal = {Phys. Rev. D}, volume = {62}, pages = {111501}, year = {2000},
  eprint = {hep-ph/0006205}, archivePrefix = {arXiv},
  doi = {https://doi.org/10.1103/PhysRevD.62.111501}}

@article{Fukushima:2004,
  author = {Fukushima, K.},
  title = {Chiral effective model with the {Polyakov} loop},
  journal = {Phys. Lett. B}, volume = {591}, pages = {277}, year = {2004},
  eprint = {hep-ph/0310121}, archivePrefix = {arXiv},
  doi = {https://doi.org/10.1016/j.physletb.2004.04.027}}

@article{Mocsy:2004,
  author = {M\'ocsy, A. and Sannino, F. and Tuominen, K.},
  title = {Confinement versus chiral symmetry},
  journal = {Phys. Rev. Lett.}, volume = {92}, pages = {182302}, year = {2004},
  eprint = {hep-ph/0308135}, archivePrefix = {arXiv},
  doi = {https://doi.org/10.1103/PhysRevLett.92.182302}}

@article{Ratti:2006,
  author = {Ratti, C. and Thaler, M. A. and Weise, W.},
  title = {Phases of {QCD}: Lattice thermodynamics and a field theoretical model},
  journal = {Phys. Rev. D}, volume = {73}, pages = {014019}, year = {2006},
  doi = {https://doi.org/10.1103/PhysRevD.73.014019}}

@article{Roessner:2007,
  author = {R\"o{\ss}ner, S. and Ratti, C. and Weise, W.},
  title = {{Polyakov} loop, diquarks, and the two-flavor phase diagram},
  journal = {Phys. Rev. D}, volume = {75}, pages = {034007}, year = {2007},
  doi = {https://doi.org/10.1103/PhysRevD.75.034007}}

@article{Schaefer:2007pqm,
  author = {Schaefer, B.-J. and Pawlowski, J. M. and Wambach, J.},
  title = {Phase structure of the {Polyakov}-quark-meson model},
  journal = {Phys. Rev. D}, volume = {76}, pages = {074023}, year = {2007},
  doi = {https://doi.org/10.1103/PhysRevD.76.074023}}

@article{Schaefer:2009,
  author = {Schaefer, B.-J. and Wagner, M.},
  title = {Three-flavor chiral phase structure in hot and dense {QCD} matter},
  journal = {Phys. Rev. D}, volume = {79}, pages = {014018}, year = {2009},
  doi = {https://doi.org/10.1103/PhysRevD.79.014018}}

@article{Schaefer:2010,
  author = {Schaefer, B.-J. and Wagner, M. and Wambach, J.},
  title = {Thermodynamics of (2+1)-flavor {QCD}: Confronting models with lattice studies},
  journal = {Phys. Rev. D}, volume = {81}, pages = {074013}, year = {2010},
  eprint = {0910.5628}, archivePrefix = {arXiv},
  doi = {https://doi.org/10.1103/PhysRevD.81.074013}}

@article{Skokov:2010vac,
  author = {Skokov, V. and Friman, B. and Nakano, E. and Redlich, K. and Schaefer, B.-J.},
  title = {Vacuum fluctuations and the thermodynamics of chiral models},
  journal = {Phys. Rev. D}, volume = {82}, pages = {034029}, year = {2010},
  doi = {https://doi.org/10.1103/PhysRevD.82.034029}}

@article{Skokov:2011,
  author = {Skokov, V. and Friman, B. and Redlich, K.},
  title = {Quark number fluctuations in the {Polyakov} loop-extended quark-meson model at finite baryon density},
  journal = {Phys. Rev. C}, volume = {83}, pages = {054904}, year = {2011},
  doi = {https://doi.org/10.1103/PhysRevC.83.054904}}

@article{Schaefer:2012,
  author = {Schaefer, B.-J. and Wagner, M.},
  title = {{QCD} critical region and higher moments for three-flavor models},
  journal = {Phys. Rev. D}, volume = {85}, pages = {034027}, year = {2012},
  doi = {https://doi.org/10.1103/PhysRevD.85.034027}}

@article{Tawfik:2014,
  author = {Tawfik, A. and Magdy, N. and Diab, A.},
  title = {{Polyakov} linear {SU(3)} $\sigma$ model: Features of higher-order moments in a dense and thermal hadronic medium},
  journal = {Phys. Rev. C}, volume = {89}, pages = {055210}, year = {2014},
  doi = {https://doi.org/10.1103/PhysRevC.89.055210}}

@article{Tawfik:2015,
  author = {Tawfik, A. N. and Diab, A. M.},
  title = {{Polyakov} {SU(3)} extended linear-$\sigma$ model: Sixteen mesonic states in chiral phase structure},
  journal = {Phys. Rev. C}, volume = {91}, pages = {015204}, year = {2015},
  doi = {https://doi.org/10.1103/PhysRevC.91.015204}}

@article{FukushimaHatsuda:2011,
  author = {Fukushima, K. and Hatsuda, T.},
  title = {The phase diagram of dense {QCD}},
  journal = {Rept. Prog. Phys.}, volume = {74}, pages = {014001}, year = {2011},
  eprint = {1005.4814}, archivePrefix = {arXiv},
  doi = {https://doi.org/10.1088/0034-4885/74/1/014001}}

@article{BraunMunzinger:2009,
  author = {Braun-Munzinger, P. and Wambach, J.},
  title = {Colloquium: Phase diagram of strongly interacting matter},
  journal = {Rev. Mod. Phys.}, volume = {81}, pages = {1031}, year = {2009},
  doi = {https://doi.org/10.1103/RevModPhys.81.1031}}

@article{Fu:2020,
  author = {Fu, W.-j. and Pawlowski, J. M. and Rennecke, F.},
  title = {{QCD} phase structure at finite temperature and density},
  journal = {Phys. Rev. D}, volume = {101}, pages = {054032}, year = {2020},
  doi = {https://doi.org/10.1103/PhysRevD.101.054032}}

@article{Isserstedt:2019,
  author = {Isserstedt, P. and Buballa, M. and Fischer, C. S. and Gunkel, P. J.},
  title = {Baryon number fluctuations in the {QCD} phase diagram from {Dyson-Schwinger} equations},
  journal = {Phys. Rev. D}, volume = {100}, pages = {074011}, year = {2019},
  eprint = {1906.11644}, archivePrefix = {arXiv},
  doi = {https://doi.org/10.1103/PhysRevD.100.074011}}

@article{Gunkel:2021,
  author = {Gunkel, P. J. and Fischer, C. S.},
  title = {Locating the critical endpoint of {QCD}: Mesonic backcoupling effects},
  journal = {Phys. Rev. D}, volume = {104}, pages = {054022}, year = {2021},
  doi = {https://doi.org/10.1103/PhysRevD.104.054022}}

@article{Hippert:2024,
  author = {Hippert, M. and Grefa, J. and Manning, T. A. and Noronha, J. and Noronha-Hostler, J. and Portillo Vazquez, I. and Ratti, C. and Rougemont, R. and Trujillo, M.},
  title = {Bayesian location of the {QCD} critical point from a holographic perspective},
  journal = {Phys. Rev. D}, volume = {110}, pages = {094006}, year = {2024},
  doi = {https://doi.org/10.1103/PhysRevD.110.094006}}

@article{Clarke:2025,
  author = {Clarke, D. A. and Dimopoulos, P. and Di Renzo, F. and Goswami, J. and Schmidt, C. and Singh, S. and Zambello, K.},
  title = {Searching for the {QCD} critical end point using multipoint {Pad\'e} approximations},
  journal = {Phys. Rev. D}, volume = {112}, pages = {L091504}, year = {2025},
  doi = {https://doi.org/10.1103/y6kg-ry8x}}

@article{Aoki:2006,
  author = {Aoki, Y. and Endrodi, G. and Fodor, Z. and Katz, S. D. and Szabo, K. K.},
  title = {The order of the quantum chromodynamics transition predicted by the standard model of particle physics},
  journal = {Nature}, volume = {443}, pages = {675}, year = {2006},
  doi = {https://doi.org/10.1038/nature05120}}

@article{FodorKatz:2004,
  author = {Fodor, Z. and Katz, S. D.},
  title = {Critical point of {QCD} at finite {$T$} and $\mu$, lattice results for physical quark masses},
  journal = {JHEP}, volume = {04}, pages = {050}, year = {2004},
  eprint = {hep-lat/0402006}, archivePrefix = {arXiv},
  doi = {https://doi.org/10.1088/1126-6708/2004/04/050}}

@article{Borsanyi:2012chi,
  author = {Borsanyi, S. and Fodor, Z. and Katz, S. D. and Krieg, S. and Ratti, C. and Szabo, K.},
  title = {Fluctuations of conserved charges at finite temperature from lattice {QCD}},
  journal = {JHEP}, volume = {01}, pages = {138}, year = {2012},
  eprint = {1112.4416}, archivePrefix = {arXiv},
  doi = {https://doi.org/10.1007/JHEP01(2012)138}}

@article{Bazavov:2012fo,
  author = {Bazavov, A. and others},
  collaboration = {HotQCD},
  title = {Freeze-Out Conditions in Heavy Ion Collisions from {QCD} Thermodynamics},
  journal = {Phys. Rev. Lett.}, volume = {109}, pages = {192302}, year = {2012},
  doi = {https://doi.org/10.1103/PhysRevLett.109.192302}}

@article{Bazavov:2012fl,
  author = {Bazavov, A. and others},
  collaboration = {HotQCD},
  title = {Fluctuations and correlations of net baryon number, electric charge, and strangeness: A comparison of lattice {QCD} results with the hadron resonance gas model},
  journal = {Phys. Rev. D}, volume = {86}, pages = {034509}, year = {2012},
  doi = {https://doi.org/10.1103/PhysRevD.86.034509}}

@article{Borsanyi:2014eos,
  author = {Borsanyi, S. and Fodor, Z. and Hoelbling, C. and Katz, S. D. and Krieg, S. and Szabo, K. K.},
  title = {Full result for the {QCD} equation of state with 2+1 flavors},
  journal = {Phys. Lett. B}, volume = {730}, pages = {99}, year = {2014},
  eprint = {1309.5258}, archivePrefix = {arXiv},
  doi = {https://doi.org/10.1016/j.physletb.2014.01.007}}

@article{Bazavov:2014eos,
  author = {Bazavov, A. and others},
  collaboration = {HotQCD},
  title = {Equation of state in (2+1)-flavor {QCD}},
  journal = {Phys. Rev. D}, volume = {90}, pages = {094503}, year = {2014},
  doi = {https://doi.org/10.1103/PhysRevD.90.094503}}

@article{Borsanyi:2014fo,
  author = {Borsanyi, S. and Fodor, Z. and Katz, S. D. and Krieg, S. and Ratti, C. and Szabo, K. K.},
  title = {Freeze-out parameters from electric charge and baryon number fluctuations: Is there consistency?},
  journal = {Phys. Rev. Lett.}, volume = {113}, pages = {052301}, year = {2014},
  doi = {https://doi.org/10.1103/PhysRevLett.113.052301}}

@article{Bazavov:2017eos,
  author = {Bazavov, A. and others},
  collaboration = {HotQCD},
  title = {{QCD} equation of state to $\mathcal{O}(\mu_B^6)$ from lattice {QCD}},
  journal = {Phys. Rev. D}, volume = {95}, pages = {054504}, year = {2017},
  doi = {https://doi.org/10.1103/PhysRevD.95.054504}}

@article{Borsanyi:2018,
  author = {Borsanyi, S. and Fodor, Z. and Guenther, J. N. and Katz, S. K. and Szabo, K. K. and Pasztor, A. and Portillo, I. and Ratti, C.},
  title = {Higher order fluctuations and correlations of conserved charges from lattice {QCD}},
  journal = {JHEP}, volume = {10}, pages = {205}, year = {2018},
  eprint = {1805.04445}, archivePrefix = {arXiv},
  doi = {https://doi.org/10.1007/JHEP10(2018)205}}

@article{Bazavov:2019tc,
  author = {Bazavov, A. and others},
  collaboration = {HotQCD},
  title = {Chiral crossover in {QCD} at zero and non-zero chemical potentials},
  journal = {Phys. Lett. B}, volume = {795}, pages = {15}, year = {2019},
  eprint = {1812.08235}, archivePrefix = {arXiv},
  doi = {https://doi.org/10.1016/j.physletb.2019.05.013}}

@article{Bazavov:2020,
  author = {Bazavov, A. and others},
  collaboration = {HotQCD},
  title = {Skewness, kurtosis, and the fifth and sixth order cumulants of net baryon-number distributions from lattice {QCD} confront high-statistics {STAR} data},
  journal = {Phys. Rev. D}, volume = {101}, pages = {074502}, year = {2020},
  doi = {https://doi.org/10.1103/PhysRevD.101.074502}}

@article{Borsanyi:2020tc,
  author = {Borsanyi, S. and Fodor, Z. and Guenther, J. N. and Kara, R. and Katz, S. D. and Parotto, P. and Pasztor, A. and Ratti, C. and Szabo, K. K.},
  title = {{QCD} crossover at finite chemical potential from lattice simulations},
  journal = {Phys. Rev. Lett.}, volume = {125}, pages = {052001}, year = {2020},
  eprint = {2002.02821}, archivePrefix = {arXiv},
  doi = {https://doi.org/10.1103/PhysRevLett.125.052001}}

@article{Bollweg:2021,
  author = {Bollweg, D. and Goswami, J. and Kaczmarek, O. and Karsch, F. and Mukherjee, S. and Petreczky, P. and Schmidt, C. and Scior, P.},
  collaboration = {HotQCD},
  title = {Second order cumulants of conserved charge fluctuations revisited: Vanishing chemical potentials},
  journal = {Phys. Rev. D}, volume = {104}, pages = {074512}, year = {2021},
  doi = {https://doi.org/10.1103/PhysRevD.104.074512}}

@article{Karsch:2003a,
  author = {Karsch, F. and Redlich, K. and Tawfik, A.},
  title = {Hadron resonance mass spectrum and lattice {QCD} thermodynamics},
  journal = {Eur. Phys. J. C}, volume = {29}, pages = {549}, year = {2003},
  doi = {https://doi.org/10.1140/epjc/s2003-01228-y}}

@article{Karsch:2003b,
  author = {Karsch, F. and Redlich, K. and Tawfik, A.},
  title = {Thermodynamics at non-zero baryon number density: A comparison of lattice and hadron resonance gas model calculations},
  journal = {Phys. Lett. B}, volume = {571}, pages = {67}, year = {2003},
  eprint = {hep-ph/0306208}, archivePrefix = {arXiv},
  doi = {https://doi.org/10.1016/j.physletb.2003.08.001}}

@article{Ejiri:2006,
  author = {Ejiri, S. and Karsch, F. and Redlich, K.},
  title = {Hadronic fluctuations at the {QCD} phase transition},
  journal = {Phys. Lett. B}, volume = {633}, pages = {275}, year = {2006},
  eprint = {hep-ph/0509051}, archivePrefix = {arXiv},
  doi = {https://doi.org/10.1016/j.physletb.2005.11.083}}

@article{Karsch:2011,
  author = {Karsch, F. and Redlich, K.},
  title = {Probing freeze-out conditions in heavy ion collisions with moments of charge fluctuations},
  journal = {Phys. Lett. B}, volume = {695}, pages = {136}, year = {2011},
  eprint = {1007.2581}, archivePrefix = {arXiv},
  doi = {https://doi.org/10.1016/j.physletb.2010.10.046}}

@article{Alba:2018,
  author = {Alba, P. and others},
  title = {Effect of the {QCD} equation of state and strange hadronic resonances on multiparticle correlations in heavy ion collisions},
  journal = {Phys. Rev. C}, volume = {98}, pages = {034909}, year = {2018},
  doi = {https://doi.org/10.1103/PhysRevC.98.034909}}

@article{Parotto:2020,
  author = {Parotto, P. and Bluhm, M. and Mroczek, D. and Nahrgang, M. and Noronha-Hostler, J. and Rajagopal, K. and Ratti, C. and Sch\"afer, T. and Stephanov, M.},
  title = {{QCD} equation of state matched to lattice data and exhibiting a critical point singularity},
  journal = {Phys. Rev. C}, volume = {101}, pages = {034901}, year = {2020},
  eprint = {1805.05249}, archivePrefix = {arXiv},
  doi = {https://doi.org/10.1103/PhysRevC.101.034901}}

@article{Cleymans:2006,
  author = {Cleymans, J. and Oeschler, H. and Redlich, K. and Wheaton, S.},
  title = {Comparison of chemical freeze-out criteria in heavy-ion collisions},
  journal = {Phys. Rev. C}, volume = {73}, pages = {034905}, year = {2006},
  eprint = {hep-ph/0511094}, archivePrefix = {arXiv},
  doi = {https://doi.org/10.1103/PhysRevC.73.034905}}

@article{Andronic:2018,
  author = {Andronic, A. and Braun-Munzinger, P. and Redlich, K. and Stachel, J.},
  title = {Decoding the phase structure of {QCD} via particle production at high energy},
  journal = {Nature}, volume = {561}, pages = {321}, year = {2018},
  doi = {https://doi.org/10.1038/s41586-018-0491-6}}

@article{Stephanov:1998,
  author = {Stephanov, M. and Rajagopal, K. and Shuryak, E.},
  title = {Signatures of the tricritical point in {QCD}},
  journal = {Phys. Rev. Lett.}, volume = {81}, pages = {4816}, year = {1998},
  doi = {https://doi.org/10.1103/PhysRevLett.81.4816}}

@article{Stephanov:1999,
  author = {Stephanov, M. and Rajagopal, K. and Shuryak, E.},
  title = {Event-by-event fluctuations in heavy ion collisions and the {QCD} critical point},
  journal = {Phys. Rev. D}, volume = {60}, pages = {114028}, year = {1999},
  doi = {https://doi.org/10.1103/PhysRevD.60.114028}}

@article{Hatta:2003,
  author = {Hatta, Y. and Stephanov, M. A.},
  title = {Proton-number fluctuation as a signal of the {QCD} critical end point},
  journal = {Phys. Rev. Lett.}, volume = {91}, pages = {102003}, year = {2003},
  doi = {https://doi.org/10.1103/PhysRevLett.91.102003}}

@article{Stephanov:2004,
  author = {Stephanov, M. A.},
  title = {{QCD} phase diagram and the critical point},
  journal = {Prog. Theor. Phys. Suppl.}, volume = {153}, pages = {139}, year = {2004},
  eprint = {hep-ph/0402115}, archivePrefix = {arXiv},
  doi = {https://doi.org/10.1143/PTPS.153.139}}

@article{Stephanov:2009,
  author = {Stephanov, M. A.},
  title = {Non-{Gaussian} fluctuations near the {QCD} critical point},
  journal = {Phys. Rev. Lett.}, volume = {102}, pages = {032301}, year = {2009},
  doi = {https://doi.org/10.1103/PhysRevLett.102.032301}}

@article{Asakawa:2009,
  author = {Asakawa, M. and Ejiri, S. and Kitazawa, M.},
  title = {Third moments of conserved charges as probes of {QCD} phase structure},
  journal = {Phys. Rev. Lett.}, volume = {103}, pages = {262301}, year = {2009},
  doi = {https://doi.org/10.1103/PhysRevLett.103.262301}}

@article{Athanasiou:2010,
  author = {Athanasiou, C. and Rajagopal, K. and Stephanov, M.},
  title = {Using higher moments of fluctuations and their ratios in the search for the {QCD} critical point},
  journal = {Phys. Rev. D}, volume = {82}, pages = {074008}, year = {2010},
  doi = {https://doi.org/10.1103/PhysRevD.82.074008}}

@article{Stephanov:2011,
  author = {Stephanov, M. A.},
  title = {On the sign of kurtosis near the {QCD} critical point},
  journal = {Phys. Rev. Lett.}, volume = {107}, pages = {052301}, year = {2011},
  doi = {https://doi.org/10.1103/PhysRevLett.107.052301}}

@article{Friman:2011,
  author = {Friman, B. and Karsch, F. and Redlich, K. and Skokov, V.},
  title = {Fluctuations as probe of the {QCD} phase transition and freeze-out in heavy ion collisions at {LHC} and {RHIC}},
  journal = {Eur. Phys. J. C}, volume = {71}, pages = {1694}, year = {2011},
  doi = {https://doi.org/10.1140/epjc/s10052-011-1694-2}}

@article{Kitazawa:2012,
  author = {Kitazawa, M. and Asakawa, M.},
  title = {Relation between baryon number fluctuations and experimentally observed proton number fluctuations in relativistic heavy ion collisions},
  journal = {Phys. Rev. C}, volume = {86}, pages = {024904}, year = {2012},
  doi = {https://doi.org/10.1103/PhysRevC.86.024904}}

@article{Skokov:2013,
  author = {Skokov, V. and Friman, B. and Redlich, K.},
  title = {Volume fluctuations and higher-order cumulants of the net baryon number},
  journal = {Phys. Rev. C}, volume = {88}, pages = {034911}, year = {2013},
  doi = {https://doi.org/10.1103/PhysRevC.88.034911}}

@article{Asakawa:2016,
  author = {Asakawa, M. and Kitazawa, M.},
  title = {Fluctuations of conserved charges in relativistic heavy ion collisions: An introduction},
  journal = {Prog. Part. Nucl. Phys.}, volume = {90}, pages = {299}, year = {2016},
  eprint = {1512.05038}, archivePrefix = {arXiv},
  doi = {https://doi.org/10.1016/j.ppnp.2016.04.002}}

@article{Bzdak:2020,
  author = {Bzdak, A. and Esumi, S. and Koch, V. and Liao, J. and Stephanov, M. and Xu, N.},
  title = {Mapping the phases of quantum chromodynamics with beam energy scan},
  journal = {Phys. Rept.}, volume = {853}, pages = {1}, year = {2020},
  doi = {https://doi.org/10.1016/j.physrep.2020.01.005}}

@article{Sarkar:2024,
  author = {Sarkar, A. and Deb, P. and Mandal, B. and Varma, R.},
  title = {Study of net-baryon higher moments in {PNJL} model and their expectation for net-proton using the subensemble acceptance method for the search of {QCD} critical point},
  journal = {Phys. Rev. D}, volume = {110}, pages = {074023}, year = {2024},
  doi = {https://doi.org/10.1103/PhysRevD.110.074023}}

@article{Jahan:2024,
  author = {Jahan, J. and Ratti, C. and Stefaniak, M. and Werner, K.},
  title = {New proxies for second-order cumulants of conserved charges in heavy-ion collisions within the {EPOS4} framework},
  journal = {Phys. Rev. C}, volume = {110}, pages = {035201}, year = {2024},
  doi = {https://doi.org/10.1103/PhysRevC.110.035201}}

@article{Shen:2025,
  author = {Shen, Y. and Chen, W. and Wu, X.-Y. and Xu, K. and Huang, M.},
  title = {Net proton number cumulants from viscous hydrodynamics with an equation of state including a critical end point},
  journal = {Phys. Rev. C}, volume = {111}, pages = {014916}, year = {2025},
  eprint = {2404.02397}, archivePrefix = {arXiv},
  doi = {https://doi.org/10.1103/PhysRevC.111.014916}}

@article{STAR:2010,
  author = {Aggarwal, M. M. and others},
  collaboration = {STAR},
  title = {Higher moments of net-proton multiplicity distributions at {RHIC}},
  journal = {Phys. Rev. Lett.}, volume = {105}, pages = {022302}, year = {2010},
  doi = {https://doi.org/10.1103/PhysRevLett.105.022302}}

@article{STAR:2014,
  author = {Adamczyk, L. and others},
  collaboration = {STAR},
  title = {Energy dependence of moments of net-proton multiplicity distributions at {RHIC}},
  journal = {Phys. Rev. Lett.}, volume = {112}, pages = {032302}, year = {2014},
  doi = {https://doi.org/10.1103/PhysRevLett.112.032302}}

@article{STAR:2021prl,
  author = {Adam, J. and others},
  collaboration = {STAR},
  title = {Nonmonotonic energy dependence of net-proton number fluctuations},
  journal = {Phys. Rev. Lett.}, volume = {126}, pages = {092301}, year = {2021},
  doi = {https://doi.org/10.1103/PhysRevLett.126.092301}}

@article{STAR:2021prc,
  author = {Abdallah, M. and others},
  collaboration = {STAR},
  title = {Cumulants and correlation functions of net-proton, proton, and antiproton multiplicity distributions in {Au+Au} collisions at energies available at the {BNL} {Relativistic Heavy Ion Collider}},
  journal = {Phys. Rev. C}, volume = {104}, pages = {024902}, year = {2021},
  doi = {https://doi.org/10.1103/PhysRevC.104.024902}}

@article{STAR:2023,
  author = {Aboona, B. E. and others},
  collaboration = {STAR},
  title = {Higher-order cumulants and correlation functions of proton multiplicity distributions in $\sqrt{s_{NN}}=3$ {GeV} {Au+Au} collisions at the {RHIC} {STAR} experiment},
  journal = {Phys. Rev. C}, volume = {107}, pages = {024908}, year = {2023},
  eprint = {2209.11940}, archivePrefix = {arXiv}, doi = {https://doi.org/10.1103/PhysRevC.107.024908}}

@article{STAR:2023prl,
  author = {Aboona, B. E. and others},
  collaboration = {STAR},
  title = {Beam energy dependence of fifth- and sixth-order net-proton number fluctuations in {Au+Au} collisions at {RHIC}},
  journal = {Phys. Rev. Lett.}, volume = {130}, pages = {082301}, year = {2023},
  eprint = {2207.09837}, archivePrefix = {arXiv}, doi = {https://doi.org/10.1103/PhysRevLett.130.082301}}

@article{ALICE:2020,
  author = {Acharya, S. and others},
  collaboration = {ALICE},
  title = {Global baryon number conservation encoded in net-proton fluctuations measured in {Pb-Pb} collisions at $\sqrt{s_{NN}}=2.76$ {TeV}},
  journal = {Phys. Lett. B}, volume = {807}, pages = {135564}, year = {2020},
  eprint = {1910.14396}, archivePrefix = {arXiv},
  doi = {https://doi.org/10.1016/j.physletb.2020.135564}}

@article{ALICE:2023,
  author = {Acharya, S. and others},
  collaboration = {ALICE},
  title = {Closing in on critical net-baryon fluctuations at {LHC} energies: Cumulants up to third order in {Pb-Pb} collisions},
  journal = {Phys. Lett. B}, volume = {844}, pages = {137545}, year = {2023},
  doi = {https://doi.org/10.1016/j.physletb.2022.137545}}

@article{WessZumino:1974,
  author = {Wess, J. and Zumino, B.},
  title = {Supergauge transformations in four dimensions},
  journal = {Nucl. Phys. B}, volume = {70}, pages = {39}, year = {1974},
  doi = {https://doi.org/10.1016/0550-3213(74)90355-1}}

@article{Witten:1981,
  author = {Witten, E.},
  title = {Dynamical breaking of supersymmetry},
  journal = {Nucl. Phys. B}, volume = {188}, pages = {513}, year = {1981},
  doi = {https://doi.org/10.1016/0550-3213(81)90006-7}}

@article{Girardello:1982,
  author = {Girardello, L. and Grisaru, M. T.},
  title = {Soft breaking of supersymmetry},
  journal = {Nucl. Phys. B}, volume = {194}, pages = {65}, year = {1982},
  doi = {https://doi.org/10.1016/0550-3213(82)90512-0}}

@article{Affleck:1984,
  author = {Affleck, I. and Dine, M. and Seiberg, N.},
  title = {Dynamical supersymmetry breaking in supersymmetric {QCD}},
  journal = {Nucl. Phys. B}, volume = {241}, pages = {493}, year = {1984},
  doi = {https://doi.org/10.1016/0550-3213(84)90058-0}}

@article{Seiberg:1994,
  author = {Seiberg, N.},
  title = {Exact results on the space of vacua of four-dimensional {SUSY} gauge theories},
  journal = {Phys. Rev. D}, volume = {49}, pages = {6857}, year = {1994},
  doi = {https://doi.org/10.1103/PhysRevD.49.6857}}

@article{HaberKane:1985,
  author = {Haber, H. E. and Kane, G. L.},
  title = {The search for supersymmetry: Probing physics beyond the standard model},
  journal = {Phys. Rept.}, volume = {117}, pages = {75}, year = {1985},
  doi = {https://doi.org/10.1016/0370-1573(85)90051-1}}

@article{Martin:1997,
  author = {Martin, S. P.},
  title = {A supersymmetry primer},
  journal = {Adv. Ser. Direct. High Energy Phys.}, 
  volume = {18}, 
  pages = {1}, 
  year = {1998},
  eprint = {hep-ph/9709356}, 
  archivePrefix = {arXiv},
  doi = {https://doi.org/10.1142/9789812839657_0001}
  }

@article{Fox:2002,
  author = {Fox, P. J. and Nelson, A. E. and Weiner, N.},
  title = {Dirac gaugino masses and supersoft supersymmetry breaking},
  journal = {JHEP}, volume = {08}, pages = {035}, year = {2002},
  eprint = {hep-ph/0206096}, archivePrefix = {arXiv},
  doi = {https://doi.org/10.1088/1126-6708/2002/08/035}}

@article{Kribs:2008,
  author = {Kribs, G. D. and Poppitz, E. and Weiner, N.},
  title = {Flavor in supersymmetry with an extended {R} symmetry},
  journal = {Phys. Rev. D}, volume = {78}, pages = {055010}, year = {2008},
  doi = {https://doi.org/10.1103/PhysRevD.78.055010}}

@article{Choi:2008,
  author = {Choi, S. Y. and Drees, M. and Freitas, A. and Zerwas, P. M.},
  title = {Testing the {Majorana} nature of gluinos and neutralinos},
  journal = {Phys. Rev. D}, volume = {78}, pages = {095007}, year = {2008},
  eprint = {0808.2410}, archivePrefix = {arXiv},
  doi = {https://doi.org/10.1103/PhysRevD.78.095007}}

@article{Plehn:2009,
  author = {Plehn, T. and Tait, T. M. P.},
  title = {Seeking sgluons},
  journal = {J. Phys. G}, volume = {36}, pages = {075001}, year = {2009},
  eprint = {0810.3919}, archivePrefix = {arXiv},
  doi = {https://doi.org/10.1088/0954-3899/36/7/075001}}

@article{ATLAS:2021,
  author = {Aad, G. and others},
  collaboration = {ATLAS},
  title = {Search for squarks and gluinos in final states with jets and missing transverse momentum using 139 fb$^{-1}$ of $\sqrt{s}=13$ {TeV} $pp$ collision data with the {ATLAS} detector},
  journal = {JHEP}, volume = {02}, pages = {143}, year = {2021},
  eprint = {2010.14293}, archivePrefix = {arXiv},
  doi = {https://doi.org/10.1007/JHEP02(2021)143}}

@article{CMS:2020,
  author = {Sirunyan, A. M. and others},
  collaboration = {CMS},
  title = {Search for supersymmetry in proton-proton collisions at 13 {TeV} in final states with jets and missing transverse momentum},
  journal = {Eur. Phys. J. C}, volume = {80}, pages = {3}, year = {2020},
  eprint = {1909.03460}, archivePrefix = {arXiv},
  doi = {https://doi.org/10.1140/epjc/s10052-019-7493-x}}

@article{PDG:2024,
  author = {Navas, S. and others},
  collaboration = {Particle Data Group},
  title = {Review of particle physics},
  journal = {Phys. Rev. D}, volume = {110}, pages = {030001}, year = {2024},
  doi = {https://doi.org/10.1103/PhysRevD.110.030001}}

@article{Koch:2005,
  author = {Koch, V. and Majumder, A. and Randrup, J.},
  title = {Baryon-strangeness correlations: a diagnostic of strongly interacting matter},
  journal = {Phys. Rev. Lett.}, volume = {95}, pages = {182301}, year = {2005},
  doi = {https://doi.org/10.1103/PhysRevLett.95.182301}, eprint = {nucl-th/0505052}
}

@article{Berdnikov:2000,
  author = {Berdnikov, Boris and Rajagopal, Krishna},
  title = {Slowing out of equilibrium near the {QCD} critical point},
  journal = {Phys. Rev. D}, volume = {61}, pages = {105017}, year = {2000},
  doi = {https://doi.org/10.1103/PhysRevD.61.105017}, eprint = {hep-ph/9912274}
}

@article{Allton:2002,
  author = {Allton, C. R. and Ejiri, S. and Hands, S. J. and Kaczmarek, O. and Karsch, F. and Laermann, E. and Schmidt, Ch. and Scorzato, L.},
  title = {The {QCD} thermal phase transition in the presence of a small chemical potential},
  journal = {Phys. Rev. D}, volume = {66}, pages = {074507}, year = {2002},
  doi = {https://doi.org/10.1103/PhysRevD.66.074507}, eprint = {hep-lat/0204010}
}

@article{Gavai:2005,
  author = {Gavai, R. V. and Gupta, Sourendu},
  title = {The critical end point of {QCD}},
  journal = {Phys. Rev. D}, volume = {71}, pages = {114014}, year = {2005},
  doi = {https://doi.org/10.1103/PhysRevD.71.114014}, eprint = {hep-lat/0412035}
}

@article{STAR:2025bes2,
  author = {Aboona, B. E. and others},
  collaboration = {STAR},
  title = {Precision measurement of (net-)proton number fluctuations in {Au+Au} collisions at {RHIC}},
  journal = {Phys. Rev. Lett.}, volume = {135}, pages = {142301}, year = {2025},
  eprint = {2504.00817}, archivePrefix = {arXiv}}

@article{Tawfik:2006fo,
  author = {Tawfik, A.},
  title = {A universal description for the freezeout parameters in heavy-ion collisions},
  journal = {Nucl. Phys. A}, volume = {764}, pages = {387}, year = {2006},
  doi = {https://doi.org/10.1016/j.nuclphysa.2005.09.005},
  eprint = {hep-ph/0508273}, archivePrefix = {arXiv}}

@article{Tawfik:2013ta,
  author = {Tawfik, A.},
  title = {Constant trace anomaly as a universal condition for the chemical freeze-out},
  journal = {Phys. Rev. C}, volume = {88}, pages = {035203}, year = {2013},
  doi = {https://doi.org/10.1103/PhysRevC.88.035203},
  eprint = {1308.1712}, archivePrefix = {arXiv}}

@article{Tawfik:2013dba,
  author = {Tawfik, A.},
  title = {Chemical freeze-out and higher order multiplicity moments},
  journal = {Nucl. Phys. A}, year = {2014},
  doi = {https://doi.org/10.1016/j.nuclphysa.2013.12.008},
  eprint = {1306.1025}, archivePrefix = {arXiv}}

@article{Abbas:2016fo,
  author = {Abbas, E. and Mohamed, M. T. and Habashy, D. M. and El-Bakry, M. Y. and Tawfik, A.},
  title = {Possible interrelations among chemical freeze-out conditions},
  journal = {Int. J. Mod. Phys. E}, volume = {25}, pages = {1650018}, year = {2016},
  doi = {https://doi.org/10.1142/S021830131650018X},
  eprint = {1603.07085}, archivePrefix = {arXiv}}

@article{Karsch:2003vd,
  author = {Karsch, F. and Redlich, K. and Tawfik, A.},
  title = {Hadron resonance mass spectrum and lattice {QCD} thermodynamics},
  journal = {Eur. Phys. J. C}, volume = {29}, pages = {549}, year = {2003},
  doi = {https://doi.org/10.1140/epjc/s2003-01228-y},
  eprint = {hep-ph/0303108}, archivePrefix = {arXiv}}

@article{Karsch:2003zq,
  author = {Karsch, F. and Redlich, K. and Tawfik, A.},
  title = {Thermodynamics at non-zero baryon number density: a comparison of lattice and hadron resonance gas model calculations},
  journal = {Phys. Lett. B}, volume = {571}, pages = {67}, year = {2003},
  doi = {https://doi.org/10.1016/j.physletb.2003.08.001},
  eprint = {hep-ph/0306208}, archivePrefix = {arXiv}}

@article{Tawfik:2008cd,
    author = "Tawfik, A.",
    editor = "Khalil, Shaaban",
    title = "{Cosmological Consequences of QCD Phase Transition(s) in Early Universe}",
    eprint = "0809.3825",
    archivePrefix = "arXiv",
    primaryClass = "hep-ph",
    reportNumber = "ECTP-2008-3",
    doi = "10.1063/1.3131505",
    journal = "AIP Conf. Proc.",
    volume = "1115",
    number = "1",
    pages = "239--247",
    year = "2009"
}

@article{Tawfik:2004vv,
  author = {Redlich, K. and Karsch, F. and Tawfik, A.},
  title = {Heavy ion collisions and lattice {QCD} at finite baryon density},
  journal = {J. Phys. G}, volume = {30}, pages = {S1271}, year = {2004},
  doi = {https://doi.org/10.1088/0954-3899/30/8/106},
  eprint = {nucl-th/0404009}, archivePrefix = {arXiv}}

@article{Tawfik:2004sw,
  author = {Tawfik, A.},
  title = {The {QCD} phase diagram: a comparison of lattice and hadron resonance gas model calculations},
  journal = {Phys. Rev. D}, volume = {71}, pages = {054502}, year = {2005},
  doi = {https://doi.org/10.1103/PhysRevD.71.054502},
  eprint = {hep-ph/0412336}, archivePrefix = {arXiv}}

@article{Tawfik:2014eba,
  author = {Tawfik, A.},
  title = {Equilibrium statistical-thermal models in high-energy physics},
  journal = {Int. J. Mod. Phys. A}, volume = {29}, pages = {1430021}, year = {2014},
  doi = {https://doi.org/10.1142/S0217751X1430021X},
  eprint = {1410.0372}, archivePrefix = {arXiv}}

@article{Shao:2018epjc,
  author = {Shao, Guo-yun and Tang, Zhan-duo and Gao, Xue-yan and He, Wei-bo},
  title = {Baryon number fluctuations and the phase structure in the {PNJL} model},
  journal = {Eur. Phys. J. C}, volume = {78}, pages = {138}, year = {2018},
  doi = {https://doi.org/10.1140/epjc/s10052-018-5636-0}}

@article{Bluhm:2017epjc,
  author = {Bluhm, Marcus and Nahrgang, Marlene and Bass, Steffen A. and Sch\"afer, Thomas},
  title = {Impact of resonance decays on critical point signals in net-proton fluctuations},
  journal = {Eur. Phys. J. C}, volume = {77}, pages = {210}, year = {2017},
  doi = {https://doi.org/10.1140/epjc/s10052-017-4771-3}}

@article{Li:2019epjc,
  author = {Li, Zhibin and Xu, Kun and Wang, Xinyang and Huang, Mei},
  title = {The kurtosis of net baryon number fluctuations from a realistic {Polyakov--Nambu--Jona-Lasinio} model along the experimental freeze-out line},
  journal = {Eur. Phys. J. C}, volume = {79}, pages = {245}, year = {2019},
  doi = {https://doi.org/10.1140/epjc/s10052-019-6703-x}}

@article{Braun:2009epjc,
  author = {Braun, Jens},
  title = {The {QCD} phase boundary from quark--gluon dynamics},
  journal = {Eur. Phys. J. C}, volume = {64}, pages = {459}, year = {2009},
  doi = {https://doi.org/10.1140/epjc/s10052-009-1136-6}}

@article{Brambilla:2014epjc,
  author = {Brambilla, N. and Eidelman, S. and Foka, P. and Gardner, S. and Kronfeld, A. S. and others},
  title = {{QCD} and strongly coupled gauge theories: challenges and perspectives},
  journal = {Eur. Phys. J. C}, volume = {74}, pages = {2981}, year = {2014},
  doi = {https://doi.org/10.1140/epjc/s10052-014-2981-5}}

@article{Bzdak:2017epjc,
  author = {Bzdak, Adam and Koch, Volker and Skokov, Vladimir},
  title = {Correlated stopping, proton clusters and higher order proton cumulants},
  journal = {Eur. Phys. J. C}, volume = {77}, pages = {288}, year = {2017},
  doi = {https://doi.org/10.1140/epjc/s10052-017-4847-0}}

\end{document}